\documentclass[fleqn,usenatbib]{mnras}

\usepackage[T1]{fontenc}
\usepackage{graphicx}
\usepackage{xcolor}
\usepackage{amsmath}
\usepackage{newtxtext,newtxmath}
\usepackage{physics}
\usepackage{enumitem}
\usepackage{orcidlink}

\newcommand\vell[0]{\boldsymbol{\ell}}

\newcommand\vOmega[0]{\boldsymbol{\Omega}}

\defcitealias{Tejeda&Rosswog2013}{TR13}

\title[Limit Cycle and Stream Destruction]{Circularization by Limit Cycle and Stream Destruction in Tidal Disruption Events}

\author[Z. L. Andalman and E. Quataert]{
Zachary L. Andalman\,\orcidlink{0000-0001-5064-1269}$^{1}$\thanks{E-mail: zack.andalman@princeton.edu}
and Eliot Quataert\,\orcidlink{0000-0001-9185-5044}$^{1}$
\\
$^{1}$Department of Astrophysical Sciences, Princeton University, 4 Ivy Lane, 08540, Princeton, NJ, USA
}

\date{Accepted XXX. Received YYY; in original form ZZZ}

\pubyear{2027}

\begin{document}
\label{firstpage}
\pagerange{\pageref{firstpage}--\pageref{lastpage}}
\maketitle

\begin{abstract}
We present a model for circularization in tidal disruption events (TDEs), which arises by considering interactions between the TDE debris stream and the extended envelope that forms around the supermassive black hole (BH). Initially, self-intersection of the debris stream disrupts the outgoing stream and then resumes once the outgoing stream is replenished by fresh fallback, setting up a limit cycle. The intermittent self-intersections launch outflows that build up the envelope. As the stream-envelope density contrast decreases, shear-driven mixing and drag become stronger until the stream is destroyed before it can produce a self-intersection. We explore the implications of this two-stage model using analytic arguments informed by analogies to cloud-crushing and cold mode accretion and our own hydrodynamic simulations. Limit cycles may drive turbulence that supports the envelope alongside radiation pressure and produce early-time X-ray variability (e.g., AT2020ocn and AT2022lri). Soon after the envelope forms, it shocks the stream into pressure equilibrium, altering the nozzle dynamics near pericenter. Drag alters the stream's orbit and dissipates enough orbital energy to unbind envelope material. The transition time from the limit cycle to the stream destruction stage ranges from a fraction to several peak fallback times depending on the envelope model and mixing efficiency. Stream collisions eject material on a wide range of orbits, while mixing strips material from a coherent stream; the latter phase likely sets the initial properties of the late-time disks observed in TDE plateaus. We discuss further implications for circularization and the lack of Eddington plateaus in TDE light curves. Our work motivates future studies on the coupled stream-envelope dynamics, which are likely not resolved in global TDE simulations.
\end{abstract}


\section{Introduction}
If a star passes close enough to a supermassive black hole (BH), the BH's tidal field pulls apart the star in a tidal disruption event \citep[TDE;][]{Hills1975, Frank&Rees1976, Lightman&Shapiro1977, Rees1988, Phinney1989}. A portion of the stellar material is bound to the BH and falls back as a thin debris stream on timescales of weeks to years \citep{Lacy+1982, Evans&Kochanek1989}, powering bright flares across the electromagnetic spectrum (for reviews, see \citealt{Gezari2021, Mockler+2026}). Typical observed TDEs have inferred BH masses $M_\bullet \sim 3\times 10^5 - 10^7~M_\odot$ \citep{Wevers+2017, Yao+2023} and loss cone dynamics favor shallow encounters with penetration factors $\beta \equiv r_{\rm t} / r_{\rm p}$ of order unity \citep{Magorrian&Tremaine1999, Stone&Metzger2016, Kochanek2016}, where $r_{\rm p}$ is the pericenter radius of the stellar orbit and $r_{\rm t} \equiv R_* (M_\bullet / M_*)^{1/3}$ is the tidal radius.

The low angular momentum of the tidal debris implies that it will eventually form a compact accretion disk with radius $r_{\rm circ} = 2 r_{\rm p}$, provided it can shed its orbital energy, or ``circularize'' \citep{Rees1988, Cannizzo+1990}. Such a compact disk should produce thermal emission in X-rays. However, most TDEs are selected in optical/UV, interpreted either as direct emission from shocks at large radii \citep{Piran+2015, Shiokawa+2015, Krolik+2016, Jiang+2016, Ryu+2023b, Steinberg&Stone2024} or as intrinsic X-ray emission reprocessed by an optically-thick envelope or outflow \citep{Loeb&Ulmer1997, Strubbe&Quataert2009, Guillochon+2014, Roth+2016, Metzger&Stone2016, Roth&Kasen2018, Dai+2018, Metzger2022}. In both scenarios, the emission mechanism depends on the poorly-understood circularization process. Circularization therefore remains a key uncertainty in interpreting TDE flares and using them to study the demographics of supermassive BHs, stellar populations, or the physics of super-Eddington accretion.

Existing work on circularization has already identified the key physical processes: the nozzle shock, stream collisions, and stream-envelope interactions. The nozzle shock is a strong shock near pericenter produced as the debris stream is ballistically focused towards the orbital plane \citep{Evans&Kochanek1989, Kochanek1994}. Although there is not enough energy in the vertical collapse to directly modify debris trajectories, the nozzle shock may contribute to circularization indirectly by modifying the downstream flow \citep{Guillochon+2014, Bonnerot&Lu2022, Andalman+2026}. 

Stream collisions are brought on by relativistic apsidal precession, which deflects the stream onto a self-intersecting trajectory as it swings by pericenter \citep{Rees1988, Kochanek1994, Hayasaki+2013, Shiokawa+2015}. Although self-intersections can be avoided in TDEs with weak apsidal precession or strong nodal precession \citep{Kochanek1994, Stone&Loeb2012, Dai+2013, Guillochon&RamirezRuiz2015, Hayasaki+2016}, they are expected to occur across a broad range of TDE parameters. Recent high-resolution simulations indicate that the stream remains highly collimated after passing through the nozzle shock \citep{Hu+2026, Kubli+2026}, resulting in strong collisions that reprocess both streams into a collision-induced outflow (CIO) that can produce secondary shocks as it falls back towards the BH \citep{Jiang+2016, Lu&Bonnerot2020, Bonnerot&Lu2020, Bonnerot+2021}. This sets up a limit cycle in which the self-intersection periodically shuts itself off by disrupting the outgoing stream and resumes once the outgoing stream is replenished by fresh fallback \citep{Bonnerot+2021}. This behavior is seen in some 3D global TDE simulations \citep{Sadowski+2016, Curd2021, Andalman+2022, Huang+2024}, although in some cases the self-intersection alternates between strong and weak shocks rather than shutting off entirely \citep{Chan+2026}.

Stream-envelope interactions occur as the stream interacts with the quasi-spherical envelope expected to form from previously shocked debris \citep{Loeb&Ulmer1997, Coughlin&Begelman2014, Metzger2022}. Previous work studied similar interactions between the streams and a pre-existing ambient medium or active galactic nucleus (AGN) disk, finding that the stream can be destroyed by Kelvin-Helmholtz instabilities (KHI), even when its trajectory is not significantly modified \citep{Kelley+2014, Bonnerot+2016b, Chan+2019, Ryu+2024}. Some 3D global simulations find that once an envelope forms, it intercepts the outgoing stream, permanently shutting off the self-intersection \citep{Andalman+2022, Steinberg&Stone2024, Price+2024}. In these simulations, the stream does not remain collimated after the nozzle shock, which artificially accelerates its dissolution. However, unless accretion or outflows efficiently drain the envelope mass, significant stream-envelope interactions are inevitable as the stream density declines with the fallback rate. KHI-mediated stream-envelope interactions are likely not resolved by any existing 3D global TDE simulations. It also remains to be seen whether pre-processing by stream-envelope interactions can modify the nozzle shock and post-nozzle stream dynamics. No simulation has simultaneously achieved converged resolution at the nozzle shock and run for long enough to see the formation of an envelope.

In this work, we explore stream collisions, stream-envelope interactions, and their implications for circularization using a combination of analytic modeling and idealized 3D hydrodynamics simulations. We aim to articulate and quantify the key physical processes that mediate TDE circularization. For stream-envelope interactions, we draw analogies to the cloud-crushing problem \citep{McKee&Cowie1975, Nittmann+1982, Klein+1994, Xu&Stone1995, Scannapieco&Bruggen2015} and the accretion of cold filaments onto galaxies through a hot circum-galactic medium (CGM) \citep{Mandelker+2016, Mandelker+2019, Kaul+2025}. The disruption of overdense streams has also been studied in the context of protostellar jets \citep{Hardee&Stone1997, Stone+1997}.

We find that TDEs transition from circularization dominated by strong self-intersections to circularization dominated by stream-envelope interactions at anywhere from a fraction to several peak fallback times, depending on modeling assumptions. Our results lay the groundwork for more detailed calculations and highlight the limitations of existing TDE simulations. In Section~\ref{sec:ingredients}, we lay out the relevant physical ingredients and formulate our model. In Section~\ref{sec:model}, we explore the predictions of our model for realistic TDE parameters. In Section~\ref{sec:physics}, we highlight additional physical considerations that our model does not account for. In Section~\ref{sec:discussion}, we summarize and discuss implications for theory, simulation, and observations.

\section{Physical Ingredients}
\label{sec:ingredients}
In this section, we formulate our model for circularization and the relevant physical processes. Along the way, we use hydrodynamics simulations to motivate and verify our prescriptions. We start by reviewing the physics of TDE fallback and formulating our model (Sec.~\ref{sec:background}). Then, we discuss the limit cycle (Sec.~\ref{sec:limit_cycle}), the CIO-envelope interaction (Sec.~\ref{sec:cio_mixing}), stream-envelope mixing (Sec.~\ref{sec:stream_mixing}), and hydrodynamic drag (Sec.~\ref{sec:drag}). We finish by describing a toy model for the evolution of the envelope (Sec.~\ref{sec:env_model}). We use hydrodynamics simulations described in Appendices~\ref{sec:stream_disruption} and \ref{sec:injection_sim} to constrain our stream mixing and envelope models respectively.

\subsection{Background and model formulation}
\label{sec:background}

When a star approaches a supermassive BH on an orbit with pericenter $r_{\rm p} \lesssim r_{\rm t} \equiv R_* (M_\bullet / M_*)^{1/3}$, it gets tidally disrupted with a strength characterized by the penetration factor $\beta \equiv r_{\rm t} / r_{\rm p}$. Tidal forces elongate the disrupted star into a debris stream that returns to the BH on ballistic orbits. The mass fallback rate is a product of the Keplerian factor $\abs{\dd \varepsilon / \dd t} \propto t^{-5/3}$ and the orbital energy distribution of the debris $\abs{\dd M / \dd \varepsilon}$ \citep{Lodato+2009}. Using the maximum gravity model \citep{Coughlin&Nixon2022a}, \citet{Bandopadhyay+2024} show that the peak fallback time depends weakly on stellar mass along the zero-age main sequence (ZAMS) in the mass range $0.2 - 5 M_\odot$, and therefore is determined almost entirely by BH mass. 

They find a peak fallback time $t_{\rm peak} \simeq 30.~M_6^{1/2} {\rm day}$, where $M_6 \equiv M_\bullet / 10^6 M_\odot$. This corresponds to a peak fallback rate $\dot{M}_{\rm peak} = M_* / 4 t_{\rm peak} \simeq 3.0~m_* M_6^{-1/2} M_\odot/{\rm yr}$, where $m_* \equiv M_* / M_\odot$. In units of the Eddington accretion rate $\dot{M}_{\rm Edd} = 4\pi G M_\bullet / (0.1 c \kappa)$, this gives $\dot M_{\rm peak}/\dot M_{\rm Edd} \simeq 117.~m_* M_6^{-3/2}$, where we use an opacity $\kappa \simeq 0.34~{\rm cm^2/g}$ appropriate for electron scattering at solar metallicity. Except for disruptions near the Hills limit, the peak fallback rate is highly super-Eddington. As a result, the circularizing debris cannot cool efficiently by radiative diffusion and forms an extended, quasi-spherical envelope \citep{Loeb&Ulmer1997, Strubbe&Quataert2009, Coughlin&Begelman2014}. 

Approximating $\dot{M}_{\rm fb}(t) \approx \dot{M}_{\rm peak} (t/t_{\rm peak})^{-5/3}$, the fallback rate remains super-Eddington until time $t_{\rm Edd} = 523.~m_*^{3/5} M_6^{-2/5} {\rm day}$, long after peak fallback for typical parameters. $t_{\rm Edd}$ is broadly consistent with the onset of a late-time optical/UV plateau in observed TDE light curves \citep{Mummery+2024}, suggesting that sub-Eddington fallback may be a necessary condition for the thin, viscously-spreading disks used to model the plateau \citep{Mummery&Balbus2020}.

The initial circularization process is expected to differ significantly across the TDE parameter space. In extremely relativistic TDEs, the debris stream follows a tightly wound geodesic, eventually merging into a shell that expands radially outwards \citep{Ryu+2023a}. In weakly relativistic TDEs, the debris stream follows approximately Newtonian orbits, allowing the streams to overlap and merge over multiple windings \citep[e.g.][]{Martire+2026a}. We focus on the intermediate case $7 \lesssim r_{\rm p}/r_{\rm g} \lesssim 70$, where $r_{\rm g} = G M_\bullet / c^2$ is the gravitational radius, for which the debris stream is expected to undergo self-intersections induced by relativistic apsidal precession \citep{Rees1988}, as long as relativistic nodal precession is not too strong. For the $\beta = 2$ disruption of a sun-like star, this corresponds to BH masses $2 \times 10^5 - 6 \times 10^6~M_\odot$. These collisions eject material on a wide range of orbits in a CIO, producing secondary shocks as the material falls back onto the BH \citep{Bonnerot&Lu2020, Bonnerot+2021}. 

We assume that strong self-intersections completely reprocess both streams into CIO. This cuts off the supply of fresh stream interior to the collision site. The remaining interior stream is depleted as it swings around the BH and collides with the incoming stream until there is no more stream left to collide. Once the self-intersection shuts off, the incoming stream is free to fall towards the BH, setting up the next self-intersection. This limit cycle repeats on roughly twice the dynamical time at the intersection site, launching a CIO with a $\sim 50\%$ duty cycle \citep{Bonnerot+2021}. Similar cycles show up in several 3D hydrodynamics TDE simulations \citep{Sadowski+2016, Curd2021, Andalman+2022, Huang+2024}.

Each CIO falls back and contributes mass to the quasi-spherical envelope that forms around the BH. As the envelope grows, its density increases and it intercepts the CIO at progressively larger radii. As the fallback rate declines after peak, the density in the stream decreases, so the stream-envelope density contrast $\chi \equiv \rho_{\rm s} / \rho_{\rm e}$ becomes less extreme. As a result, the envelope starts to perturb the stream through shear-powered fluid instabilities and hydrodynamic drag. Eventually, these perturbations completely destroy the coherent stream before it reaches the intersection site. 

\begin{figure*}
    \centering
    \includegraphics[width=\linewidth]{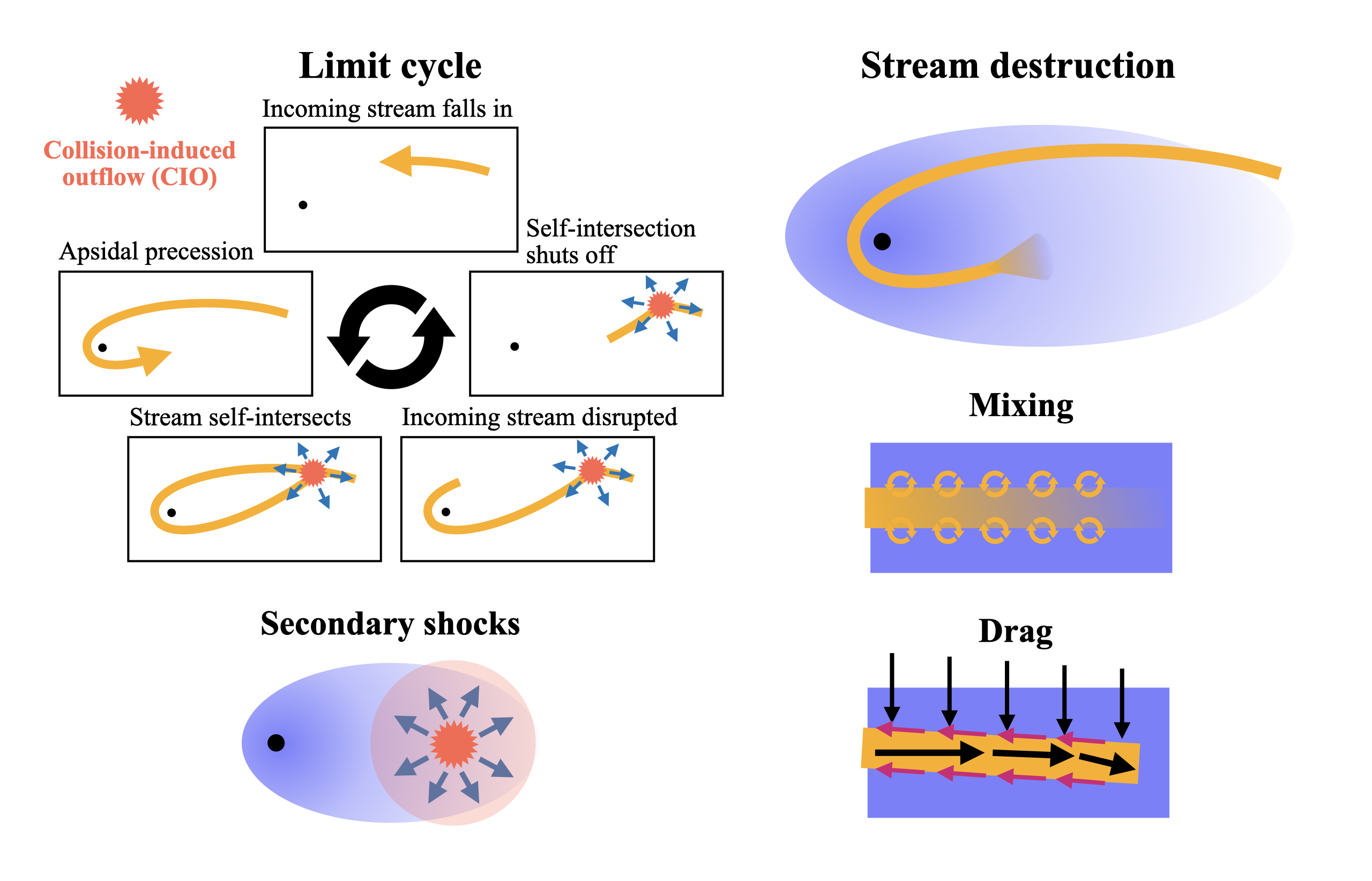}
    \caption{Schematic diagram of key processes in TDE circularization. Repeated debris stream self-intersections modulate the fallback in a limit cycle (top left diagram). Each self-intersection launches a collision-induced outflow (CIO; red shape), building up a quasi-spherical envelope (purple oval). A portion of CIO falls towards the BH and produces secondary shocks (bottom left diagram), which occur at progressively larger radii as the envelope grows. As the envelope grows and the fallback weakens, the stream-envelope density contrast drops and the envelope starts to perturb the stream through shear-powered fluid instabilities (center right diagram) and hydrodynamic drag (bottom right diagram), which acts both parallel and perpendicular to the stream body. Eventually, these perturbations completely destroy the coherent stream before it reaches the intersection site (top right diagram). At yet later times, the fallback becomes sub-Eddington and any remaining material forms a viscously-spreading disk, which we do not model. }
    \label{fig:schematic}
\end{figure*}

Under this physical picture, circularization occurs in two stages: limit cycle and stream destruction. The limit cycle only operates as described for TDEs with modest apsidal and nodal precession. However, as long as some process supplies mass to the envelope, we expect the mixing stage to be more universal. In Fig.~\ref{fig:schematic}, we visualize our model as a schematic diagram, including some of the relevant physical processes which we will discuss in the following subsections.

Throughout this section, we assume a radial power-law density profile $\rho_{\rm e} = \rho_0 \xi^{-n}$, where $\xi \equiv r / r_0$ is a dimensionless radius and $\rho_0 \equiv C_\rho M_{\rm e} / r_0^3$ is a characteristic density scale. In Section~\ref{sec:env_model}, we construct our fiducial envelope model and estimate the parameters $n$, $\rho_0$, $r_0$, and $C_\rho$. We also assume that the stream falls at the local freefall velocity $v_{\rm ff} \equiv \sqrt{2 G M_\bullet / r}$ and use $\dot{M}_{\rm fb} = \pi H^2 \rho_{\rm s} v_{\rm ff}$, which follows from mass conservation.

\subsection{Limit cycle}
\label{sec:limit_cycle}

On an orbit with pericenter $r_{\rm p}$, semi-major axis $a$, and orbital eccentricity $e = 1 - r_{\rm p} / a$, the argument of periapse advances by $\delta \omega = 6\pi (1+e)^{-1} (r_{\rm g}/r_{\rm p})$ to first order in $r_{\rm g} / r_{\rm p}$. Treating the debris stream orbit as an ellipse with instantaneous apsidal precession at pericenter, this results in a self-intersection at a radius \citep{Dai+2015}
\begin{equation}
    r_{\rm si} = \frac{(1+e) r_{\rm p}}{1 - e \cos (\delta \omega / 2)} \approx 2 a \left( 1 + \frac{9 \pi^2}{8} \frac{a r_{\rm g}^2}{r_{\rm p}^3} \right)^{-1}
    \label{eq:r_si}
\end{equation}
where $a = (G M_\bullet t^2 / 4\pi^2)^{1/3}$ is the semi-major axis of the fallback and we approximate $r_{\rm g} \ll r_{\rm p} \ll a$. 

The self-intersection radius has different asymptotic behaviors on either side of the time
\begin{equation}\begin{split}
	t_{\rm si, sat} \simeq\ & 0.17~(r_{\rm p} / r_{\rm g})^{9/2} r_{\rm g} / c\\
	\simeq\ & 0.5~\rho_{*, \odot}^{-3/2} M_6^{-5/2} (\beta/2)^{-9/2} t_{\rm peak}\\
	\simeq\ & 14~\rho_{*, \odot}^{-3/2} M_6^{-2} (\beta/2)^{-9/2}~{\rm day}
	\label{eq:tsisat}
\end{split}\end{equation}
where $\rho_{*, \odot} \equiv \rho_* / \rho_\odot$, $\rho_* \equiv 3 M_* / 4\pi R_*^3$ and $\rho_\odot$ is the solar value. This saturation time depends steeply on $r_{\rm p} / r_{\rm g}$ and thus on BH mass.

At times $t \ll t_{\rm si, sat}$, the streams collide near orbital apocenter, so $r_{\rm si} / r_{\rm g} \propto M_\bullet^{-1/3}$ at fixed $t / t_{\rm peak}$. At times $t \gg t_{\rm si, sat}$, the self-intersection radius saturates at an asymptotic value
\begin{equation}\begin{split}
	r_{\rm si, sat} / r_{\rm g} =\ & (16/9\pi^2) (r_{\rm p} / r_{\rm g})^3 \simeq 2.4\times 10^3 \rho_{*, \odot}^{-1} (\beta/2)^{-3} M_6^{-2}
	\label{eq:rsimax}
\end{split}\end{equation}

A full limit cycle takes 4 freefall times from the self-intersection radius (Fig.~\ref{fig:schematic}), where the free-fall time is approximately $t_{\rm ff} = \sqrt{2/9}~t_{\rm dyn} = \sqrt{2 r^3/9 G M_\bullet}$, which gives a limit cycle timescale
\begin{equation}
	t_{\rm lim}  = (8/3\pi) (t^{-2/3} + t_{\rm si, sat}^{-2/3})^{-3/2} \simeq 0.85 \min(t, t_{\rm si, sat})
	\label{eq:tlim}
\end{equation}

\subsection{CIO-envelope interaction}
\label{sec:cio_mixing}

During the limit cycle stage, the self-intersection injects a CIO with mass flux $2 \dot{M}_{\rm fb}$ and velocity $v_{\rm si} = \sqrt{2 G M_\bullet / r_{\rm si}}$ with a $\sim 50\%$ duty cycle. The CIO is not necessarily isotropic because it carries the net angular momentum of the colliding streams \citep{Lu&Bonnerot2020}. In addition, the incoming stream samples a later fallback time than the outgoing stream. During the rising portion of the fallback curve, the incoming stream carries a greater mass flux, while during the falling portion, the outgoing stream carries a greater mass flux \citep{Kochanek1994}, resulting in a CIO that is collimated in the direction of the heavier stream. We describe the CIO anisotropy by an effective solid angle $\Omega$.

The strongest secondary shocks are produced by CIO material ejected radially inwards. The density of an outflow launched radially inward at $r_{\rm si}$ is given by
\begin{equation}
	\rho_{\rm cio}(r) = \frac{2\dot{M}_{\rm fb}}{\Omega (r_{\rm si} - r)^2 v_{\rm ff}} = \frac{\sqrt{2}\dot{M}_{\rm fb}}{\sqrt{G M_\bullet}\Omega} \frac{r^{1/2}}{(r_{\rm si} - r)^2}
\end{equation}
Here, $\Omega$ represents a normalization factor accounting for the portion of the CIO directed inwards, rather than necessarily a characteristic solid angle of the outflow. For a given envelope density profile, we can estimate when the CIO gets decelerated and mixed into the envelope by comparing $\rho_{\rm cio}(r)$ to the local envelope density. 

With this density profile, the CIO deceleration radius is given by numerically solving for $\xi_{\rm cio}$ in
\begin{equation}
	\frac{(\xi_{\rm si} - \xi_{\rm cio})^2}{\xi_{\rm cio}^{n + 1/2}} = \frac{2\pi Z_0}{\Omega}
	\label{eq:xicio}
\end{equation}
where $Z \equiv \chi (H / r)^2$ is a dimensionless survival parameter, $H$ is the stream cylindrical radius, and $Z_0 \equiv Z(r_0)$. This survival parameter is useful for characterizing stream-envelope interactions because it does not depend on the stream width, unlike the density contrast $\chi$. To see this, we expand 
\begin{equation}\begin{split}
	Z(r) \equiv\ & \chi \left( \frac{H}{r} \right)^2 = \frac{\dot{M}_{\rm fb}}{\pi r^2 v_{\rm ff} \rho_{\rm e}(r)}\\
	= & \frac{1}{8\pi^2 \sqrt{2} C_\rho} \frac{\dot{M}_{\rm fb}}{\dot{M}_{\rm peak}} \left( \frac{M_{\rm e}}{M_*} \right)^{-1} \left( \frac{r_0}{a_{\rm peak}} \right)^{3/2} \xi^{n - 3/2}
	\label{eq:Z}
\end{split}\end{equation}
When the envelope is diffuse relative to the CIO (large $Z$), the CIO approaches the BH before decelerating. When the envelope is dense relative to the CIO (small $Z$), the envelope intercepts the CIO close to the intersection site.

\subsection{Stream-envelope mixing}
\label{sec:stream_mixing}

\subsubsection{Pressure equalization}

The debris stream is initially cold due to adiabatic expansion after the disruption, with a temperature $\sim 3000~{\rm K}$ set by molecular hydrogen formation \citep{Andalman+2026, Pacuraru+2026}, so the stream is initially under-pressured relative to the hot background. If the envelope is approximately virialized, then $p_{\rm e} \sim (G M_\bullet / r) \rho_{\rm e} \sim \rho_{\rm e} v_{\rm ff}^2$. This is similar to the disruption of cold clouds in the interstellar medium (ISM), also known as the cloud-crushing problem \citep{McKee&Cowie1975, Nittmann+1982, Klein+1994, Xu&Stone1995, Scannapieco&Bruggen2015}. 

The contact discontinuity at the stream-envelope interface launches a shock into the stream which reaches the center on a timescale $t_{\rm sh} = \sqrt{\chi} H / v_{\rm ff}$, analogous to the usual cloud-crushing timescale \citep{McKee&Cowie1975, Xu&Stone1995}. We expect shocks to equalize pressure between the stream and the envelope on a timescale $t_{\rm eq} = f_{\rm eq} t_{\rm sh}$, where $f_{\rm eq}$ is on the order of a few. We discuss the implications for the nozzle shock and stream-envelope interactions in Section~\ref{sec:pres_eq}.

\subsubsection{Stream destruction criterion}
\label{sec:sdest}

We expect the Kelvin-Helmholtz instability (KHI) to act on the strong velocity shear across the stream-envelope interface, forming a mixing layer that entrains material and eventually destroys the stream. In the context of galactic accretion, this process is similar to the disruption of cold mode accretion filaments as they pass through the circum-galactic medium (CGM) \citep{Mandelker+2016, Mandelker+2019, Kaul+2025}. The freefalling stream has a Mach number $\mathcal{M}_{\rm ff} = \sqrt{2 (n+1) / \gamma}$ with respect to the envelope sound speed, assuming the envelope is in hydrostatic equilibrium. For an envelope dominated by radiation pressure $\gamma = 4/3$, the stream is supersonic with $\mathcal{M}_{\rm ff} \simeq \sqrt{(3/2) (n+1)}$. 

The KHI can act through surface modes on the stream-envelope interface, or body modes carried by acoustic waves in the stream interior \citep{Mandelker+2016}. In the supersonic regime, low-$m$ surface modes are damped \citep{Mandelker+2016}. Realistic debris streams have centrally concentrated cylindrical density profiles, so the effective interface layer is thick, which damps high-$m$ surface modes \citep{Mandelker+2019}. Therefore, the stream is likely disrupted by body modes.

After pressure equalization, the sound-crossing time in the stream becomes comparable to $t_{\rm sh}$, so the stream disruption timescale estimated by \citet{Mandelker+2019} can be expressed as
\begin{equation}
    t_{\rm dest} = \frac{t_{\rm sh}}{\alpha_{\rm m}} =  \frac{\sqrt{\chi} H}{\alpha_{\rm m} v_{\rm ff}} = \frac{\sqrt{Z} t_{\rm dyn}}{\sqrt{2} \alpha_{\rm m}}
    \label{eq:tdest}
\end{equation}
where $\alpha_{\rm m} \sim \mathcal{O}(10^{-2} - 10^{-1})$ is a dimensionless mixing parameter that describes the growth of the mixing layer, which expands at a velocity $v_{\rm mix} = \alpha_{\rm m} v_{\rm ff}$. Consequently, shocks always equalize the stream and envelope pressures more quickly than the stream is destroyed, since we expect $f_{\rm eq} \alpha_{\rm m} < 1$. The destruction time is independent of the stream width, since the decrease in stream density balances the increase in stream radius with increasing $H$. Therefore, stream destruction can be modeled independently of the detailed stream width evolution.

Relative to the local dynamical time, the destruction time scales as $t_{\rm dest} / t_{\rm dyn} \propto r^{n/2-3/4}$, where we adopt the same radial power-law density profile $\rho_{\rm e} = \rho_0 \xi^{-n}$ as Section~\ref{sec:cio_mixing}. This implies that the stream is most efficiently destroyed by perturbations seeded at small (large) radii for $n > 3/2$ ($n < 3/2$) respectively. However, stream mass does not necessarily mix into the envelope where the perturbations are seeded, since the stream moves through the envelope as it's destroyed.

The destruction time evolves continuously as the stream plunges through the envelope's density profile. We approximate the stream trajectory as a radial, parabolic orbit with a turning point at $r_{\rm p}$. The accumulated destruction over the stream trajectory (cf. Eq.~13 of \citealt{Bonnerot+2016b}) is
\begin{equation}
	\mathcal{D} = \oint \frac{|\dd r|}{v_{\rm ff} t_{\rm dest}} = \frac{\alpha_{\rm m}}{\sqrt{Z_0}} \mathcal{I}_1
	\label{eq:Dtot}
\end{equation}
where $\mathcal{I}_1 \equiv \oint (\rho_{\rm e} / \rho_0)^{1/2} \xi^{-1/4} |\dd \xi|$ is a dimensionless integral over the stream trajectory. The integral includes a contribution $\mathcal{I}_{1, {\rm in}}$ from the inbound trajectory from $R_{\rm e}$ to $r_{\rm p}$, and a contribution $\mathcal{I}_{1, {\rm out}}$ from the outbound trajectory from $r_{\rm p}$ to $\min(r_{\rm si}, R_{\rm e})$. The destruction per decade in radius scales as $\dd \mathcal{D} / |\dd\ln r| \propto t_{\rm dyn} / t_{\rm dest} \propto r^{3/4 - n/2}$.

The stream is fully mixed before leaving the envelope if the integrated destruction exceeds unity, which occurs below a critical survival parameter
\begin{equation}
	Z_0 < Z_{\rm crit} \equiv \alpha_{\rm m}^2 \mathcal{I}^2_1
	\label{eq:Zcrit}
\end{equation}
The stricter condition $Z_0 < \alpha_{\rm m}^2 \mathcal{I}_{\rm 1, in}^2$ determines whether the stream is fully mixed before reaching pericenter, eliminating the nozzle shock. Similarly, since $t_{\rm dest} = t_{\rm sh} / \alpha_{\rm m}$, the condition $Z_0 < Z_{\rm eq} \equiv (1/f_{\rm eq}^2) \mathcal{I}_{\rm 1, in}^2$ determines whether shocks have time to equalize the stream and envelope pressures before the stream reaches pericenter.

Mixing adds stream material to the envelope and dissipates kinetic energy into thermal energy. However, we expect the stream and envelope material to have similar specific energies, because the envelope is formed from the stream and cooling is inefficient. Therefore, mixing alone does not significantly modify the specific energy of the envelope. Instead, its dynamical effect on the envelope is determined by its effect on the spatial distribution of mass, energy, and angular momentum. 

In the galactic accretion context, efficient radiative cooling in the mixing layer can cause material to condense onto the stream, suppressing stream destruction \citep{Mandelker+2020, Gronke&Oh2023, Aung+2024, Kaul+2025}. By contrast, the envelope is optically thick, so photons cannot escape into the diffuse ambient medium. Instead, the mixing layer will heat up as it absorbs photons from the hotter envelope. In practice, radiation pressure dominates in the shocked stream (Sec.~\ref{sec:pres_eq}), so the stream, envelope, and mixing layer have similar temperatures after pressure equalization, which implies that any net heat fluxes are small, so radiative cooling or heating can be neglected.

\subsubsection{Numerical calibration}

\begin{figure*}
    \centering
    \includegraphics[width=1.0\linewidth]{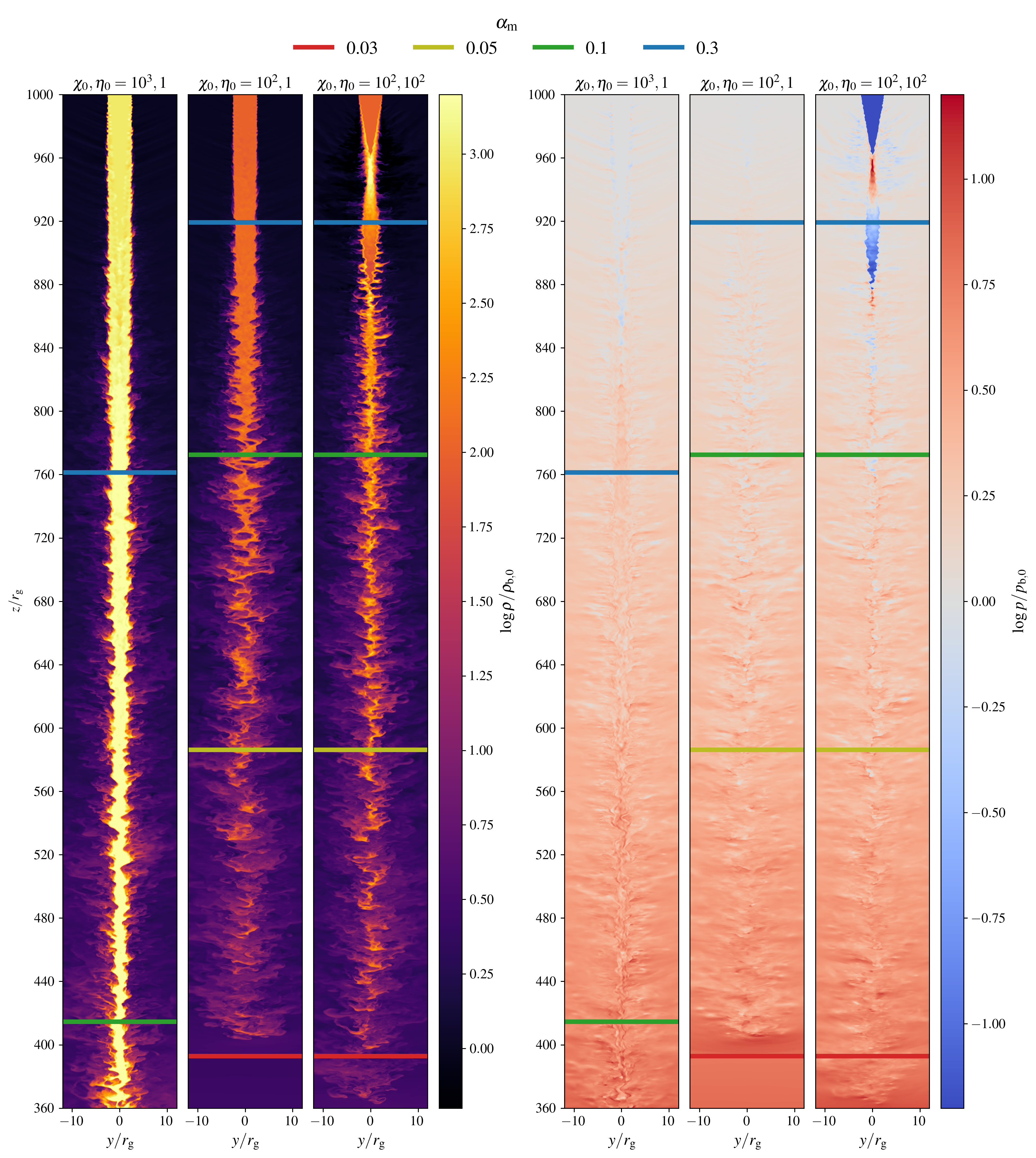}
    \caption{Slices of logarithmic density (left 3 panels) and pressure (right 3 panels) through snapshots of 3D simulations of streams falling through a hydrostatic envelope in a gravitational potential. The vertical axis is compressed by a factor $3\times$. Each simulation is characterized by $\chi_0$, the initial stream-to-envelope density contrast, and $\eta_0$, the initial envelope-to-stream pressure contrast. We show results for $(\chi_0, \eta_0) = (10^3, 1)$, $(10^2, 1)$, and $(10^2, 10^2)$. In each panel, we label where the destruction criterion is met for different values of the mixing parameter $\alpha_{\rm m} = 0.03$ (red lines), $0.05$ (yellow lines), $0.1$ (green lines), and $0.3$ (blue lines). Visually, the mixing layer expands through the stream width at a location consistent with the destruction criterion for $\alpha_{\rm m} \sim 0.05$, while pressure equilibration is reached significantly earlier. Well before the stream is fully mixed into the envelope, its structure is heavily perturbed, which could significantly modify the nozzle shock and self-intersection dynamics.}
    \label{fig:stream_dis}
\end{figure*}

We calibrate the mixing parameter $\alpha_{\rm m}$ using 3D hydrodynamic simulations of streams falling through a hydrostatic envelope in a gravitational potential. These simulations are similar to earlier work on stream disruption in the cold mode accretion context \citep{Mandelker+2016, Padnos+2018, Mandelker+2019, Mandelker+2020, Kaul+2025, Yao+2026}. We focus on physics and regimes relevant for TDE debris streams, neglecting radiative diffusion (Sec.~\ref{sec:pres_eq}) and including the BH potential (Sec.~\ref{sec:tide_mix}). We describe our numerical methods in Appendix~\ref{sec:stream_disruption}. Each simulation is characterized by the initial stream-to-envelope density contrast $\chi_0 \equiv \rho_{\rm s} / \rho_{\rm e}$ and the initial envelope-to-stream pressure contrast $\eta_0 \equiv p_{\rm e} / p_{\rm s}$. In Figure~\ref{fig:stream_dis}, we show density and pressure slices through snapshots of three stream simulations with $(\chi_0, \eta_0) = (10^3, 1)$, $(10^2, 1)$, and $(10^2, 10^2)$.

After a few shock-crossing times, the perturbations become non-linear and the mixing layer penetrates into the stream. In each panel, we label where the integrated destruction reaches unity for different values of the mixing parameter. By visual inspection, the mixing layer expands through the stream width at a location consistent with the destruction criterion for $\alpha_{\rm m} \sim 0.05$. In the $\eta_0 = 10^2$ simulation, shocks equalize the stream and envelope pressures after a few $t_{\rm sh}$, after which the mixing proceeds nearly identically to the $\eta_0 = 1$ simulation. \citet{Yao+2026} found a similar result in their simulations of under-pressured streams. By visual inspection, the simulation is consistent with $f_{\rm eq} \simeq 3$.

\subsection{Hydrodynamic drag}
\label{sec:drag}

\subsubsection{Drag forces}

As the stream propagates through the envelope, its orbit is modified by hydrodynamic drag forces. These forces can be separated into components parallel and perpendicular to the stream axis. In the perpendicular direction, incoming envelope material pushes on the stream as it gets deflected, producing a force-per-unit-length
\begin{equation}
	f_{\rm drag, \perp} = 2 C_\perp H \rho_{\rm e} v_\perp^2
\end{equation}
where $C_\perp$ is the drag coefficient and $v_\perp$ is the perpendicular component of the relative velocity. For a hard cylindrical stream, the drag coefficient is $C_\perp = \int_{-1}^{1} \sqrt{1 - \mu^2} {\rm d} \mu = \pi / 2$.

In the parallel direction, the stream gets decelerated by shear stresses mediated by turbulent mixing. The turbulent shear stress at the stream-envelope interface is approximately $\tau_{\rm sh} \sim \rho_{\rm e} v_\parallel v_{\rm mix} = \alpha_{\rm m} \rho_{\rm e} v_\parallel^2$, which produces a force-per-unit-length,
\begin{equation}
	f_{\rm drag, \parallel} = 2 \pi H \tau_{\rm sh} = 2 \pi \alpha_{\rm m} H \rho_{\rm e} v_\parallel^2
\end{equation}

In the off state of the limit cycle, the head of the stream impacts the envelope and generates a bow shock, producing a force
\begin{equation}
	F_{\rm drag, head} = (1/2) \pi H^2 \rho_{\rm e} v_\parallel^2
\end{equation}
Over the entire stream trajectory of length set by the size of the envelope $\sim 2 R_{\rm e}$, the force from the stream head is smaller than that from shear stresses by a factor $\sim H / (8 \alpha_{\rm m} R_{\rm e})$, which is generally sub-unity, so this contribution to the parallel drag does not dominate. However, the energy dissipated by the stream head could affect the energetics near the BH during the short interval when the stream head passes near pericenter, since the relevant stream trajectory has length $\sim 4 r_{\rm p}$.

Consider an axisymmetric envelope with negligible radial velocity rotating prograde at a fraction $f_{\rm K}$ of Keplerian $v_{\rm K} = \sqrt{G M_\bullet / r}$, which we expect to be less than unity due to pressure and turbulent support. Approximating the stream orbit as radial, the relative velocity components can be identified as $v_\parallel = v_{\rm ff}$ and $v_\perp = f_{\rm K} v_{\rm K}$. Dividing the force-per-unit-length by the linear stream density $\lambda_{\rm s} \equiv \pi H^2 \rho_{\rm s}$, we get accelerations,
\begin{align}
	a_{\rm drag, \perp} =\ & \frac{f_\perp}{\lambda_{\rm s}} = \frac{2 C_\perp f_{\rm K}^2 v_{\rm K}^2}{\pi H \chi} = \frac{2 C_\perp f_{\rm K}^2}{\pi} \frac{G M_\bullet}{r^3} \frac{H}{Z} \label{eq:aperp} \\
	a_{\rm drag, \parallel} =\ & \frac{f_\parallel}{\lambda_{\rm s}} = \frac{2 \alpha_{\rm m} v_{\rm ff}^2}{H \chi} = 4 \alpha_{\rm m} \frac{G M_\bullet}{r^3} \frac{H}{Z}
\end{align}
For typical parameters $C_\perp = \pi/2$, $f_{\rm K} = 0.5$, and $\alpha_{\rm m} = 0.05$, the ratio of these accelerations is $a_{\rm drag, \perp} / a_{\rm drag, \parallel} = C_\perp f_{\rm K}^2 / 2 \pi \alpha_{\rm m} \simeq 1.25$, so the accelerations are comparable in magnitude. 

Drag accelerations modify the stream velocity on a timescale $t_{\rm drag} = v_{\rm ff} / a_{\rm drag} \propto (H/r)^{-1} r^{n}$. Unlike the destruction time (Eq.~\ref{eq:tdest}), the drag time depends on the stream width evolution. In the parallel direction, $t_{\rm drag}$ can be interpreted as the time required to decelerate the stream. Relative to the destruction timescale (Eq.~\ref{eq:tdest}), the deceleration timescale is $t_{\rm drag} / t_{\rm dest} = \sqrt{\chi} / 2$, which matches the result from the cloud-crushing literature \citep{Klein+1994}. This differs from the deceleration timescale reported by \citet{Mandelker+2019} for a cylindrical stream, which scales as $t_{\rm drag} \propto t_{\rm dest}$ in the $\chi \gg 1$ limit. However, they consider deceleration of the entire stream and mixing layer complex, whereas we focus on the deceleration of the coherent stream core.

For large density contrasts, this result implies that the stream is destroyed before being decelerated. However, that does not mean drag forces can be neglected, because a nearly parabolic orbit can be significantly modified by even a small velocity perturbation near pericenter.\footnote{The same reasoning applies to the velocity perturbations induced by in-plane pressure gradients at the nozzle shock estimated by \citet{Andalman+2026} as $\Delta v / v \sim 10^{-5}$. The fractional orbital energy perturbations are larger by a factor $\sim 4 (a / r_{\rm p}) \sim \mathcal{O}(10^3)$, but remain small for their fiducial parameters.}

\subsubsection{Orbit perturbations}
\label{sec:orbit_per}

Gauss's planetary equations describe how orbital elements respond to perturbations by an external force. For a parabolic orbit to leading order in $r_{\rm p} / r$, the evolution equations for specific orbital energy $\varepsilon$, pericenter radius $r_{\rm p}$, and argument of periapse $\omega$ become,
\begin{align}
	\frac{{\rm d}\varepsilon}{|{\rm d}r|} =\ & -a_{\rm drag, \parallel} \label{eq:eps_gauss}\\
	\frac{{\rm d}r_{\rm p}}{|{\rm d}r|} =\ & \frac{2r}{v_{\rm ff}^2} \sqrt{\frac{r_{\rm p}}{r}} a_{\rm drag, \perp} \label{eq:rp_gauss}\\
	\frac{{\rm d}\omega}{|{\rm d}r|} =\ & \pm \frac{2}{v_{\rm ff}^2} a_{\rm drag, \perp} \label{eq:omega_gauss}
\end{align}
where in Equation~\ref{eq:omega_gauss}, $-$ and $+$ correspond to the inbound and outbound portions of the orbit respectively. The change in sign implies that drag forces do not induce any net apsidal precession over an orbit, although in practice there will be some residual from envelope evolution. However, parallel drag makes the orbit more bound (Eq.~\ref{eq:eps_gauss}) and perpendicular drag moves the pericenter outward for a prograde envelope (Eq.~\ref{eq:rp_gauss}).

The drag accelerations cannot be evaluated without a model for the stream width evolution. Analytic arguments based on the restricted 3-body problem suggest that $H/r \propto r^{-m}$, where $m \simeq 0 - 0.5$ depending on the orbital dynamics \citep{Sari+2010, Bonnerot&Lu2022, Bonnerot+2022, Andalman+2026}, although this model breaks down near pericenter due to nozzle compression and does not capture how $m$ evolves along the stream trajectory. 

Furthermore, the stream width evolution might differ after the stream comes into pressure equilibrium. As the stream samples the envelope's pressure profile $p_{\rm e} \propto r^{-(n+1)}$, it could maintain pressure equilibrium by adiabatically expanding or contracting rather than shocking. In this case, we find $m = 3(1-n)/8$, using $p_{\rm s} \propto \rho_{\rm s}^{\gamma} \propto r^{\gamma/2} H^{-2\gamma}$ and assuming $\gamma=4/3$ for a stream dominated by radiation pressure (Sec.~\ref{sec:pres_eq}). For shallow density profiles $n \lesssim 1$, this gives a similar evolution $m \lesssim 0.5$, while for steeper profiles, the stream is strongly compressed by the envelope at small radii. However, our stream mixing simulations (Sec.~\ref{sec:stream_mixing}) are more consistent with shock-driven rather than adiabatic equalization.

Integrating over the stream trajectory, the change in orbital energy is
\begin{equation}
	\Delta \varepsilon = -\oint a_{\rm drag, \parallel} |\dd r| = -\frac{4 \alpha_{\rm m}}{Z_0} \frac{G M_\bullet}{r_0} \frac{H_0}{r_0} \mathcal{I}_2
	\label{eq:delta_eps}
\end{equation}
where $H_0 \equiv H(r_0)$ and $\mathcal{I}_2 \equiv \oint (\rho_{\rm e} / \rho_0) \xi^{-(1/2 + m)} |\dd \xi|$ is another dimensionless integral over the stream trajectory. The change in orbital energy per decade scales as $|\dd \varepsilon| / |\dd \ln r| \propto r^{1/2 - n - m}$, so it is dominated by small (large) radii for $n + m > 1/2$ ($n + m < 1/2$).

Changes in orbital energy modify the self-intersection dynamics when the corresponding apocenter radius becomes comparable to the self-intersection radius. When this occurs, the velocity of the stream at the self-intersection changes significantly by the vis-viva equation $v_{\rm si}^2 = 2 G M_\bullet (1/r_{\rm si} - 1 / r_{\rm a})$ and the outgoing stream starts to return on its second orbit before reaching the original self-intersection. In terms of orbital energy, this condition is met when $\Delta \varepsilon / \varepsilon_{\rm fb} > r_{\rm a} / r_{\rm si} - 1 = (t / t_{\rm si, sat})^{2/3}$, where $t_{\rm si, sat}$ is defined in Section~\ref{sec:limit_cycle} and we approximate $r_{\rm a} \simeq 2 a$. When $t \ll t_{\rm si, sat}$, only a small fractional energy loss is sufficient to change the dynamics, while at late times, the stream has to lose many times its original binding energy.

Integrating over the inbound portion of the stream trajectory, the change in pericenter radius is
\begin{equation}\begin{split}
	\Delta r_{\rm p} =\ & \int \frac{2r}{v_{\rm ff}^2} \sqrt{\frac{r_{\rm p}}{r}} a_{\rm drag,\perp} |\dd r|\\
	=\ & \frac{2C_\perp f_{\rm K}^2}{\pi Z_0} \sqrt{r_{\rm p} r_0} \frac{H_0}{r_0} \mathcal{I}_{3, \rm in}
	\label{eq:delta_rp}
\end{split}\end{equation}
where $\mathcal{I}_{3, \rm in} \equiv \int (\rho_{\rm e} / \rho_0) \xi^{1 - m} |\dd \xi|$ is a third dimensionless integral over the inbound stream trajectory.

The change in pericenter radius per decade in radius is $\dd r_{\rm p} / |\dd \ln r| \propto r^{2 - n - m}$, which is weighted towards large radii by a factor $r^{3/2}$ relative to the change in orbital energy due to a combination of the larger lever-arm and smaller stream velocity, which enhance angular momentum transfer. Because velocity perturbations due to drag are weak at large radii, this suggests that fractional changes in pericenter radius are typically smaller than fractional changes in orbital energy. In the limit $t \ll t_{\rm si, sat}$, the pericenter radius has no effect on the self-intersection dynamics because the streams always collide near orbital apocenter. In the limit $t \gg t_{\rm si, sat}$, the self-intersection radius becomes sensitive to changes in pericenter radius, with $\Delta r_{\rm si} / r_{\rm si} \approx 3 \Delta r_{\rm p} / r_{\rm p}$. 

In addition to modifying the stream orbit, drag also dissipates energy. Perpendicular drag dissipates the bulk motion of the envelope's rotation into thermal energy of the envelope, so it doesn't add to the envelope's total energy budget. However, parallel drag dissipates the bulk motion of the stream. By conservation of energy, the dissipated energy is $\dot{E}_{\rm drag} = -\dot{M}_{\rm fb} \Delta \varepsilon$ (where $\Delta \varepsilon$ is the change in the stream's orbital energy per equation \ref{eq:delta_eps}). The increase in thermal energy will eventually be canceled by the addition of bound material once the stream mixes into the envelope or gets reprocessed into a CIO. However, unlike mixing, there is a delay between the deposition of thermal energy and the deposition of mass. Furthermore, most of the drag energy is dissipated at small radii, where it might affect the accretion rate by producing outward pressure gradient forces.

\subsection{Envelope model}
\label{sec:env_model}

Stream-envelope interactions depend on the envelope's density profile along the stream trajectory. To help motivate a model for the density profile, we show results from a 3D hydrodynamic simulation of a TDE envelope fed by a limit-cycle-modulated CIO for typical TDE parameters $\beta = 2$ and $M_\bullet = 10^6~M_\odot$. This simulation is similar to earlier works that directly inject the CIO \citep{Bonnerot&Lu2020, Bonnerot+2021}, although we account for the temporal evolution of the self-intersection radius, the stream asymmetry, and the intermittency of the self-intersection. We describe our numerical methods and simulation set-up in Appendix~\ref{sec:injection_sim}. We neglect radiative cooling, motivated by the high scattering optical depths throughout most of the envelope $\tau \sim 10^2 - 10^3$ near peak fallback (Sec.~\ref{sec:rad_cool}).

\begin{figure*}
    \centering
    \includegraphics[width=1.0\linewidth]{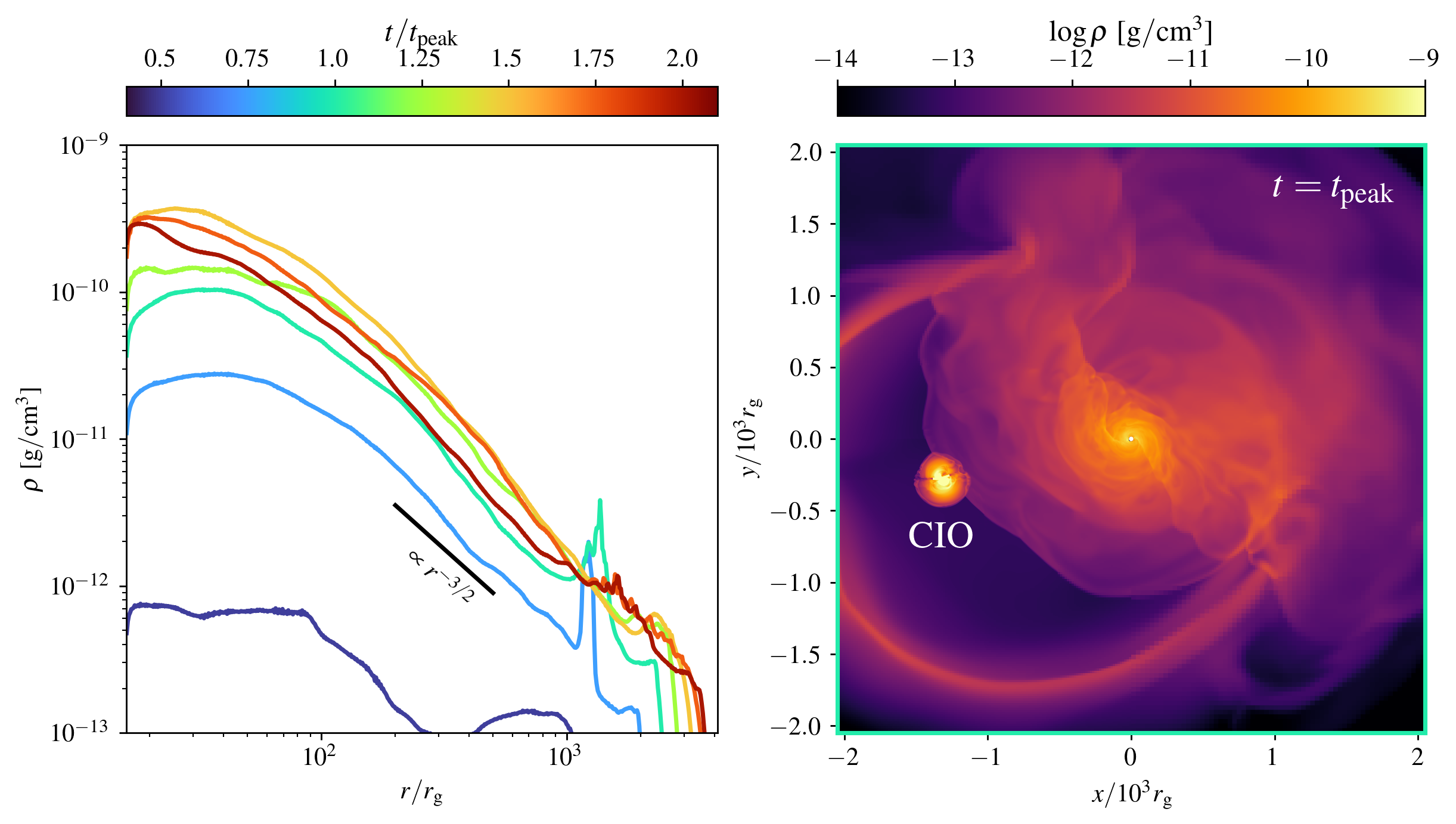}
    \caption{3D simulation of a TDE envelope fed by collision-induced outflows (App.~\ref{sec:injection_sim}). \textit{Left panel}: Spherically-averaged radial density profiles at times from $0.5-2~t_{\rm peak}$ indicated by the color bar. The density profiles are well-described by broken power laws, with a shallow or flat profile in the inner region ($\rho \propto r^{-a}, a \le 3/2$) and a steep profile in the outer region ($\rho \propto r^{-b}, b \ge 3/2$). \textit{Right panel}: Equatorial slice of the logarithmic density at $t_{\rm peak}$. The fallback debris has assembled into a quasi-spherical envelope. This simulation motivates the fiducial parameters in our envelope model. However, we caution that it is only an illustrative example, since it represents an idealized scenario with no stream-envelope mixing and does not capture the envelope evolution during the mixing stage at times $\gtrsim t_{\rm peak}$ (Figs.~\ref{fig:env_model}-\ref{fig:Zevol}).
    \label{fig:profile}}
\end{figure*}

In Figure~\ref{fig:profile}, we show spherically-averaged radial density profiles and an equatorial density slice near peak fallback. The density slice shows that the fallback debris has assembled into a quasi-spherical envelope. The snapshot occurs just after the start of a new limit cycle in the on state, so a dense quasi-spherical outflow is starting to emerge from the self-intersection point at $\sim 1400~r_{\rm g}$. The self-intersection point is surrounded by a large shock bubble left over from the previous limit cycle. A spiral shock develops in the inner accretion flow, consistent with other TDE debris disk simulations \citep{Bonnerot&Stone2021, Curd2021, Ryu+2023b, Huang+2024}; this may facilitate angular momentum transport. This TDE envelope simulation will be explored further in future work, but for now we focus only on the spherically-averaged density structure.

At large radii $\gtrsim 100~r_{\rm g}$, the envelope has a steep power-law profile with index $\sim 1.5$, consistent with a marginally bound outflow and with expectations from analytic models of super-Eddington accretion flows at low angular momentum \citep{Coughlin&Begelman2014, Begelman&Volonteri2017}. At small radii $\lesssim 100~r_{\rm g}$, the envelope has a flat or shallow power-law profile with index $0 - 1.5$. The envelope expands over time, but its radial extent starts to saturate near a couple peak fallback times. The envelope's outer radius lies at $10-30\times$ the break radius where the profile steepens. In some profiles, there is a density spike near the self-intersection radius due to the CIO.

These results are broadly consistent with previous 3D hydrodynamics simulations of TDE envelopes. \citet{Andalman+2022} report power-law slopes $1-1.5$ in the inner accretion flow and their plotted density profiles show a steeper decline at larger radii. Similarly, \citet{Huang+2024} and \citet{Huang+2026} report a broken power-law structure with slopes $1-1.5$ at small radii and $2-3$ at large radii, although at late times in their simulation the inner profile becomes inverted. A similar structure can be deduced from Figure~2 of \citet{Price+2024}.

Motivated by numerical simulations, we adopt a broken power-law density structure,
\begin{equation}
	\rho = \rho_0 \begin{cases}
	\xi^{-a} & 0 < \xi < 1\\
	\xi^{-b} & 1 < \xi < \xi_{\rm e}
	\end{cases}
	\label{eq:rho_prof}
\end{equation}
This splits the envelope into two regions separated by a break radius $r_0$: a shallow inner envelope and a steep outer envelope. Our previous analysis in this section using a single power law $\rho = \rho_0 \xi^{-n}$ still applies to this more general density profile because both regions share the same $r_0$, so they can be treated as separate power-law profiles with $n = a$ and $n = b$.

Normalizing to an envelope mass $M_{\rm e}$ gives $\rho_0 = C_\rho M_{\rm e} / r_0^3$, where
\begin{equation}
	C_\rho \equiv \frac{(3-a)(3-b)}{4 \pi f_{\rm geo}} \frac{1}{(3 - a) (\xi_{\rm e}^{3 - b} - 1) + 3 - b}
	\label{eq:rho0}
\end{equation}
and $f_{\rm geo}$ is an order-unity geometric factor accounting for the envelope's vertical structure. 

For simplicity, we assume that the envelope expands while maintaining the same radial structure. We set the envelope's radial scale using the mean specific orbital energy of the fallback,
\begin{equation}\begin{split}
	r_0(t) =\ & f_r \frac{\int_0^t \dot{M}_{\rm fb} \dd t'}{\int_0^t \dot{M}_{\rm fb}(t') / a(t') \dd t'}
	\label{eq:r0}
\end{split}\end{equation}
where $f_r$ accounts for uncertainty in the normalization and $a(t) = (G M_\bullet t^2 / 4 \pi^2)^{1/3}$ is the semi-major axis of the fallback. This captures the initial growth and later saturation of the envelope radius. In the limit $t \ll t_{\rm peak}$, we have $r_0 = f_r a(t) \propto t^{2/3}$, while in the limit $t \gg t_{\rm peak}$, we have $r_0 \simeq 2.~f_r a(t_{\rm peak})$.

Fallback supplies mass to the envelope, while accretion and outflows drain it. These processes are coupled through circularization and accretion feedback and remain poorly understood. Rather than build a detailed accretion and outflow model, we parameterize mass losses by a characteristic timescale $t_{\rm loss}$ and describe the envelope mass evolution by
\begin{equation}
	\dot{M}_{\rm e} = f_m \dot{M}_{\rm fb} - \frac{M_{\rm e}}{t_{\rm loss}}
\end{equation}
where $f_m$ accounts for mass that is promptly ejected. Using the initial condition $M_{\rm e}(0) = 0$, the solution is
\begin{equation}
	M_{\rm e}(t) = f_m e^{-t/t_{\rm loss}} \int_0^t e^{t'/t_{\rm loss}} \dot{M}_{\rm fb}(t') \dd t'
	\label{eq:Me}
\end{equation}
In our TDE envelope simulation, the mass evolution is consistent with a loss timescale in the range $1-10 t_{\rm peak}$.

In summary, our envelope model is parameterized by the density power law indices $0 \le a \le 3/2$ and $3/2 \le b \le 3$, the density correction for out-of-plane envelope structure $f_{\rm geo}$, the envelope radius normalization $f_r$, the envelope mass normalization $f_m$, the dimensionless outer radius of the envelope $\xi_{\rm e}$, and the characteristic loss timescale $t_{\rm loss} / t_{\rm peak}$.

\section{Model Predictions}
\label{sec:model}
In this section, we explore the implications of our circularization model developed in the previous section. In Section~\ref{sec:fid}, we define our fiducial TDE-envelope model. In Section~\ref{sec:evol}, we analyze its time evolution. In Section~\ref{sec:lim_to_mix}, we estimate the limit cycle to mixing transition time and its dependence on model parameters. In Section~\ref{sec:orbit_calc}, we estimate when orbital perturbations modify the self-intersection, supported by a semi-analytic calculation of how drag forces affect a more realistic stream described in Appendix~\ref{sec:affine_model}. In Section~\ref{sec:ener_diss}, we discuss the effects of parallel drag dissipation. 

\subsection{Fiducial TDE-envelope model}
\label{sec:fid}

For our fiducial envelope (Sec.~\ref{sec:env_model}), we take model parameters $a=0.5$, $b=1.5$, $f_{\rm geo} = 0.5$, $f_r = 0.05$, $f_m = 1$, $\xi_{\rm e} = 30$, and $t_{\rm loss} / t_{\rm peak} = 3$. The values for the density power-law exponents $a, b$, the radial normalization $f_r = 0.05$, and the dimensionless outer radius $\xi_{\rm e}$ are motivated by our TDE envelope simulation described in Appendix~\ref{sec:injection_sim} and shown in Figure \ref{fig:profile}. With these parameters, the density normalization is $C_\rho \simeq 1.5\times 10^{-3}$ (Eq.~\ref{eq:rho0}). For this envelope structure, stream destruction and angular momentum exchange by perpendicular drag are dominated by the outer envelope, while energy dissipation by parallel drag is dominated by small radii close to the BH.

The dimensionless integrals that quantify stream-envelope interactions through mixing and drag depend on BH mass and evolve over time through $\xi_{\rm p}$ and $\xi_{\rm si}$, but always remain in the ranges $\mathcal{I}_1 \simeq 5 - 10$, $\mathcal{I}_{\rm 1, in} \simeq 3 - 4$ (Eq.~\ref{eq:Dtot}), $\mathcal{I}_2 \simeq 1 - 9$ (Eq.~\ref{eq:delta_eps}), and $\mathcal{I}_{3, \rm in} \simeq 3-4$ (Eq.~\ref{eq:delta_rp}). We use $m = 0.5$ for the stream width evolution in $\mathcal{I}_2$ and $\mathcal{I}_3$, consistent with theoretical expectations for the inbound orbit \citep{Bonnerot+2022}. At BH mass $10^6~M_\odot$, $\mathcal{I}_1 \simeq 8$, $\mathcal{I}_{\rm 1, in} \simeq 4$, $\mathcal{I}_2 \simeq 7$, and $\mathcal{I}_{3, \rm in} \simeq 4$ are good representative values.

We evaluate the CIO deceleration, stream destruction, and pressure equalization criteria using $\Omega = \pi$, $\alpha_{\rm m} = 0.05$, and $f_{\rm eq} = 3$ respectively. The values for $\alpha_{\rm m}$ and $f_{\rm eq}$ are motivated by our stream mixing simulations (Sec.~\ref{sec:stream_mixing}). 

For our fiducial TDE, we consider the disruption of a ZAMS solar-mass star with penetration factor $\beta = 2$, which is above the minimum $\beta \simeq 1.8$ required for a full disruption \citep{Coughlin&Nixon2022a}. We take the mass fallback rate $\dot{M}_{\rm fb}$ from the Stellar Tidal Disruption Events with Abundances and Realistic Structures (STARS) library of fallback rates \citep{LawSmith+2020} and assume a stellar radius $0.9012~R_\odot$ consistent with their ZAMS solar-mass model. 

\subsection{Time evolution}
\label{sec:evol}

\begin{figure*}
    \centering
    \includegraphics[width=0.8\linewidth]{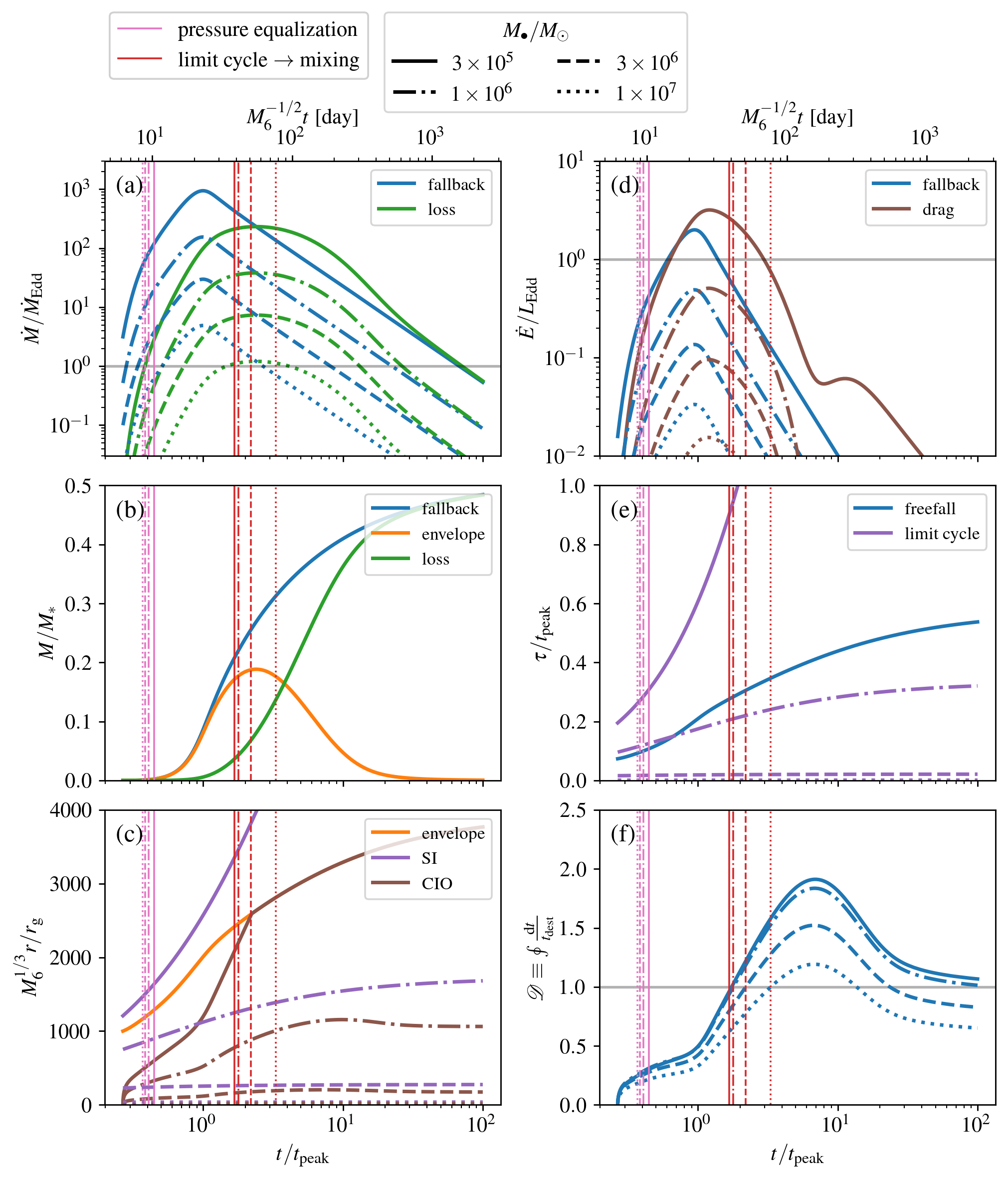}
    \caption{Envelope properties as a function of time for our fiducial TDE-envelope model with BH masses $3\times 10^5$ (solid lines), $10^6$ (dash-dotted lines), $3\times 10^6$ (dashed lines), and $10^7 M_\odot$ (dotted lines). Panel a: Rates of mass fallback (blue lines) and losses (green lines). Panel b: Integrated masses from fallback (blue line) and losses (green line), and the envelope mass (orange line). Panel c: The envelope outer radius (orange line), the self-intersection (SI) radius (purple lines), and the CIO deceleration radius (brown lines). Panel d: The rate of energy supplied by mass fallback (blue lines) and parallel drag dissipation (brown lines). Panel e: The freefall (blue line) and limit cycle (purple lines) timescales. Panel f: The integrated destruction (blue lines). In all panels, we show the pressure equalization (vertical pink lines) and limit cycle to mixing transition (vertical red lines) times for our fiducial equalization $f_{\rm eq} = 3$ and mixing $\alpha_{\rm m} = 0.05$ parameters. In panels b, c, and e, some curves for different BH masses coincide. In panel c, we rescale the $y$-axis by BH mass.}
    \label{fig:env_model}
\end{figure*}

In Figure~\ref{fig:env_model}, we show the time evolution of our fiducial TDE-envelope model (Sec.~\ref{sec:fid}) with BH masses $3\times 10^5$, $10^6$, $3\times 10^6$, and $10^7 M_\odot$. We note that the $10^7~M_\odot$ case falls outside of our range of validity with $r_{\rm p} / r_{\rm g} \simeq 5$ (Sec.~\ref{sec:background}). The fallback rate peaks at a time of $23~M_6^{1/2}~{\rm days}$ and a rate of $155~ M_6^{-3/2}~\dot{M}_{\rm Edd}$ (panel a), so disruptions by lower mass BHs are increasingly super-Eddington. Mass loss is delayed and extended relative to mass fallback: the mass loss rate peaks $2.4\times$ later than the fallback rate and at $0.24\times$ the rate. 

The rapid increase in mass fallback near peak produces a commensurate increase in envelope mass (panel b). The envelope mass peaks at $0.19~M_\odot$ before turning over near the time that the mass loss rate peaks. The envelope outer radius initially grows $\propto t^{2/3}$ with the semi-major axis of the most recent fallback (panel c). After the peak fallback time, the mass budget is dominated by earlier fallback and the envelope growth slows. 

The stream equalizes pressure before reaching pericenter well before peak fallback at $0.4~t_{\rm peak}$ for all BH masses. Pressure equalization is slightly more efficient at higher BH masses because the stream swings closer to the horizon on its pericenter passage and samples higher densities, but the BH mass dependence is weak.

Limit cycle dynamics depend strongly on the degree of relativistic apsidal precession, and therefore on BH mass (panels c and e). In the $3 \times 10^5~M_\odot$ BH case, the streams collide near orbital apocenter outside of the envelope radius and the limit cycle timescale is comparable to the peak fallback time. The CIO must fall back towards the envelope before decelerating and shocking near the envelope's surface. In the $\ge 3\times 10^6~M_\odot$ BH cases, the streams collide deep inside the envelope, the limit cycle timescale is rapid, and the CIO decelerates and shocks near the self-intersection site. In the intermediate $10^6~M_\odot$ case, the streams collide in the outer envelope and the CIO shocks at progressively larger radii until the envelope starts losing mass.

The system transitions from the limit cycle to destruction stage when the integrated destruction exceeds unity (panel f). At higher BH masses, the self-intersection occurs closer to the BH and destruction accumulates along a shorter trajectory, resulting in a later transition. For BH masses $3\times 10^5$, $10^6$, $3\times 10^6$, and $10^7~M_\odot$, the transition times are $1.7$, $1.8$, $2.2$, and $3.3~t_{\rm peak}$ respectively. The BH mass dependence is weak when the self-intersection occurs beyond the break radius $M_\bullet \lesssim 10^6~M_\odot$ where most of the destruction accumulates.

After the transition, our model predicts that the limit cycle stops. The stream is completely destroyed on the outbound portion of its orbit before reaching the self-intersection. As the stream-envelope density contrast decreases, mixing becomes more efficient and the stream gets destroyed earlier along its trajectory. At times $\gtrsim 10~t_{\rm peak}$, envelope mass loss makes stream mixing less efficient and the trend reverses. For this fiducial TDE-envelope model, the stream never gets completely destroyed before pericenter. However, in set-ups with more efficient mixing, the stream can be destroyed before pericenter, shutting off the nozzle entirely.

\subsection{Limit cycle to destruction transition}
\label{sec:lim_to_mix}

For our fiducial parameters, we find $\dd \mathcal{D} / |\dd \ln r| \propto r^{1/2}$ in the inner envelope and $\dd \mathcal{D} / |\dd \ln r| = {\rm const}$ in the outer envelope (Sec.~\ref{sec:stream_mixing}), so the stream is most efficiently destroyed by perturbations seeded in the outer envelope. Approximating $\dot{M}_{\rm fb} \approx \dot{M}_{\rm peak} (t / t_{\rm peak})^{-5/3}$ and using Equation~\ref{eq:Z}, the destruction criterion (Eq.~\ref{eq:Zcrit}) is satisfied at fallback time
\begin{equation}
	t_{\rm crit} / t_{\rm peak} \simeq 2.0~C_{\rho, -3}^{-3/5} M_{\rm e, 0.2}^{-3/5} \lambda_{0.05}^{9/10} \alpha_{0.05}^{-6/5} I_{8}^{-6/5}
	\label{eq:tcrit}
\end{equation}
where $C_{\rho, -3} \equiv C_\rho / 10^{-3}$ is the normalized density pre-factor (Eq.~\ref{eq:rho0}), $M_{\rm e, 0.2} \equiv M_{\rm e} / 0.2 M_*$ is the normalized envelope mass, $\lambda_{0.05} \equiv \lambda / 0.05$ with $\lambda \equiv r_0 / a_{\rm peak}$, $\alpha_{0.05} \equiv \alpha_{\rm m} / 0.05$ is the normalized mixing parameter, and $I_{8} \equiv \mathcal{I}_1 / 8$ is the normalized destruction integral. These parameter choices represent typical values near peak fallback in our fiducial envelope model. This implies that the system transitions from the limit cycle to stream destruction stage after a couple peak fallback times. 

Due to the uncertainty in the envelope model, the transition can be moved before or after peak by a factor of several for reasonable choices of parameters. Our estimate here is only accurate when $t_{\rm peak} \lesssim t_{\rm crit} \lesssim 3 t_{\rm loss}$, since our approximate fallback rate does not include the rising portion and after a few loss timescales the envelope mass drops significantly.

The transition time only depends weakly on BH mass through $t_{\rm loss} / t_{\rm peak}$ and $\mathcal{I}_1$. In particular, $\mathcal{I}_1$ decreases with increasing BH mass, delaying the transition (Section~\ref{sec:evol}). However, our model neglects radiative cooling, which is expected to gradually deplete the envelope's energy budget \citep{Metzger2022, Tuna+2026} and introduces an explicit BH mass dependence into the problem (Sec.~\ref{sec:rad_cool}). Our envelope model is most appropriate for lower mass BHs $\lesssim 10^7 M_\odot$, for which $t_{\rm Edd} \gg t_{\rm peak}$ such that the envelope is optically thick.

\begin{figure}
    \centering
    \includegraphics[width=\linewidth]{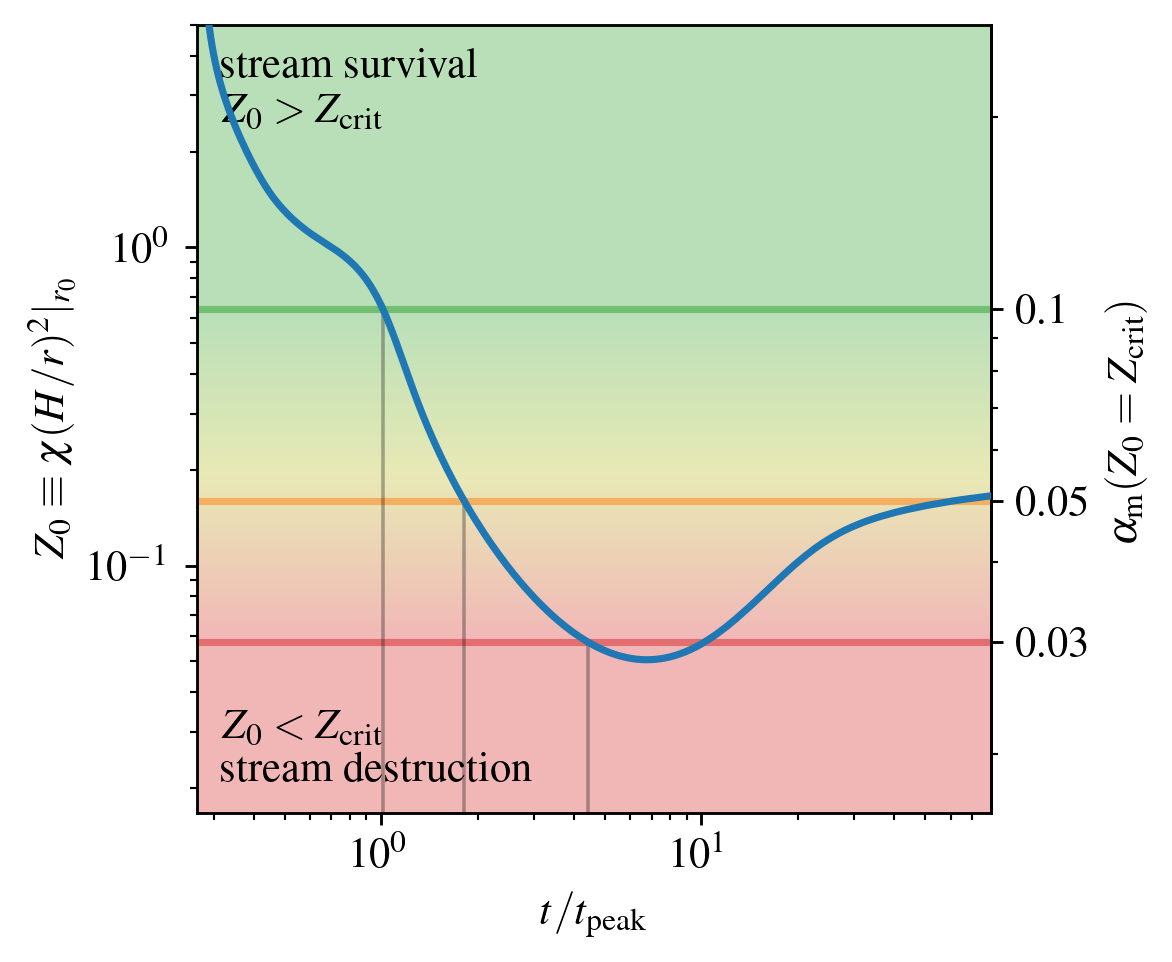}
    \caption{The dimensionless survival parameter (Eq.~\ref{eq:Z}) as a function of time for a fiducial TDE-envelope model, approximating the dimensionless destruction integral $\mathcal{I}_1 = 8$ as a constant in time. In the red region $Z_0 < Z_{\rm crit}$, the stream is destroyed and mixed into the envelope. In the green region $Z_0 > Z_{\rm crit}$, the stream survives, producing a limit cycle. In the blended region, stream survival is uncertain up to the mixing parameter $\alpha_{\rm m}$, whose value we show on the secondary $y$-axis at corresponding $Z_{\rm crit}$ (Eq.~\ref{eq:Zcrit}). For $\alpha_{\rm m} \in \{0.03, 0.05, 0.1\}$, we show the corresponding $Z_{\rm crit}$ (faded horizontal lines). These estimates suggest that the stream mixes into the envelope with a few peak fallback times.}
    \label{fig:Zevol}
\end{figure}

In Figure~\ref{fig:Zevol}, we show the survival parameter (Eq.~\ref{eq:Z}) as a function of time for our fiducial TDE-envelope model, approximating $\mathcal{I}_1 = 8$ as a constant in time. When $Z_0$ falls below $Z_{\rm crit}$, the stream mixes into the envelope rather than producing a limit cycle. Depending on the value of the mixing parameter, the transition time can change significantly. For mixing parameters $\alpha_{\rm m}= 0.03-0.1$, the transition times range from $t_{\rm crit}/t_{\rm peak} \simeq 1.0-4.4$. For mixing parameters below this range, accretion and outflows could drain the envelope before it destroys the stream. However, our envelope model becomes inaccurate at late times so it's not clear whether this can occur in practice.

\subsection{Effect of orbit perturbations}
\label{sec:orbit_calc}

For our fiducial parameters, we find $|\dd \varepsilon| / |\dd \ln r| \propto r^{-m}$ in the inner envelope, so the change in orbital energy is dominated by small radii where the accretion flow is likely turbulent and deviates significantly from our assumed profile. The integral in Equation~\ref{eq:delta_eps} can be approximated by its value near pericenter, where the stream travels a distance $\sim 4 r_{\rm p}$. Under this approximation, the change in orbital energy is
\begin{equation}\begin{split}
	\Delta \varepsilon / \varepsilon_{\rm fb} \simeq 1.3~& \alpha_{0.05} C_{\rho, -3} M_{\rm e, 0.2} \lambda_{0.05}^{-5/2}\\
	& H_{\rm p, *} \rho_{*, \odot}^{1/3} (\beta/2) M_6^{-1/3} (t / t_{\rm peak})^{7/3}
	\label{eq:deps_est}
\end{split}\end{equation}
where $\varepsilon_{\rm fb} \equiv -1/2 (2\pi G M_\bullet / t)^{2/3}$ is the specific orbital energy at fallback and $H_{\rm p, *} \equiv H(r_{\rm p}) / R_\odot$. In Section~\ref{sec:orbit_per}, we argued that the change in orbital energy modifies the self-intersection dynamics when $\Delta \varepsilon / \varepsilon_{\rm fb} > (t / t_{\rm si, sat})^{2/3}$. Using Equation~\ref{eq:deps_est}, this implies that perturbations to the orbital energy modify the self-intersection dynamics at times after
\begin{equation}\begin{split}
	t_{\rm orb} \simeq 1.1~&\alpha_{0.05}^{-3/5} C_{\rho, -3}^{-3/5} M_{\rm e, 0.2}^{-3/5} \lambda_{0.05}^{3/2}\\
	& H_{\rm p, *}^{-3/5} \rho_{*, \odot}^{2/5} (\beta/2)^{6/5} M_6^{6/5} t_{\rm peak}
\end{split}\end{equation}
Unlike stream destruction, the effect of orbit perturbations depends explicitly on BH mass. 

For our fiducial parameters, $t_{\rm orb} < t_{\rm crit}$, so the stream may be modified by drag before the transition to the destruction stage. However, for different parameters, the order can be reversed, such as increasing the BH mass or envelope radius. Either way, orbital perturbations during the destruction stage can change when and where energy and angular momentum are deposited in the envelope. 

To account for the non-radial stream trajectory, the envelope evolution during the stream orbit, and the back-reaction of drag on the orbit, we do a more detailed calculation by coupling our drag prescription and fiducial envelope model to the semi-analytic stream affine model, which describes the hydrodynamic evolution of stream cross sections using linear expansions about the orbit \citep{Kochanek1994, Bonnerot+2022, Andalman+2026}. We describe our implementation in Appendix~\ref{sec:affine_model}, highlighting departures from previous work.

\begin{figure}
    \centering
    \includegraphics[width=\linewidth]{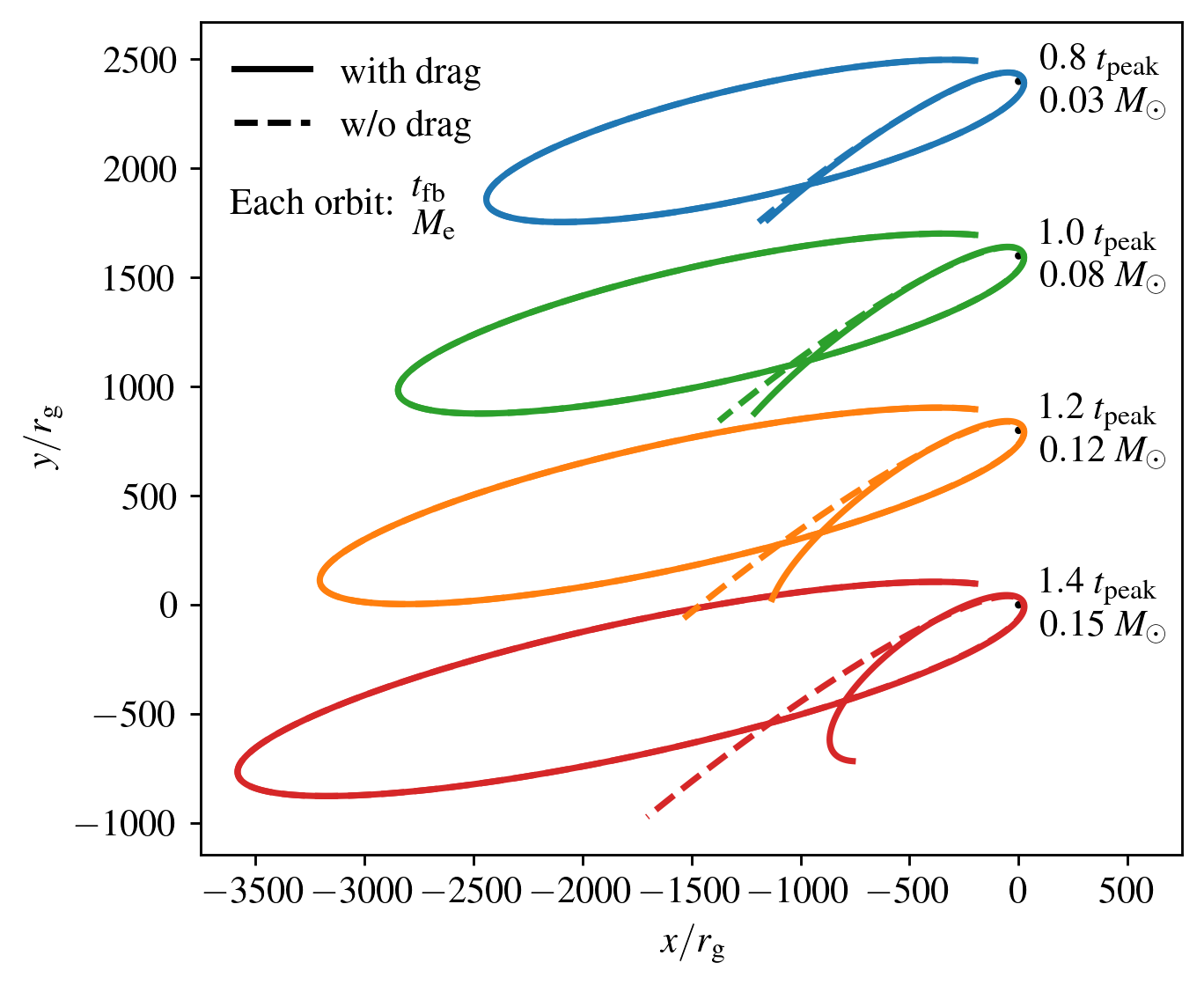}
    \caption{Trajectories of debris stream fluid elements from a semi-analytic model coupling a pseudo-Newtonian gravitational potential, our fiducial TDE-envelope model, and hydrodynamic drag forces (App.~\ref{sec:affine_model}). We show 4 stream slices at different fallback times relative to peak: 0.8 (blue lines), 1.0 (green lines), 1.2 (orange lines), and 1.4 (red lines). For each fluid element, we show the trajectory with drag forces (solid lines) and without drag forces (dashed lines). The fallback time and envelope mass are annotated to the right of each orbit. At $0.8~t_{\rm peak}$, drag forces do not noticeably affect the orbit. At $1.4~t_{\rm peak}$, drag forces significantly perturb the orbit by removing orbital energy and adding angular momentum. }
    \label{fig:orbits}
\end{figure}

In Figure~\ref{fig:orbits}, we show the orbital evolution for 4 stream slices at fallback times before and after peak fallback for our fiducial TDE. For each stream slice, we show the trajectory with and without drag forces. At a fallback time $0.8 t_{\rm peak}$, drag forces do not noticeably affect the orbit. However, at $1.4 t_{\rm peak}$, parallel drag forces remove enough orbital energy to shrink the semi-major axis by about a factor of 4 relative to its original value. Perpendicular drag forces also increase the pericenter radius, but not by enough to significantly change the relativistic apsidal precession angle. However, for a more relativistic TDE, perpendicular drag forces would have a stronger effect. This numerical experiment verifies our earlier results that drag forces can strongly perturb the orbit near the transition to the mixing stage, and that perturbations from parallel drag forces perturb the orbit more efficiently than perpendicular drag forces.

\subsection{Energy dissipation}
\label{sec:ener_diss}

In panel d of Figure~\ref{fig:env_model}, we compare the rates of energy supplied by mass fallback and parallel drag dissipation. The fallback energy rate $\dot{E}_{\rm fb} = |\varepsilon_{\rm fb}| \dot{M}_{\rm fb}$ represents the energy required to unbind the debris and launch an outflow and scales as $\dot{E}_{\rm fb} / L_{\rm Edd} \propto M_\bullet^{-7/6}$ at fixed $t / t_{\rm peak}$. 

Unlike energy dissipation associated with mixing or the self-intersection, parallel drag dissipation $\dot{E}_{\rm drag} = -\Delta \varepsilon \dot{M}_{\rm fb}$ dissipates stream energy into the envelope without depositing mass (Sec.~\ref{sec:orbit_per}), and therefore can modify the spatial distributions of mass and energy in the envelope. Drag dissipation is strongest at small radii, so it heats the inner accretion flow, which could suppress accretion by driving pressure gradients. 

We have $\Delta \varepsilon / \varepsilon_{\rm fb} \propto M_\bullet^{-1/3}$ (Eq.~\ref{eq:deps_est}), so the parallel drag dissipation rate scales as $\dot{E}_{\rm drag} / L_{\rm Edd} \propto M_\bullet^{-3/2}$. This scaling is steeper than $\dot{E}_{\rm fb} / L_{\rm Edd} \propto M_\bullet^{-7/6}$, so parallel drag dissipation more easily unbinds fallback material at lower BH masses (see Fig. \ref{fig:env_model}d).  However, $\dot{E}_{\rm drag} > \dot{E}_{\rm fb}$ does not imply that the drag dissipation generically unbinds the envelope, since most of the  work done by drag occurs at small radii while most of the envelope's mass is at large radii. In addition, the envelope's total energy returns to its original value once the stream material joins the envelope through mixing or self-intersections. It's possible that drag dissipation is more effective at unbinding the envelope at lower BH masses, where the longer limit cycle results in larger spatial and temporal delays between energy and mass deposition.

\section{Additional Physical Considerations}
\label{sec:physics}
In this section, we work through additional physical considerations that affect our results, including pressure equalization (Sec.~\ref{sec:pres_eq}), stream fanning (Sec.~\ref{sec:fanning}), tidal gravity (Sec.~\ref{sec:tide_mix}), magnetic fields (Sec.~\ref{sec:bfields}), and radiative losses (Sec.~\ref{sec:rad_cool}).

\subsection{Effects of pressure equalization}
\label{sec:pres_eq}

Our stream mixing simulation at high pressure contrast indicates that stream pressure equalizes on a few shock-crossing times (Sec.~\ref{sec:stream_mixing}), which is faster than the destruction time by a factor $\sim f_{\rm eq} \alpha_{\rm m}$. Therefore, we expect the stream to get shocked into pressure equilibrium with the envelope shortly after the envelope forms.

Estimating the pressure in a hydrostatic envelope as $p_{\rm e} \sim \rho_{\rm e} c^2 (r_{\rm g} / r)$ and assuming that the envelope is dominated by radiation pressure, its temperature is $T_{\rm e} \sim 4\times 10^5 \rho^{1/4}_{-11} (r/r_{\rm g})^{-1/4}_{100}~{\rm K}$, where $\rho_{-11} \equiv \rho_{\rm e} / 10^{-11}~{\rm g/cm^3}$ and $(r/r_{\rm g})_{100} \equiv r/100 r_{\rm g}$ are normalized to typical values in the envelope (Fig.~\ref{fig:profile}). Because the stream is more dense than the envelope, its temperature in pressure equilibrium is at most $T_{\rm e}$. Therefore, evaluating the stream gas pressure at $T_{\rm e}$ provides an upper bound on the actual stream gas pressure. Comparing $p_{\rm gas, s}(T_{\rm e})$ to the envelope pressure $p_{\rm e}$, we find $p_{\rm gas, s}(T_{\rm e}) / p_{\rm e} \sim 0.06 \chi_4 \rho_{-11}^{1/4} (r/r_{\rm g})_{100}^{3/4}$, where $\chi_4 \equiv \chi / 10^4$. Therefore, gas pressure cannot be the dominant contribution in pressure equilibrium, and the stream must be dominated by radiation pressure instead. Evaluating the stream temperature in pressure equilibrium more carefully from our fiducial TDE-envelope model, we reach the same conclusion that the shocked stream is dominated by radiation pressure. 

In this limit, the stream-envelope temperature contrast is small, suppressing energy exchange by radiative diffusion, even if the photon diffusion time is short compared to the orbital time. This disfavors the condensation of mixed material onto the stream, which can suppress stream destruction in the galactic context \citep{Mandelker+2020, Gronke&Oh2023, Aung+2024, Kaul+2025}. The small temperature contrast also suppresses the radiative heating and evaporation of the stream that might otherwise occur in analogy to evaporation mediated by electron conduction in the cloud-crushing problem \citep{Cowie&McKee1977, McKee&Begelman1990, Orlando+2005, Burggen&Scannapieco2016}.

Another consequence of pressure equalization is that the nozzle might be easier to resolve, since the enhanced stream pressure can more effectively reverse the vertical collapse. At fixed vertical column density $\Sigma \equiv \rho H$ and collapse velocity $v_z$, pressure reverses the collapse when $v_z^2 \sim p / \rho \sim K (\Sigma / H_{\rm min})^{\gamma-1}$, where $K \equiv p / \rho^\gamma$. This implies that $H_{\rm min} \propto K^{1/(\gamma - 1)}$, so the stream height at the nozzle is highly sensitive to the upstream pressure, especially as the stream becomes more radiation-pressure dominated and $\gamma = 4/3$. Pressure equalization also reduces the Mach number of the stream to $\mathcal{M}_{\rm s} \sim \chi^{1/2}$, which also lowers the relative Mach number between neighboring resolution elements, potentially reducing the spurious dissipation associated with the transition from a diverging to converging in-plane velocity field at pericenter \citep{Nixon+2026}.

\subsection{Stream fanning}
\label{sec:fanning}

Stream destruction can be significantly enhanced on the outbound stream trajectory if the stream fans after passing through pericenter. Although recent work suggests that stream fanning is unlikely in the early stages of a typical TDE around a $10^6~M_\odot$ BH \citep{Bonnerot&Lu2022, Andalman+2026, Kubli+2026, Hu+2026}, it remains unclear whether the messier flow near pericenter induced by partial stream mixing could produce fanning through oblique shocks that tap into the orbital energy or angular momentum exchange with the envelope. In relativistic disruptions, stream fanning may also be induced by differential apsidal precession across the width of the stream \citep{Evans&Kochanek1989, Gafton&Rosswog2019}, which introduces a spread in arguments of periapse $\Delta \delta \omega \simeq 0.1^\circ \beta^2 M_6^{1/3} (\Delta r_{\rm p} / R_\odot)$ \citep{Bonnerot&Lu2022, Andalman+2026}, which can easily dominate the in-plane stream width near the self-intersection radius.

Let $H$ and $W$ be the vertical and in-plane radii of the stream. Compared to a stream with $W \sim H$, the destruction time (Eq.~\ref{eq:tdest}) for a stream with $W \gg H$ is shorter by a factor $2 (W / H)^{-1/2}$. The factor $(W / H)^{-1/2}$ is because the mixing layer only needs to spread through the shorter of the two radii, but the stream density is reduced by the larger in-plane radius. The factor $2$ accounts for the change from a cylindrical geometry $W \sim H$ to a slab-like geometry $W \gg H$ (Eqs. 17-18 of \citealt{Mandelker+2019}, assuming a small initial perturbation). However, in the non-linear stage, the mixing process may differ qualitatively between the two geometries. In cylinders, the non-linear stage produces vigorous turbulence that efficiently mixes material into the background within a sound-crossing time. In slabs, the material breaks up into discrete blobs that persist for many sound-crossing times \citep{Mandelker+2019}. If stream fanning occurs, we expect the system to transition to the mixing stage earlier than predicted by our model. However, the mixing of fanned streams deserves detailed study.

\subsection{Tidal gravity}
\label{sec:tide_mix}

\citet{Aung+2019} show that self-gravity can stabilize the stream against the KHI in the surface mode regime. \citet{Bonnerot+2016b} argue that tidal gravity has a similar effect. However, no work has directly investigated how transverse forces affect stream stability in the body mode regime. Tidal stretching might also modify the growth of unstable modes by continuously shifting their longitudinal wavenumbers, so any given perturbation only spends a finite time at the critical wavenumber $k H \sim 0.3 - 0.6$ identified by \citet{Mandelker+2019}.

We characterize the importance of tides by comparing the tidal frequency $\Omega_{\rm t} \equiv \sqrt{G M_\bullet / r^3}$ with the sound-crossing frequency $\Omega_{\rm sc} = c_{\rm s} / H$, since body modes are carried by acoustic waves:
\begin{equation}
	\frac{\Omega_{\rm t}^2}{\Omega_{\rm sc}^2} = \frac{G M_\bullet}{r^3} \frac{H^2}{c_{\rm s}^2} = \frac{1}{2} \mathcal{M}_{\rm ff}^2 Z
\end{equation}
where we assume that the stream is in pressure equilibrium. In Section~\ref{sec:sdest}, we argue that the Mach number $\mathcal{M}_{\rm ff} \sim 2$. However, after early times we have $Z_0 \ll 1$ (Fig.~\ref{fig:Zevol}), so we don't expect tides to affect body modes near the break radius (where the destruction is concentrated) during most of the evolution. However, the survival parameter increases at small radii (Eq.~\ref{eq:Z}), so tides may affect mixing at small radii, where parallel drag dissipation is concentrated, which should be investigated in future work.

We ran a version of the stream mixing simulations described in Appendix~\ref{sec:stream_disruption} without transverse tidal forces, by replacing the gravitational acceleration $\vb{a}_{\rm g} = - G M_\bullet \vu{r} / r^2$ with $\vb{a}_{\rm g} = -G M_\bullet \vu{z} / z^2$, where $\vu{z}$ is aligned with the radial trajectory of the stream. This change had no significant effect on the stream mixing process, consistent with our expectations from the above calculation.

\subsection{Magnetic fields}
\label{sec:bfields}

If the disrupted star has an initial magnetic field of amplitude $B_0$, then flux conservation implies that the debris stream will have a magnetic field of amplitude $B = B_0 R_*^2 / H^2$ \citep{Bonnerot&Lu2022} aligned with the stream body \citep{Bonnerot+2017, Guillochon&McCourt2017}. For strong seed fields $B_0 \gtrsim 10~{\rm kG}$, \citet{Pacuraru+2025} find that magnetic pressure support enhances the stream width, increasing the nodal precession required for the stream to miss its self-intersection and making the CIO less optically thick, similar to the effects of hydrogen recombination \citep{Andalman+2026, Pacuraru+2026}. 

After the stream encounters the envelope and shocks into pressure equilibrium (Sec.~\ref{sec:pres_eq}), the gas and radiation pressures increase, making magnetic pressure less dynamically important, although the field amplitude can temporarily increase by factors of several due to shock compression. However, even a weak field in the stream could resist mixing \citep{Berlok&Pfrommer2019, Ledos+2024, Kaul+2025}, potentially delaying the transition away from the limit cycle. Using linear theory, \citet{Berlok&Pfrommer2019} find that aligned magnetic fields enhance the KHI growth rate, opposite the behavior in the surface mode regime. However, once the instability becomes non-linear, mixing is suppressed so magnetic fields ultimately promote stream survival. They find that the stream destruction time is enhanced by a factor $2$ and $8$ for plasma beta $\beta_{\rm pl} \equiv p_{\rm thm} / p_{\rm mag} = 10$ and $1$ respectively.

Evaluating the total pressure of the pressure-equalized stream at the break radius where mixing is most efficient (Sec.~\ref{sec:stream_mixing}), the total pressure is $p_{\rm thm} + p_{\rm mag} \sim C_\rho G M_\bullet M_{\rm e} / r_0^4$. Therefore, the plasma beta is
\begin{equation}\begin{split}
	\beta_{\rm pl} + 1 =\ & 8\pi C_\rho \frac{G M_\bullet M_{\rm e}}{r_0^4 B_0^2} \left( \frac{H}{R_*} \right)^4\\
	\simeq\ & 3\times 10^{14}~C_{\rm \rho, -3} \lambda_{0.05}^{-4} M_{\rm e, 0.2} M_6^{-5/3}(H/R_*)_{10}^4 (B_0/{\rm G})^{-2}
\end{split}\end{equation}
where $(H / R_*)_{10} \equiv (H / R_*) / 10$ and we've assumed $M_* = M_\odot$.

The magnetic field amplitudes in stellar interiors are poorly constrained by observation and may vary dramatically with stellar mass and evolutionary stage \citep{Braithwaite&Spruit2017}. For Sun-like stars, a reasonable range is $10 - 10^5~{\rm G}$, with the lower bound from surface field measurements and the upper bound motivated by helioseismology \citep{Antia+2000}. Even at the upper end of this range, $\beta_{\rm pl} \sim 3\times 10^4$ for our fiducial parameters, so we do not expect the stream magnetic field to suppress mixing near the break radius. However, magnetic fields could be more important for thinner streams, more extended envelopes, or higher BH masses.

Existing global TDE simulations including magnetic fields find that they are not dynamically important in the envelope; Maxwell stresses are subdominant to Reynolds stresses \citep{Sadowski+2016, Curd2021, Meza+2025}. However, these results should be re-evaluated as our understanding of the envelope structure improves, given the possibility of field amplification via dynamo action. The magnetic field in the envelope can also modify stream-envelope interactions. Magnetic draping increases the effective area for momentum exchange \citep{Kelley+2014, McCourt+2015, Kaul+2025}, enhancing perpendicular drag for vertical fields and drag at the stream head for transverse fields. The Maxwell shear stress $\tau_{\rm sh, M} \sim \expval{B_\perp B_\parallel} / (4\pi)$ could dominate over the turbulent shear stress $\tau_{\rm sh, turb} \sim \alpha_{\rm m} \rho_{\rm e} v_\parallel^2$ (Sec.~\ref{sec:stream_mixing}), possibly enhancing parallel drag. Since $\alpha_{\rm m} \ll 1$, this condition might be satisfied even if magnetic fields do not reach equipartition with the ram pressure of the stream. However, the net effect is uncertain given magnetic suppression of shear instabilities. Future work should perform dedicated simulations of magnetized stream-envelope interactions, following up on \citet{Kelley+2014}.

\subsection{Radiation}
\label{sec:rad_cool}

Radiation hydrodynamics simulations show that the debris still forms an extended envelope, despite radiative energy losses \citep{Bonnerot+2021, Huang+2024, Huang+2026, Meza+2025, Steinberg&Stone2024}. However, radiation transport likely modifies the envelope structure relative to our model, which was motivated by the adiabatic TDE envelope simulation described in Appendix~\ref{sec:injection_sim}. Given the densities in Figure~\ref{fig:profile}, the typical scattering optical depths are $\tau \sim 10^2 - 10^3$ throughout most of the envelope, placing the scattering photosphere near the envelope's edge. However, radiative diffusion becomes efficient relative to advection outside the trapping radius $r_{\rm tr} \sim 10^2 - 10^3~r_{\rm g}$ where $\tau \lesssim c/v$. 

Since most of the stream destruction and drag occur at radii $\lesssim r_{\rm tr}$, neglecting radiative diffusion is a reasonable first approximation. However, we expect material at larger radii to gradually lose radiation pressure support and fall to smaller radii, making the density profile more centrally concentrated and enhancing stream-envelope interactions. At higher BH masses, radiative diffusion may influence the envelope structure even more strongly, since fallback is less super-Eddington.

We have focused on times near and somewhat after peak when the envelope is continuously heated by circularization and accretion feedback. As the fallback rate declines, radiative cooling becomes a significant energy sink and the envelope is expected to cool and collapse into a compact disk \citep{Metzger2022, Curd+2026, Tuna+2026}, which has been used as a model for the late-time optical/UV plateau \citep{Mummery&Balbus2020}. Turbulent advection of energy towards a low-density polar funnel may accelerate the envelope's collapse relative to expectations based on radiative diffusion in spherical symmetry \citep{Tuna+2026}. We do not model this transition but note that the radial and vertical contraction of the envelope could increase densities in the midplane, further enhancing stream-envelope interactions.

\section{Summary and Discussion}
\label{sec:discussion}
Our model predicts that in the canonical TDE, circularization occurs in two stages. Initially, strong self-intersections between the ingoing and outgoing tidal debris streams result in a limit cycle that intermittently launches collision-induced outflows (CIOs), which shock and assemble into an extended envelope. As the envelope grows in mass, it shocks the stream into pressure equilibrium, perturbs its orbit through hydrodynamic drag, and erodes it through mixing and entrainment. Eventually, the stream is completely destroyed along its orbit, directly feeding the envelope and shutting off the limit cycle. We use work on the cloud-crushing problem and cold mode accretion, and our own hydrodynamics simulations, to motivate our stream-envelope interaction models.

The transition between stages occurs at time $t_{\rm crit}$ (Eq.~\ref{eq:tcrit}), which is a couple peak fallback times for our fiducial model parameters but in general can range from a fraction to several peak fallback times depending on the envelope model and mixing efficiency. We divide our discussion into implications for theory (Sec.~\ref{sec:theory_imp}), numerical simulation (Sec.~\ref{sec:sim_imp}), and observation (Sec.~\ref{sec:obs_imp}).

\subsection{Implications for theory}
\label{sec:theory_imp}

TDEs differ from Bondi-like accretion flows due to the small energy-to-angular-momentum ratio, which matters in the super-Eddington regime where gas cannot efficiently cool and weakly bound material is trapped at large radii \citep{Coughlin&Begelman2014, Begelman&Volonteri2017}. The global mass, energy, and angular momentum budgets of the stream-envelope system only change through sources and sinks: fallback, accretion, outflows, and radiative losses. Stream-envelope interactions like mixing and drag move mass, energy, and angular momentum around, altering their spatial distributions. 

During the limit cycle stage, CIOs strongly redistribute energy and angular momentum \citep{Huang+2024}. Some material may be driven to low-energy or directly plunging orbits where it can accrete promptly, while other material may gain enough angular momentum to be rotationally supported far beyond the original circularization radius.  Quasi-periodic CIOs produce large-scale coherent perturbations to the envelope which may drive turbulence or bulk motions that could provide significant radial support. This differs from the assumption that TDE envelopes are supported solely by radiation pressure as often assumed in modeling \citep{Loeb&Ulmer1997, Ulmer+1998, Coughlin&Begelman2014, Metzger2022, Tuna+2026} and could decrease the radiative luminosity of the envelope below Eddington.

The BH mass and penetration factor strongly affect self-intersection dynamics (Sec.~\ref{sec:limit_cycle}), and therefore the envelope structure during the limit cycle stage. Energy and angular momentum are more efficiently redistributed in the higher-energy self-intersections that occur in more relativistic TDEs. CIOs sourced from small radii produce a more isotropic distribution of gas around the BH than those sourced from large radii. These differences in envelope structure feed back on the stream-envelope interactions, which could introduce a stronger BH mass dependence in $t_{\rm crit}$ than our model captures. 

We emphasize that the limit cycle phase is not universal, since strong self-intersections can be avoided in TDEs with weak apsidal precession or strong nodal precession. In those cases, the early circularization process is more uncertain. However, as long as some process assembles the debris into an envelope, there will be stream-envelope interactions, suggesting that the mixing stage emphasized in this paper may be more universal.

Stream-envelope interactions also affect the spatial distributions of mass, energy, and angular momentum. Parallel drag transfers energy from the stream to the envelope without transferring mass and concentrates energy at small radii where dissipation is the strongest, driving steep pressure gradients which could suppress accretion. The parallel drag dissipation rate is comparable to the binding energy supplied by fallback (Fig.~\ref{fig:env_model}d), suggesting that drag is an important energy source in TDE envelopes. Perpendicular drag transports angular momentum from large radii where angular momentum exchange is most efficient, to wherever the stream is ultimately destroyed.

Compared to CIO material, we expect gas deposited by mixing to have narrow distributions in energy and angular momentum, since it is stripped directly off a coherent stream. Mixing preferentially occurs along the stream trajectory, which likely results in a highly aspherical distribution of mass. These distributions also evolve due to secular envelope processes that we do not model, like angular momentum transport by viscosity or spiral shocks and energy transport by turbulent advection or radiative diffusion.

Our models predict that the stream destruction stage begins within a few peak fallback times, before the onset of late-time optical/UV plateaus interpreted as the emergence of a thin, viscously-spreading disk \citep{Mummery+2024}. The expectation of a narrow angular momentum distribution during the mixing stage supports models in which the late-time disk has a specific angular momentum similar to that of the original disrupted star, if the secular processes mentioned above are inefficient.

Our analysis considers stream evolution, envelope evolution, mixing, and drag independently, but these processes are coupled together. Parallel drag reduces the energy available for mixing and self-intersections. The outgoing stream can deflect envelope material, effectively shadowing the incoming stream and protecting it from destruction and drag. We also expect the transition to stream destruction to modify the envelope structure. Our envelope model does not account for the transition; it is motivated by a hydrodynamic simulation fed by CIOs as we expect in the early limit cycle stage (Fig.~\ref{fig:profile}). During the destruction stage, the envelope is instead fed directly by mixing. 

\subsection{Implications for numerical simulations}
\label{sec:sim_imp}

Motivated by recent global simulations that resolve the nozzle dynamics \citep{Kubli+2026, Hu+2026} and localized simulations with reduced dimensionality \citep{Bonnerot&Lu2022, Andalman+2026}, we assume that the stream remains highly collimated after passing through the nozzle. This differs from many existing global simulations \citep[e.g.][]{Andalman+2022, Steinberg&Stone2024, Price+2024}, which show significant stream fanning and weaker self-intersections that don't necessarily produce a limit cycle. If there is a limit cycle, early circularization may differ substantially across BH masses, while if there is no limit cycle, there may be less variation \citep{Chan+2026}.

Stream fanning can be produced by under-resolved nozzle shocks and in many cases in the literature it is likely numerical rather than physical. However, it can also be introduced by physical mechanisms, which would enhance the rate at which the stream is mixed into the envelope by decreasing their density contrast, like differential apsidal precession in relativistic TDEs and pre-processing by stream-envelope interactions (Sec.~\ref{sec:fanning}). We suspect that a heavily perturbed stream like that shown in Figure \ref{fig:stream_dis} would respond differently to the nozzle shock than the unperturbed streams studied in previous work. This may accelerate stream-envelope mixing in the post-nozzle flow.

Even if the simulations produce accurate stream aspect ratios, they must also use high resolution along the stream trajectory to fully resolve the mixing process. Many global TDE simulations use Lagrangian or quasi-Lagrangian methods to mitigate advection errors in the high-Mach debris stream and concentrate resolution on the debris stream\footnote{The reduction in stream Mach number associated with pressure equalization (Sec.~\ref{sec:pres_eq}) could reduce advection errors.} \citep[e.g.][]{Bonnerot+2016, Goicovic+2019, Steinberg&Stone2024, Pacuraru+2025, Kubli+2026}. The classic formulation of smoothed particle hydrodynamics (SPH) strongly suppresses interfacial instabilities due to spurious forces produced near steep density gradients \citep{Agertz+2007}, but this has been largely addressed in modern SPH formulations \citep[e.g.][]{Price2008, Read+2010, Cha+2010}. 

However, at fixed mass resolution, the envelope is less resolved than the stream by a factor $\chi^{1/3}$, so Lagrangian methods likely under-resolve the envelope on scales relevant for mixing. In quasi-Lagrangian methods, this issue can be mitigated by limiting the volume contrast between neighboring cells, for example by using the \texttt{MaxVolumeDiff} refinement criterion in \textsc{AREPO} \citep{Springel2010}. In simulations of a cloud interacting with a supersonic wind at high density contrast $\chi = 100$, \citet{Braspenning+2023} find that Lagrangian methods overestimate cloud destruction times compared to quasi-Lagrangian and Eulerian methods, and all methods disagree on the properties of the mixed gas. This suggests that Lagrangian methods should be used with caution in global TDE simulations, while more work is needed to determine how well the stream mixing process converges between quasi-Lagrangian and Eulerian methods.

In their stream mixing simulations, \citet{Mandelker+2019} find that the resolution required for convergence depends on the thickness of the stream-background interface. When the  interface layer is thin, stream disruption is dominated by high-$m$ surface modes, which drive a small-scale turbulent cascade that is difficult to resolve, artificially enhancing shear layer growth at low resolution. When the interface layer is thick, high-$m$ surface modes are stabilized and stream disruption is dominated by body modes, so the shear layer growth is converged at low resolution. For an interface layer thickness $\sigma_{\rm int} = H / 32$, the simulations are not converged even at their highest resolution, while for $\sigma_{\rm int} = H / 8$, the simulations are converged even at their lowest resolution. Our stream mixing simulations are similar to their low resolution case with $\sigma_{\rm int} = H / 10$ (App.~\ref{sec:stream_disruption}). Therefore, we expect our simulations to be converged to the solution for a thick interface layer. This is supported by the dominance of body modes over high-$m$ surface modes (Fig.~\ref{fig:stream_dis}).

Physically, we expect TDE debris streams to have centrally concentrated cylindrical density profiles set during the hydrostatic phase after the initial disruption, although the profile can be modified by hydrogen recombination and ballistic evolution \citep{Kochanek1994, Kasen&RamirezRuiz2010, Coughlin+2016b, Coughlin2023}. This implies that the effective interface layer is thick, so global grid-based TDE simulations with $64$ cells across the stream diameter would accurately capture the stream mixing process. This is far higher resolution than existing global grid-based TDE simulations, which typically resolve the stream diameters with $\lesssim 20$ cells \citep{Andalman+2022, Huang+2024, Huang+2026}. However, since \citet{Mandelker+2019} does not establish whether convergence at lower resolution is possible, this warrants a dedicated convergence test in future work.

\subsection{Implications for observation}
\label{sec:obs_imp}

\subsubsection{Limit cycle variability}

During the limit cycle stage, the debris streams repeatedly self-intersect and launch CIOs, producing a characteristic variability in the accretion flow on timescales of hours to weeks depending on the TDE parameters (Eq.~\ref{eq:tlim}). If observable, this variability would probe early circularization and the inferred apsidal precession could constrain BH mass and spin. The stream collision site is expected to be optically thick, so most of the energy dissipated there is lost to adiabatic expansion \citep{Lee+1996, Kim+1999, Jiang+2016, Lu&Bonnerot2020, Huang+2023}. The remaining luminosity $\sim 10^{42} (\dot{M}_{\rm fb} / \dot{M}_{\rm peak})^{1/3} \beta^3 M_6^{11/6}~{\rm erg/s}$ \citep{Andalman+2026} could produce observable precursor flares during the early rise in the light curve or even reach typical peak luminosities $\sim 10^{44}~{\rm erg/s}$ \citep{Hinkle+2020} for more relativistic TDEs \citep[e.g.][]{Huang+2024}. For most TDE parameters, we expect the envelope to quickly expand to surround the collision site, reprocessing the direct emission (Fig.~\ref{fig:env_model}).

After the envelope expands, limit cycle variability is only observable in the optical/UV if that variability is not washed out by photon diffusion on a timescale 
\begin{equation}
	t_{\rm diff} \sim (3 \kappa / 4\pi c) (M_{\rm e} / R_{\rm e}) \simeq 29~\lambda_{\rm 0.05}^{-1} M_{\rm e, 0.2} M_6^{-2/3}~{\rm days}
\end{equation}
For our fiducial parameters, $t_{\rm lim} \lesssim 8~{\rm days}$, so variability is washed out (Eq.~\ref{eq:tlim}). However, some sight lines might have a lower optical depth through which the variability can emerge, depending on the self-intersection radius and envelope geometry. Mildly relativistic TDEs, like our fiducial $10^6~M_\odot$ case, may represent an interesting case where the self-intersection radius lies outside most of the envelope mass, but the limit cycle timescale is short enough that multiple cycles occur before the transition to the mixing stage. 

The limit cycle could also produce X-ray variability if it imprints on the inner accretion flow, as suggested by \citet{Andalman+2022, Curd+2025} and preliminary results from our TDE envelope simulations (App.~\ref{sec:injection_sim}). If the limit cycle couples to the inner flow through viscous accretion, then the variability is filtered on the viscous timescale at the CIO deceleration radius (Eq.~\ref{eq:xicio}), which gives
\begin{equation}\begin{split}
	t_{\rm visc}(r_{\rm cio}) \sim\ & \alpha_{\rm visc}^{-1} (h/r)_{\rm cio}^{-2} t_{\rm dyn}(r_{\rm cio})\\
	\simeq\ & 59~\alpha_{0.1}^{-1} (h/r)_{0.3}^{-2} (r_{\rm cio} / r_{\rm si})^{3/2} t_{\rm lim}
\end{split}\end{equation}
where $\alpha_{0.1} \equiv \alpha_{\rm visc} / 0.1$ is the normalized \citet{Shakura&Sunyaev1973} viscosity parameter and $(h/r)_{0.3} \equiv (h/r)_{\rm cio} / 0.3$ is the normalized disk scale height at the CIO deceleration radius. This implies that limit cycle variability is washed out unless $15~r_{\rm cio} \lesssim r_{\rm si}$, which is not the case for any BH mass in our fiducial model (Fig.~\ref{fig:env_model}). Alternatively, the limit cycle may couple to the inner flow by launching pressure waves, in which case the relevant filtering timescale is the sound-crossing time. In a virialized envelope, the sound-crossing and dynamical times are similar, so in this scenario limit cycle variability is not filtered out in X-rays.

\citet{Andalman+2022} proposed that limit cycle variability could be responsible for early-time X-ray variability in some TDEs like SW J1644+57 \citep{Burrows+2011, Zauderer+2011} and AT2019ehz \citep{vanVelzen+2021}. These events show early-time X-ray variability on timescales $\sim 14~{\rm hr}$ \citep{Krolik&Piran2011} and a few days \citep{vanVelzen+2021} respectively. Based on mass-bulge luminosity relations, the BH masses are estimated at $\sim 5 \times 10^6~M_\odot$ for both events \citep{Yoon+2015, Mummery&Balbus2021}, so the limit cycle is consistent with the observed variability for $\beta \sim 1.9$ and $\sim 1.3$ respectively (Eq.~\ref{eq:tlim}). However, SW J1644+57 is a jetted event, so it's difficult to disentangle variability associated with accretion versus jet physics. AT2020ocn \citep{Pasham+2024} and AT2022lri \citep{Yao+2024} are also promising candidates for limit cycle variability. The limit cycle timescale is sensitive to uncertainties in BH mass ($t_{\rm lim} \propto M_\bullet^{-2}$ in the saturated limit), BH spin, and the properties of the disrupted star. The limit cycle period can also be modified by drag (Sec.~\ref{sec:drag}), becoming shorter over the duration of the event. However, our estimates here demonstrate that the limit cycle is a plausible early-time X-ray variability mechanism that warrants further study. 

\subsubsection{Missing energy and Eddington plateau problems}

The ``missing energy problem'' is the tension between the integral of the observed optical/UV luminosity $E_{\rm obs} \equiv \int L_{\rm obs} \dd t \sim 10^{51}~{\rm erg}$ and the energy available from accretion $E_{\rm acc} = (1/2) \eta M_* c^2 \sim 10^{52} - 10^{53}~{\rm erg}$ (see \citealt{Mockler&RamirezRuiz2021} for an inventory of the tension for observed TDEs). A related problem is the lack of Eddington-scale plateaus in TDE light curves, which would be expected from an Eddington-limited luminosity that tracks mass fallback \citep{Krolik&Piran2012}. Instead, bolometric luminosities inferred from optical/UV blackbody fits generally decline after peaking near (for $\sim 10^6 M_\odot$ BHs) or below (for $\gtrsim 10^7 M_\odot$ BHs) Eddington \citep{Hinkle+2020, vanVelzen+2021,Yao+2023}.

Several solutions to the missing energy problem have been proposed: the bulk of the mass could assemble into a long-lived disk rather than accreting promptly \citep{vanVelzen+2019, Krolik+2025} or be ejected in super-Eddington outflows \citep{Strubbe&Quataert2009, Metzger&Stone2016}, the luminosity could preferentially escape through a low optical depth polar funnel \citep{Dai+2018, Tuna+2026} or be hidden by photon trapping \citep{Begelman1979, Abramowicz+1988, Ohsuga+2005, Sadowski+2014}, or substantial extreme UV (EUV) emission could be absorbed by neutral Hydrogen along the line of sight \citep{Piran+2015, Lu&Kumar2018, Mummery&vanVelzen2025}. This EUV hypothesis is supported by IR dust echoes \citep{vanVelzen+2021b, Masterson+2024} and recent analyses of AT2025aarm, which revealed a non-thermal spectrum that would imply $\sim 90\%$ EUV emission by extrapolation \citep{Hammerstein+2026}. 

The missing Eddington plateau problem is particularly challenging to explain with standard super-Eddington accretion models in which radiation-pressure-driven outflows or photon trapping regulate the accretion luminosity to the Eddington value \citep{Blandford&Begelman2004}, which would not reproduce the observed declining sub-Eddington luminosities. Even if the accretion rate were regulated to sub-Eddington values, the envelope itself should produce an Eddington-scale luminosity if it is supported by radiation pressure in approximate hydrostatic equilibrium.

Our model does not directly address these observational puzzles, but the physical processes we've discussed may bear on the solution. Limit cycles could drive turbulence and mixing could deposit material with coherent bulk velocities. These motions may support the envelope alongside radiation pressure, producing lower radiative luminosities relative to canonical hydrostatic models. 

Parallel drag dissipation is energetically significant compared to the envelope binding energy and deposits energy close to the BH, where it might drive steep pressure gradients that suppress accretion (Sec.~\ref{sec:ener_diss}). In addition, the stream can suppress accretion by depositing angular momentum at small radii that accumulated at large radii through perpendicular drag, increasing rotational support in the inner envelope.

More broadly, our results show that during the period when the fallback rate is super-Eddington and the observed luminosities are sub-Eddington, the dominant circularization physics is drag and mixing rather than self-intersection shocks. Therefore, these processes must be explored further to understand the origin of TDE light curves.

\section*{Acknowledgements}
This research benefited from interactions with Sterl Phinney, Wenbin Lu, Dan Kasen, Olivia Aspegren, Ryan Chornock, Raffaella Margutti, Hanpu Liu, and Taya Govreen-Segal, that were funded by the Gordon and Betty Moore Foundation through Grant GBMF5076.01. The authors would like to thank Shane Davis, Hong-Xuan Jiang, Nick Kaaz, Andrew Mummery, Ehud Nakar, Nicholas Stone, Jim Stone, Alexander Tchekhovskoy, Romain Teyssier, Semih Tuna, Yan-Fei Jiang, and Zhiyuan Yao for helpful conversations. We would like to thank Pavani Jairam for pointing out the spiral shock structures in our TDE envelope simulation.

This material is based upon work supported by the U.S. Department of Energy, Office of Science, Office of Advanced Scientific Computing Research, Department of Energy Computational Science Graduate Fellowship under Award Number DE-SC0024386.

This report was prepared as an account of work sponsored by an agency of the United States Government. Neither the United States Government nor any agency thereof, nor any of their employees, makes any warranty, express or implied, or assumes any legal liability or responsibility for the accuracy, completeness, or usefulness of any information, apparatus, product, or process disclosed, or represents that its use would not infringe privately owned rights. Reference herein to any specific commercial product, process, or service by trade name, trademark, manufacturer, or otherwise does not necessarily constitute or imply its endorsement, recommendation, or favoring by the United States Government or any agency thereof. The views and opinions of authors expressed herein do not necessarily state or reflect those of the United States Government or any agency thereof.

The simulations presented in this article were performed on computational resources managed and supported by Princeton Research Computing, a consortium of groups including the Princeton Institute for Computational Science and Engineering (PICSciE) and the Office of Information Technology’s High Performance Computing Center and Visualization Laboratory at Princeton University.

Artificial intelligence tools assisted with exploring ideas, writing software, literature searches, and proofreading. The authors retain responsibility for the scientific analysis, interpretation, conclusions, and accuracy of the manuscript.

\section*{Data Availability}
\label{sec:data}
The data presented in this article will be made available upon
reasonable request to the corresponding author.

\bibliographystyle{mnras}
\bibliography{main}

@ARTICLE{Abramowicz+1988,
       author = {{Abramowicz}, M.~A. and {Czerny}, B. and {Lasota}, J.~P. and {Szuszkiewicz}, E.},
        title = "{Slim Accretion Disks}",
      journal = {\apj},
         year = 1988,
        month = sep,
       volume = {332},
        pages = {646},
          doi = {10.1086/166683},
       adsurl = {https://scixplorer.org/abs/1988ApJ...332..646A}
}

@ARTICLE{Agertz+2007,
       author = {{Agertz}, Oscar and {Moore}, Ben and {Stadel}, Joachim and {Potter}, Doug and {Miniati}, Francesco and {Read}, Justin and {Mayer}, Lucio and {Gawryszczak}, Artur and {Kravtsov}, Andrey and {Nordlund}, {\r{A}}ke and {Pearce}, Frazer and {Quilis}, Vicent and {Rudd}, Douglas and {Springel}, Volker and {Stone}, James and {Tasker}, Elizabeth and {Teyssier}, Romain and {Wadsley}, James and {Walder}, Rolf},
        title = "{Fundamental differences between SPH and grid methods}",
      journal = {\mnras},
         year = 2007,
        month = sep,
       volume = {380},
       number = {3},
        pages = {963-978},
          doi = {10.1111/j.1365-2966.2007.12183.x},
archivePrefix = {arXiv},
       eprint = {astro-ph/0610051},
 primaryClass = {astro-ph},
       adsurl = {https://ui.adsabs.harvard.edu/abs/2007MNRAS.380..963A}
}

@ARTICLE{Andalman+2022,
       author = {{Andalman}, Zachary L. and {Liska}, Matthew T.~P. and {Tchekhovskoy}, Alexander and {Coughlin}, Eric R. and {Stone}, Nicholas},
        title = "{Tidal disruption discs formed and fed by stream-stream and stream-disc interactions in global GRHD simulations}",
      journal = {\mnras},
         year = 2022,
        month = feb,
       volume = {510},
       number = {2},
        pages = {1627-1648},
          doi = {10.1093/mnras/stab3444},
archivePrefix = {arXiv},
       eprint = {2008.04922},
 primaryClass = {astro-ph.HE},
       adsurl = {https://ui.adsabs.harvard.edu/abs/2022MNRAS.510.1627A}
}

@ARTICLE{Andalman+2026,
       author = {{Andalman}, Zachary L. and {Quataert}, Eliot and {Coughlin}, Eric R. and {Nixon}, C.~J.},
        title = "{Resolving the (Debate About) Nozzle Shocks in Tidal Disruption Events}",
      journal = {The Open Journal of Astrophysics},
         year = 2026,
        month = jun,
       volume = {9},
        pages = {62785},
          doi = {10.33232/001c.162785},
archivePrefix = {arXiv},
       eprint = {2512.08928},
 primaryClass = {astro-ph.HE},
       adsurl = {https://ui.adsabs.harvard.edu/abs/2026OJAp....962785A}
}

@ARTICLE{Antia+2000,
       author = {{Antia}, H.~M. and {Chitre}, S.~M. and {Thompson}, M.~J.},
        title = "{The Sun's acoustic asphericity and magnetic fields in the solar convection zone}",
      journal = {\aap},
         year = 2000,
        month = aug,
       volume = {360},
        pages = {335-344},
          doi = {10.48550/arXiv.astro-ph/0005587},
archivePrefix = {arXiv},
       eprint = {astro-ph/0005587},
 primaryClass = {astro-ph},
       adsurl = {https://scixplorer.org/abs/2000A&A...360..335A}
}

@ARTICLE{Aung+2019,
       author = {{Aung}, Han and {Mandelker}, Nir and {Nagai}, Daisuke and {Dekel}, Avishai and {Birnboim}, Yuval},
        title = "{Kelvin-Helmholtz instability in self-gravitating streams}",
      journal = {\mnras},
         year = 2019,
        month = nov,
       volume = {490},
       number = {1},
        pages = {181-201},
          doi = {10.1093/mnras/stz1964},
archivePrefix = {arXiv},
       eprint = {1903.09666},
 primaryClass = {astro-ph.GA},
       adsurl = {https://ui.adsabs.harvard.edu/abs/2019MNRAS.490..181A}
}

@ARTICLE{Aung+2024,
       author = {{Aung}, Han and {Mandelker}, Nir and {Dekel}, Avishai and {Nagai}, Daisuke and {Semenov}, Vadim and {van den Bosch}, Frank C.},
        title = "{Entrainment of hot gas into cold streams: the origin of excessive star formation rates at cosmic noon}",
      journal = {\mnras},
         year = 2024,
        month = aug,
       volume = {532},
       number = {3},
        pages = {2965-2987},
          doi = {10.1093/mnras/stae1673},
archivePrefix = {arXiv},
       eprint = {2403.00912},
 primaryClass = {astro-ph.GA},
       adsurl = {https://scixplorer.org/abs/2024MNRAS.532.2965A}
}

@ARTICLE{Bandopadhyay+2024,
       author = {{Bandopadhyay}, Ananya and {Fancher}, Julia and {Athian}, Aluel and {Indelicato}, Valentino and {Kapalanga}, Sarah and {Kumah}, Angela and {Paradiso}, Daniel A. and {Todd}, Matthew and {Coughlin}, Eric R. and {Nixon}, C.~J.},
        title = "{The Peak of the Fallback Rate from Tidal Disruption Events: Dependence on Stellar Type}",
      journal = {\apjl},
         year = 2024,
        month = jan,
       volume = {961},
       number = {1},
          eid = {L2},
        pages = {L2},
          doi = {10.3847/2041-8213/ad0388},
archivePrefix = {arXiv},
       eprint = {2310.11496},
 primaryClass = {astro-ph.HE},
       adsurl = {https://ui.adsabs.harvard.edu/abs/2024ApJ...961L...2B}
}

@ARTICLE{Begelman1979,
       author = {{Begelman}, M.~C.},
        title = "{Can a spherically accreting black hole radiate very near the Eddington limit?}",
      journal = {\mnras},
         year = 1979,
        month = apr,
       volume = {187},
        pages = {237-251},
          doi = {10.1093/mnras/187.2.237},
       adsurl = {https://scixplorer.org/abs/1979MNRAS.187..237B}
}

@ARTICLE{Begelman&Volonteri2017,
       author = {{Begelman}, Mitchell C. and {Volonteri}, Marta},
        title = "{Hyperaccreting black holes in galactic nuclei}",
      journal = {\mnras},
         year = 2017,
        month = jan,
       volume = {464},
       number = {1},
        pages = {1102-1107},
          doi = {10.1093/mnras/stw2446},
archivePrefix = {arXiv},
       eprint = {1609.07137},
 primaryClass = {astro-ph.HE},
       adsurl = {https://scixplorer.org/abs/2017MNRAS.464.1102B}
}

@ARTICLE{Berlok&Pfrommer2019,
       author = {{Berlok}, Thomas and {Pfrommer}, Christoph},
        title = "{The impact of magnetic fields on cold streams feeding galaxies}",
      journal = {\mnras},
         year = 2019,
        month = nov,
       volume = {489},
       number = {3},
        pages = {3368-3384},
          doi = {10.1093/mnras/stz2347},
archivePrefix = {arXiv},
       eprint = {1904.02167},
 primaryClass = {astro-ph.GA},
       adsurl = {https://scixplorer.org/abs/2019MNRAS.489.3368B}
}

@ARTICLE{Blandford&Begelman2004,
       author = {{Blandford}, Roger D. and {Begelman}, Mitchell C.},
        title = "{Two-dimensional adiabatic flows on to a black hole - I. Fluid accretion}",
      journal = {\mnras},
         year = 2004,
        month = mar,
       volume = {349},
       number = {1},
        pages = {68-86},
          doi = {10.1111/j.1365-2966.2004.07425.x},
archivePrefix = {arXiv},
       eprint = {astro-ph/0306184},
 primaryClass = {astro-ph},
       adsurl = {https://ui.adsabs.harvard.edu/abs/2004MNRAS.349...68B}
}

@ARTICLE{Bonnerot+2016,
       author = {{Bonnerot}, Cl{\'e}ment and {Rossi}, Elena M. and {Lodato}, Giuseppe and {Price}, Daniel J.},
        title = "{Disc formation from tidal disruptions of stars on eccentric orbits by Schwarzschild black holes}",
      journal = {\mnras},
         year = 2016,
        month = jan,
       volume = {455},
       number = {2},
        pages = {2253-2266},
          doi = {10.1093/mnras/stv2411},
archivePrefix = {arXiv},
       eprint = {1501.04635},
 primaryClass = {astro-ph.HE},
       adsurl = {https://ui.adsabs.harvard.edu/abs/2016MNRAS.455.2253B}
}

@ARTICLE{Bonnerot+2016b,
       author = {{Bonnerot}, Cl{\'e}ment and {Rossi}, Elena M. and {Lodato}, Giuseppe},
        title = "{Bad prospects for the detection of giant stars' tidal disruption: effect of the ambient medium on bound debris}",
      journal = {\mnras},
         year = 2016,
        month = may,
       volume = {458},
       number = {3},
        pages = {3324-3330},
          doi = {10.1093/mnras/stw486},
archivePrefix = {arXiv},
       eprint = {1511.00300},
 primaryClass = {astro-ph.HE},
       adsurl = {https://scixplorer.org/abs/2016MNRAS.458.3324B}
}

@ARTICLE{Bonnerot+2017,
       author = {{Bonnerot}, Cl{\'e}ment and {Price}, Daniel J. and {Lodato}, Giuseppe and {Rossi}, Elena M.},
        title = "{Magnetic field evolution in tidal disruption events}",
      journal = {\mnras},
         year = 2017,
        month = aug,
       volume = {469},
       number = {4},
        pages = {4879-4888},
          doi = {10.1093/mnras/stx1210},
archivePrefix = {arXiv},
       eprint = {1611.09853},
 primaryClass = {astro-ph.HE},
       adsurl = {https://ui.adsabs.harvard.edu/abs/2017MNRAS.469.4879B}
}

@ARTICLE{Bonnerot&Lu2020,
       author = {{Bonnerot}, Cl{\'e}ment and {Lu}, Wenbin},
        title = "{Simulating disc formation in tidal disruption events}",
      journal = {\mnras},
         year = 2020,
        month = jun,
       volume = {495},
       number = {1},
        pages = {1374-1391},
          doi = {10.1093/mnras/staa1246},
archivePrefix = {arXiv},
       eprint = {1906.05865},
 primaryClass = {astro-ph.HE},
       adsurl = {https://ui.adsabs.harvard.edu/abs/2020MNRAS.495.1374B}
}

@ARTICLE{Bonnerot&Stone2021,
       author = {{Bonnerot}, C. and {Stone}, N.~C.},
        title = "{Formation of an Accretion Flow}",
      journal = {\ssr},
         year = 2021,
        month = feb,
       volume = {217},
       number = {1},
          eid = {16},
        pages = {16},
          doi = {10.1007/s11214-020-00789-1},
archivePrefix = {arXiv},
       eprint = {2008.11731},
 primaryClass = {astro-ph.HE},
       adsurl = {https://ui.adsabs.harvard.edu/abs/2021SSRv..217...16B}
}

@ARTICLE{Bonnerot+2021,
       author = {{Bonnerot}, Cl{\'e}ment and {Lu}, Wenbin and {Hopkins}, Philip F.},
        title = "{First light from tidal disruption events}",
      journal = {\mnras},
         year = 2021,
        month = jul,
       volume = {504},
       number = {4},
        pages = {4885-4905},
          doi = {10.1093/mnras/stab398},
archivePrefix = {arXiv},
       eprint = {2012.12271},
 primaryClass = {astro-ph.HE},
       adsurl = {https://ui.adsabs.harvard.edu/abs/2021MNRAS.504.4885B}
}

@ARTICLE{Bonnerot+2022,
       author = {{Bonnerot}, Cl{\'e}ment and {Pessah}, Martin E. and {Lu}, Wenbin},
        title = "{From Pericenter and Back: Full Debris Stream Evolution in Tidal Disruption Events}",
      journal = {\apjl},
         year = 2022,
        month = may,
       volume = {931},
       number = {1},
          eid = {L6},
        pages = {L6},
          doi = {10.3847/2041-8213/ac6950},
archivePrefix = {arXiv},
       eprint = {2112.08384},
 primaryClass = {astro-ph.HE},
       adsurl = {https://ui.adsabs.harvard.edu/abs/2022ApJ...931L...6B}
}

@ARTICLE{Bonnerot&Lu2022,
       author = {{Bonnerot}, Cl{\'e}ment and {Lu}, Wenbin},
        title = "{The nozzle shock in tidal disruption events}",
      journal = {\mnras},
         year = 2022,
        month = apr,
       volume = {511},
       number = {2},
        pages = {2147-2169},
          doi = {10.1093/mnras/stac146},
archivePrefix = {arXiv},
       eprint = {2106.01376},
 primaryClass = {astro-ph.HE},
       adsurl = {https://ui.adsabs.harvard.edu/abs/2022MNRAS.511.2147B}
}

@ARTICLE{Braithwaite&Spruit2017,
       author = {{Braithwaite}, Jonathan and {Spruit}, Henk C.},
        title = "{Magnetic fields in non-convective regions of stars}",
      journal = {Royal Society Open Science},
         year = 2017,
        month = feb,
       volume = {4},
       number = {2},
          eid = {160271},
        pages = {160271},
          doi = {10.1098/rsos.160271},
archivePrefix = {arXiv},
       eprint = {1510.03198},
 primaryClass = {astro-ph.SR},
       adsurl = {https://scixplorer.org/abs/2017RSOS....460271B}
}

@ARTICLE{Braspenning+2023,
       author = {{Braspenning}, Joey and {Schaye}, Joop and {Borrow}, Josh and {Schaller}, Matthieu},
        title = "{Sensitivity of non-radiative cloud-wind interactions to the hydrodynamic solver}",
      journal = {\mnras},
         year = 2023,
        month = jul,
       volume = {523},
       number = {1},
        pages = {1280-1295},
          doi = {10.1093/mnras/stad1243},
archivePrefix = {arXiv},
       eprint = {2203.13915},
 primaryClass = {astro-ph.GA},
       adsurl = {https://scixplorer.org/abs/2023MNRAS.523.1280B}
}

@ARTICLE{Burggen&Scannapieco2016,
       author = {{Br{\"u}ggen}, Marcus and {Scannapieco}, Evan},
        title = "{The Launching of Cold Clouds by Galaxy Outflows. II. The Role of Thermal Conduction}",
      journal = {\apj},
         year = 2016,
        month = may,
       volume = {822},
       number = {1},
          eid = {31},
        pages = {31},
          doi = {10.3847/0004-637X/822/1/31},
archivePrefix = {arXiv},
       eprint = {1602.01843},
 primaryClass = {astro-ph.GA},
       adsurl = {https://ui.adsabs.harvard.edu/abs/2016ApJ...822...31B}
}

@ARTICLE{Burrows+2011,
       author = {{Burrows}, D.~N. and {Kennea}, J.~A. and {Ghisellini}, G. and {Mangano}, V. and {Zhang}, B. and {Page}, K.~L. and {Eracleous}, M. and {Romano}, P. and {Sakamoto}, T. and {Falcone}, A.~D. and et al.},
        title = "{Relativistic jet activity from the tidal disruption of a star by a massive black hole}",
      journal = {\nat},
         year = 2011,
        month = aug,
       volume = {476},
       number = {7361},
        pages = {421-424},
          doi = {10.1038/nature10374},
archivePrefix = {arXiv},
       eprint = {1104.4787},
 primaryClass = {astro-ph.HE},
       adsurl = {https://scixplorer.org/abs/2011Natur.476..421B}
}

@ARTICLE{Cannizzo+1990,
       author = {{Cannizzo}, John K. and {Lee}, Hyung Mok and {Goodman}, Jeremy},
        title = "{The Disk Accretion of a Tidally Disrupted Star onto a Massive Black Hole}",
      journal = {\apj},
         year = 1990,
        month = mar,
       volume = {351},
        pages = {38},
          doi = {10.1086/168442},
       adsurl = {https://scixplorer.org/abs/1990ApJ...351...38C}
}

@ARTICLE{Cha+2010,
       author = {{Cha}, Seung-Hoon and {Inutsuka}, Shu-Ichiro and {Nayakshin}, Sergei},
        title = "{Kelvin-Helmholtz instabilities with Godunov smoothed particle hydrodynamics}",
      journal = {\mnras},
         year = 2010,
        month = apr,
       volume = {403},
       number = {3},
        pages = {1165-1174},
          doi = {10.1111/j.1365-2966.2010.16200.x},
archivePrefix = {arXiv},
       eprint = {0912.1996},
 primaryClass = {astro-ph.GA},
       adsurl = {https://scixplorer.org/abs/2010MNRAS.403.1165C}
}

@ARTICLE{Chan+2019,
       author = {{Chan}, Chi-Ho and {Piran}, Tsvi and {Krolik}, Julian H. and {Saban}, Dekel},
        title = "{Tidal Disruption Events in Active Galactic Nuclei}",
      journal = {\apj},
         year = 2019,
        month = aug,
       volume = {881},
       number = {2},
          eid = {113},
        pages = {113},
          doi = {10.3847/1538-4357/ab2b40},
archivePrefix = {arXiv},
       eprint = {1904.12261},
 primaryClass = {astro-ph.HE},
       adsurl = {https://scixplorer.org/abs/2019ApJ...881..113C}
}

@ARTICLE{Chan+2026,
       author = {{Chan}, Ho-Sang and {Ryu}, Taeho and {Krolik}, Julian and {Piran}, Tsvi},
        title = "{Unexpectedly Weak General Relativistic Effects in Strongly Relativistic Tidal Disruption Events}",
      journal = {\apj},
         year = 2026,
        month = jun,
       volume = {1003},
       number = {2},
          eid = {221},
        pages = {221},
          doi = {10.3847/1538-4357/ae67fa},
archivePrefix = {arXiv},
       eprint = {2603.10208},
 primaryClass = {astro-ph.HE},
       adsurl = {https://scixplorer.org/abs/2026ApJ..1003..221C}
}

@ARTICLE{Coughlin&Begelman2014,
       author = {{Coughlin}, Eric R. and {Begelman}, Mitchell C.},
        title = "{Hyperaccretion during Tidal Disruption Events: Weakly Bound Debris Envelopes and Jets}",
      journal = {\apj},
         year = 2014,
        month = feb,
       volume = {781},
       number = {2},
          eid = {82},
        pages = {82},
          doi = {10.1088/0004-637X/781/2/82},
archivePrefix = {arXiv},
       eprint = {1312.5314},
 primaryClass = {astro-ph.HE},
       adsurl = {https://ui.adsabs.harvard.edu/abs/2014ApJ...781...82C}
}

@ARTICLE{Coughlin+2016b,
       author = {{Coughlin}, Eric R. and {Nixon}, Chris and {Begelman}, Mitchell C. and {Armitage}, Philip J.},
        title = "{On the structure of tidally disrupted stellar debris streams}",
      journal = {\mnras},
         year = 2016,
        month = jul,
       volume = {459},
       number = {3},
        pages = {3089-3103},
          doi = {10.1093/mnras/stw770},
archivePrefix = {arXiv},
       eprint = {1603.00873},
 primaryClass = {astro-ph.HE},
       adsurl = {https://ui.adsabs.harvard.edu/abs/2016MNRAS.459.3089C}
}

@ARTICLE{Coughlin&Nixon2022a,
       author = {{Coughlin}, Eric R. and {Nixon}, C.~J.},
        title = "{A simple and accurate prescription for the tidal disruption radius of a star and the peak accretion rate in tidal disruption events}",
      journal = {\mnras},
         year = 2022,
        month = nov,
       volume = {517},
       number = {1},
        pages = {L26-L30},
          doi = {10.1093/mnrasl/slac106},
archivePrefix = {arXiv},
       eprint = {2209.03982},
 primaryClass = {astro-ph.HE},
       adsurl = {https://ui.adsabs.harvard.edu/abs/2022MNRAS.517L..26C}
}

@ARTICLE{Coughlin2023,
       author = {{Coughlin}, Eric R.},
        title = "{The dynamics of debris streams from tidal disruption events: exact solutions, critical stream density, and hydrogen recombination}",
      journal = {\mnras},
         year = 2023,
        month = jul,
       volume = {522},
       number = {4},
        pages = {5500-5516},
          doi = {10.1093/mnras/stad1347},
archivePrefix = {arXiv},
       eprint = {2305.01677},
 primaryClass = {astro-ph.HE},
       adsurl = {https://ui.adsabs.harvard.edu/abs/2023MNRAS.522.5500C}
}

@ARTICLE{Cowie&McKee1977,
       author = {{Cowie}, L.~L. and {McKee}, C.~F.},
        title = "{The evaporation of spherical clouds in a hot gas. I. Classical and saturated mass loss rates.}",
      journal = {\apj},
         year = 1977,
        month = jan,
       volume = {211},
        pages = {135-146},
          doi = {10.1086/154911},
       adsurl = {https://ui.adsabs.harvard.edu/abs/1977ApJ...211..135C}
}

@ARTICLE{Curd2021,
       author = {{Curd}, Brandon},
        title = "{Global simulations of tidal disruption event disc formation via stream injection in GRRMHD}",
      journal = {\mnras},
         year = 2021,
        month = nov,
       volume = {507},
       number = {3},
        pages = {3207-3227},
          doi = {10.1093/mnras/stab2172},
archivePrefix = {arXiv},
       eprint = {2105.09904},
 primaryClass = {astro-ph.HE},
       adsurl = {https://ui.adsabs.harvard.edu/abs/2021MNRAS.507.3207C}
}

@ARTICLE{Curd+2025,
       author = {{Curd}, Brandon and {Anantua}, Richard and {West}, Hayley and {Duran}, Joaquin},
        title = "{Jet tilt instability from stream─disc interactions in MAD discs}",
      journal = {\mnras},
         year = 2025,
        month = jun,
       volume = {540},
       number = {1},
        pages = {1215-1234},
          doi = {10.1093/mnras/staf790},
archivePrefix = {arXiv},
       eprint = {2310.20592},
 primaryClass = {astro-ph.HE},
       adsurl = {https://scixplorer.org/abs/2025MNRAS.540.1215C}
}

@ARTICLE{Curd+2026,
       author = {{Curd}, Brandon and {Heridia}, Safira and {Ahiyya}, Aviyel and {Anantua}, Richard},
        title = "{GRRMHD simulations of state transitions in non-jetted tidal disruption events}",
      journal = {\mnras},
         year = 2026,
        month = jul,
       volume = {550},
       number = {1},
          eid = {stag1140},
        pages = {stag1140},
          doi = {10.1093/mnras/stag1140},
archivePrefix = {arXiv},
       eprint = {2604.23916},
 primaryClass = {astro-ph.HE},
       adsurl = {https://scixplorer.org/abs/2026MNRAS.550g1140C}
}

@ARTICLE{Dai+2013,
       author = {{Dai}, Lixin and {Escala}, Andres and {Coppi}, Paolo},
        title = "{The Impact of Bound Stellar Orbits and General Relativity on the Temporal Behavior of Tidal Disruption Flares}",
      journal = {\apjl},
         year = 2013,
        month = sep,
       volume = {775},
       number = {1},
          eid = {L9},
        pages = {L9},
          doi = {10.1088/2041-8205/775/1/L9},
archivePrefix = {arXiv},
       eprint = {1303.4837},
 primaryClass = {astro-ph.HE},
       adsurl = {https://ui.adsabs.harvard.edu/abs/2013ApJ...775L...9D}
}

@ARTICLE{Dai+2015,
       author = {{Dai}, Lixin and {McKinney}, Jonathan C. and {Miller}, M. Coleman},
        title = "{Soft X-Ray Temperature Tidal Disruption Events from Stars on Deep Plunging Orbits}",
      journal = {\apjl},
         year = 2015,
        month = oct,
       volume = {812},
       number = {2},
          eid = {L39},
        pages = {L39},
          doi = {10.1088/2041-8205/812/2/L39},
archivePrefix = {arXiv},
       eprint = {1507.04333},
 primaryClass = {astro-ph.HE},
       adsurl = {https://ui.adsabs.harvard.edu/abs/2015ApJ...812L..39D}
}

@ARTICLE{Dai+2018,
       author = {{Dai}, Lixin and {McKinney}, Jonathan C. and {Roth}, Nathaniel and {Ramirez-Ruiz}, Enrico and {Miller}, M. Coleman},
        title = "{A Unified Model for Tidal Disruption Events}",
      journal = {\apjl},
         year = 2018,
        month = jun,
       volume = {859},
       number = {2},
          eid = {L20},
        pages = {L20},
          doi = {10.3847/2041-8213/aab429},
archivePrefix = {arXiv},
       eprint = {1803.03265},
 primaryClass = {astro-ph.HE},
       adsurl = {https://ui.adsabs.harvard.edu/abs/2018ApJ...859L..20D}
}

@ARTICLE{Evans&Kochanek1989,
       author = {{Evans}, Charles R. and {Kochanek}, Christopher S.},
        title = "{The Tidal Disruption of a Star by a Massive Black Hole}",
      journal = {\apjl},
         year = 1989,
        month = nov,
       volume = {346},
        pages = {L13},
          doi = {10.1086/185567},
       adsurl = {https://ui.adsabs.harvard.edu/abs/1989ApJ...346L..13E}
}

@ARTICLE{Frank&Rees1976,
       author = {{Frank}, J. and {Rees}, M.~J.},
        title = "{Effects of massive black holes on dense stellar systems.}",
      journal = {\mnras},
         year = 1976,
        month = sep,
       volume = {176},
        pages = {633-647},
          doi = {10.1093/mnras/176.3.633},
       adsurl = {https://ui.adsabs.harvard.edu/abs/1976MNRAS.176..633F}
}

@ARTICLE{Gafton&Rosswog2019,
       author = {{Gafton}, Emanuel and {Rosswog}, Stephan},
        title = "{Tidal disruptions by rotating black holes: effects of spin and impact parameter}",
      journal = {\mnras},
         year = 2019,
        month = aug,
       volume = {487},
       number = {4},
        pages = {4790-4808},
          doi = {10.1093/mnras/stz1530},
archivePrefix = {arXiv},
       eprint = {1903.09147},
 primaryClass = {astro-ph.HE},
       adsurl = {https://ui.adsabs.harvard.edu/abs/2019MNRAS.487.4790G}
}

@ARTICLE{Gezari2021,
       author = {{Gezari}, Suvi},
        title = "{Tidal Disruption Events}",
      journal = {\araa},
         year = 2021,
        month = sep,
       volume = {59},
        pages = {21-58},
          doi = {10.1146/annurev-astro-111720-030029},
archivePrefix = {arXiv},
       eprint = {2104.14580},
 primaryClass = {astro-ph.HE},
       adsurl = {https://ui.adsabs.harvard.edu/abs/2021ARA&A..59...21G}
}

@ARTICLE{Goicovic+2019,
       author = {{Goicovic}, Felipe G. and {Springel}, Volker and {Ohlmann}, Sebastian T. and {Pakmor}, R{\"u}diger},
        title = "{Hydrodynamical moving-mesh simulations of the tidal disruption of stars by supermassive black holes}",
      journal = {\mnras},
         year = 2019,
        month = jul,
       volume = {487},
       number = {1},
        pages = {981-992},
          doi = {10.1093/mnras/stz1368},
archivePrefix = {arXiv},
       eprint = {1902.08202},
 primaryClass = {astro-ph.HE},
       adsurl = {https://ui.adsabs.harvard.edu/abs/2019MNRAS.487..981G}
}

@ARTICLE{Gronke&Oh2023,
       author = {{Gronke}, Max and {Oh}, S. Peng},
        title = "{Cooling-driven coagulation}",
      journal = {\mnras},
         year = 2023,
        month = sep,
       volume = {524},
       number = {1},
        pages = {498-511},
          doi = {10.1093/mnras/stad1874},
archivePrefix = {arXiv},
       eprint = {2209.00732},
 primaryClass = {astro-ph.GA},
       adsurl = {https://scixplorer.org/abs/2023MNRAS.524..498G}
}

@ARTICLE{Guillochon+2014,
       author = {{Guillochon}, James and {Manukian}, Haik and {Ramirez-Ruiz}, Enrico},
        title = "{PS1-10jh: The Disruption of a Main-sequence Star of Near-solar Composition}",
      journal = {\apj},
         year = 2014,
        month = mar,
       volume = {783},
       number = {1},
          eid = {23},
        pages = {23},
          doi = {10.1088/0004-637X/783/1/23},
archivePrefix = {arXiv},
       eprint = {1304.6397},
 primaryClass = {astro-ph.HE},
       adsurl = {https://ui.adsabs.harvard.edu/abs/2014ApJ...783...23G}
}

@ARTICLE{Guillochon&RamirezRuiz2015,
       author = {{Guillochon}, James and {Ramirez-Ruiz}, Enrico},
        title = "{A Dark Year for Tidal Disruption Events}",
      journal = {\apj},
         year = 2015,
        month = aug,
       volume = {809},
       number = {2},
          eid = {166},
        pages = {166},
          doi = {10.1088/0004-637X/809/2/166},
archivePrefix = {arXiv},
       eprint = {1501.05306},
 primaryClass = {astro-ph.HE},
       adsurl = {https://ui.adsabs.harvard.edu/abs/2015ApJ...809..166G}
}

@ARTICLE{Guillochon&McCourt2017,
       author = {{Guillochon}, James and {McCourt}, Michael},
        title = "{Simulations of Magnetic Fields in Tidally Disrupted Stars}",
      journal = {\apjl},
         year = 2017,
        month = jan,
       volume = {834},
       number = {2},
          eid = {L19},
        pages = {L19},
          doi = {10.3847/2041-8213/834/2/L19},
archivePrefix = {arXiv},
       eprint = {1609.08160},
 primaryClass = {astro-ph.HE},
       adsurl = {https://ui.adsabs.harvard.edu/abs/2017ApJ...834L..19G}
}

@ARTICLE{Hammerstein+2026,
       author = {{Hammerstein}, Erica and {Chornock}, Ryan and {Somalwar}, Jean and {Margutti}, Raffaella and {Mockler}, Brenna and {Aspegren}, Olivia and {Sfaradi}, Itai and {LeBaron}, Natalie and {Carney}, Jonathan and {Filippenko}, Alexei V. and et al.},
        title = "{First Pre-peak Ultraviolet Spectrum of a Tidal Disruption Event: A Fast Outflow Revealed Prior to Maximum Light in TDE2025aarm}",
      journal = {arXiv e-prints},
         year = 2026,
        month = sep,
          eid = {arXiv:2609.28460},
        pages = {arXiv:2609.28460},
          doi = {10.48550/arXiv.2609.28460},
archivePrefix = {arXiv},
       eprint = {2609.28460},
 primaryClass = {astro-ph.HE},
       adsurl = {https://ui.adsabs.harvard.edu/abs/2026arXiv260928460H}
}

@ARTICLE{Hardee&Stone1997,
       author = {{Hardee}, Philip E. and {Stone}, James M.},
        title = "{The Stability of Radiatively Cooling Jets. I. Linear Analysis}",
      journal = {\apj},
         year = 1997,
        month = jul,
       volume = {483},
       number = {1},
        pages = {121-135},
          doi = {10.1086/304208},
       adsurl = {https://scixplorer.org/abs/1997ApJ...483..121H}
}

@ARTICLE{Hayasaki+2013,
       author = {{Hayasaki}, Kimitake and {Stone}, Nicholas and {Loeb}, Abraham},
        title = "{Finite, intense accretion bursts from tidal disruption of stars on bound orbits}",
      journal = {\mnras},
         year = 2013,
        month = sep,
       volume = {434},
       number = {2},
        pages = {909-924},
          doi = {10.1093/mnras/stt871},
archivePrefix = {arXiv},
       eprint = {1210.1333},
 primaryClass = {astro-ph.HE},
       adsurl = {https://ui.adsabs.harvard.edu/abs/2013MNRAS.434..909H}
}

@ARTICLE{Hayasaki+2016,
       author = {{Hayasaki}, Kimitake and {Stone}, Nicholas and {Loeb}, Abraham},
        title = "{Circularization of tidally disrupted stars around spinning supermassive black holes}",
      journal = {\mnras},
         year = 2016,
        month = oct,
       volume = {461},
       number = {4},
        pages = {3760-3780},
          doi = {10.1093/mnras/stw1387},
archivePrefix = {arXiv},
       eprint = {1501.05207},
 primaryClass = {astro-ph.HE},
       adsurl = {https://ui.adsabs.harvard.edu/abs/2016MNRAS.461.3760H}
}

@ARTICLE{Hills1975,
       author = {{Hills}, J.~G.},
        title = "{Possible power source of Seyfert galaxies and QSOs}",
      journal = {\nat},
         year = 1975,
        month = mar,
       volume = {254},
       number = {5498},
        pages = {295-298},
          doi = {10.1038/254295a0},
       adsurl = {https://ui.adsabs.harvard.edu/abs/1975Natur.254..295H}
}

@ARTICLE{Hinkle+2020,
       author = {{Hinkle}, Jason T. and {Holoien}, Thomas W. -S. and {Shappee}, Benjamin. J. and {Auchettl}, Katie and {Kochanek}, Christopher S. and {Stanek}, K.~Z. and {Payne}, Anna V. and {Thompson}, Todd A.},
        title = "{Examining a Peak-luminosity/Decline-rate Relationship for Tidal Disruption Events}",
      journal = {\apjl},
         year = 2020,
        month = may,
       volume = {894},
       number = {1},
          eid = {L10},
        pages = {L10},
          doi = {10.3847/2041-8213/ab89a2},
archivePrefix = {arXiv},
       eprint = {2001.08215},
 primaryClass = {astro-ph.HE},
       adsurl = {https://ui.adsabs.harvard.edu/abs/2020ApJ...894L..10H}
}

@ARTICLE{Hu+2026,
       author = {{Hu}, Fangyi (Fitz) and {Mandel}, Ilya and {Nealon}, Rebecca and {Price}, Daniel J.},
        title = "{Converged Simulations of the Nozzle Shock in Tidal Disruption Events}",
      journal = {\apjl},
         year = 2026,
        month = jan,
       volume = {996},
       number = {2},
          eid = {L21},
        pages = {L21},
          doi = {10.3847/2041-8213/ae27cc},
archivePrefix = {arXiv},
       eprint = {2510.04790},
 primaryClass = {astro-ph.HE},
       adsurl = {https://ui.adsabs.harvard.edu/abs/2026ApJ...996L..21H}
}

@ARTICLE{Huang+2023,
       author = {{Huang}, Xiaoshan and {Davis}, Shane W. and {Jiang}, Yan-fei},
        title = "{A Bright First Day for Tidal Disruption Events}",
      journal = {\apj},
         year = 2023,
        month = aug,
       volume = {953},
       number = {1},
          eid = {117},
        pages = {117},
          doi = {10.3847/1538-4357/ace0be},
archivePrefix = {arXiv},
       eprint = {2303.17443},
 primaryClass = {astro-ph.HE},
       adsurl = {https://ui.adsabs.harvard.edu/abs/2023ApJ...953..117H}
}

@ARTICLE{Huang+2024,
       author = {{Huang}, Xiaoshan and {Davis}, Shane W. and {Jiang}, Yan-fei},
        title = "{Pre-peak Emission in Tidal Disruption Events}",
      journal = {\apj},
         year = 2024,
        month = oct,
       volume = {974},
       number = {2},
          eid = {165},
        pages = {165},
          doi = {10.3847/1538-4357/ad6c39},
archivePrefix = {arXiv},
       eprint = {2404.18446},
 primaryClass = {astro-ph.HE},
       adsurl = {https://ui.adsabs.harvard.edu/abs/2024ApJ...974..165H}
}

@ARTICLE{Huang+2026,
       author = {{Huang}, Xiaoshan and {Meza}, Maria Renee and {Yun}, Sol Bin and {Mockler}, Brenna and {Davis}, Shane W. and {Jiang}, Yan-fei},
        title = "{X-Ray Variability and Photosphere Evolution during Accretion Disk Formation in Tidal Disruption Events}",
      journal = {\apj},
         year = 2026,
        month = sep,
       volume = {1009},
       number = {1},
          eid = {64},
        pages = {64},
          doi = {10.3847/1538-4357/ae953e},
archivePrefix = {arXiv},
       eprint = {2512.12985},
 primaryClass = {astro-ph.HE},
       adsurl = {https://ui.adsabs.harvard.edu/abs/2026ApJ..1009...64H}
}

@ARTICLE{Jiang+2016,
       author = {{Jiang}, Yan-Fei and {Guillochon}, James and {Loeb}, Abraham},
        title = "{Prompt Radiation and Mass Outflows from the Stream-Stream Collisions of Tidal Disruption Events}",
      journal = {\apj},
         year = 2016,
        month = oct,
       volume = {830},
       number = {2},
          eid = {125},
        pages = {125},
          doi = {10.3847/0004-637X/830/2/125},
archivePrefix = {arXiv},
       eprint = {1603.07733},
 primaryClass = {astro-ph.HE},
       adsurl = {https://ui.adsabs.harvard.edu/abs/2016ApJ...830..125J}
}

@ARTICLE{Kasen&RamirezRuiz2010,
       author = {{Kasen}, Daniel and {Ramirez-Ruiz}, Enrico},
        title = "{Optical Transients from the Unbound Debris of Tidal Disruption}",
      journal = {\apj},
         year = 2010,
        month = may,
       volume = {714},
       number = {1},
        pages = {155-162},
          doi = {10.1088/0004-637X/714/1/155},
archivePrefix = {arXiv},
       eprint = {0911.5358},
 primaryClass = {astro-ph.HE},
       adsurl = {https://ui.adsabs.harvard.edu/abs/2010ApJ...714..155K}
}

@ARTICLE{Kaul+2025,
       author = {{Kaul}, Ish and {Tan}, Brent and {Oh}, S. Peng and {Mandelker}, Nir},
        title = "{Tales of tension: magnetized infalling cold clouds and streams in the CGM}",
      journal = {\mnras},
         year = 2025,
        month = jun,
       volume = {539},
       number = {4},
        pages = {3669-3696},
          doi = {10.1093/mnras/staf706},
archivePrefix = {arXiv},
       eprint = {2502.17549},
 primaryClass = {astro-ph.GA},
       adsurl = {https://scixplorer.org/abs/2025MNRAS.539.3669K}
}

@ARTICLE{Kelley+2014,
       author = {{Kelley}, Luke Zoltan and {Tchekhovskoy}, Alexander and {Narayan}, Ramesh},
        title = "{Tidal disruption and magnetic flux capture: powering a jet from a quiescent black hole}",
      journal = {\mnras},
         year = 2014,
        month = dec,
       volume = {445},
       number = {4},
        pages = {3919-3938},
          doi = {10.1093/mnras/stu2041},
archivePrefix = {arXiv},
       eprint = {1410.0366},
 primaryClass = {astro-ph.HE},
       adsurl = {https://scixplorer.org/abs/2014MNRAS.445.3919K}
}

@ARTICLE{Kim+1999,
       author = {{Kim}, Sungsoo S. and {Park}, Myeong-Gu and {Lee}, Hyung Mok},
        title = "{The Stream-Stream Collision after the Tidal Disruption of a Star around a Massive Black Hole}",
      journal = {\apj},
         year = 1999,
        month = jul,
       volume = {519},
       number = {2},
        pages = {647-657},
          doi = {10.1086/307394},
archivePrefix = {arXiv},
       eprint = {astro-ph/9902132},
 primaryClass = {astro-ph},
       adsurl = {https://ui.adsabs.harvard.edu/abs/1999ApJ...519..647K}
}

@ARTICLE{Klein+1994,
       author = {{Klein}, Richard I. and {McKee}, Christopher F. and {Colella}, Philip},
        title = "{On the Hydrodynamic Interaction of Shock Waves with Interstellar Clouds. I. Nonradiative Shocks in Small Clouds}",
      journal = {\apj},
         year = 1994,
        month = jan,
       volume = {420},
        pages = {213},
          doi = {10.1086/173554},
       adsurl = {https://ui.adsabs.harvard.edu/abs/1994ApJ...420..213K}
}

@ARTICLE{Kochanek1994,
       author = {{Kochanek}, Christopher S.},
        title = "{The Aftermath of Tidal Disruption: The Dynamics of Thin Gas Streams}",
      journal = {\apj},
         year = 1994,
        month = feb,
       volume = {422},
        pages = {508},
          doi = {10.1086/173745},
       adsurl = {https://ui.adsabs.harvard.edu/abs/1994ApJ...422..508K}
}

@ARTICLE{Kochanek2016,
       author = {{Kochanek}, C.~S.},
        title = "{Tidal disruption event demographics}",
      journal = {\mnras},
         year = 2016,
        month = sep,
       volume = {461},
       number = {1},
        pages = {371-384},
          doi = {10.1093/mnras/stw1290},
archivePrefix = {arXiv},
       eprint = {1601.06787},
 primaryClass = {astro-ph.HE},
       adsurl = {https://scixplorer.org/abs/2016MNRAS.461..371K}
}

@ARTICLE{Krolik&Piran2011,
       author = {{Krolik}, Julian H. and {Piran}, Tsvi},
        title = "{Swift J1644+57: A White Dwarf Tidally Disrupted by a {}10$^{4}$ $M_\odot$ Black Hole?}",
      journal = {\apj},
         year = 2011,
        month = dec,
       volume = {743},
       number = {2},
          eid = {134},
        pages = {134},
          doi = {10.1088/0004-637X/743/2/134},
archivePrefix = {arXiv},
       eprint = {1106.0923},
 primaryClass = {astro-ph.HE},
       adsurl = {https://scixplorer.org/abs/2011ApJ...743..134K}
}

@ARTICLE{Krolik&Piran2012,
       author = {{Krolik}, Julian H. and {Piran}, Tsvi},
        title = "{Jets from Tidal Disruptions of Stars by Black Holes}",
      journal = {\apj},
         year = 2012,
        month = apr,
       volume = {749},
       number = {1},
          eid = {92},
        pages = {92},
          doi = {10.1088/0004-637X/749/1/92},
archivePrefix = {arXiv},
       eprint = {1111.2802},
 primaryClass = {astro-ph.HE},
       adsurl = {https://ui.adsabs.harvard.edu/abs/2012ApJ...749...92K}
}

@ARTICLE{Krolik+2016,
       author = {{Krolik}, Julian and {Piran}, Tsvi and {Svirski}, Gilad and {Cheng}, Roseanne M.},
        title = "{ASASSN-14li: A Model Tidal Disruption Event}",
      journal = {\apj},
         year = 2016,
        month = aug,
       volume = {827},
       number = {2},
          eid = {127},
        pages = {127},
          doi = {10.3847/0004-637X/827/2/127},
archivePrefix = {arXiv},
       eprint = {1602.02824},
 primaryClass = {astro-ph.HE},
       adsurl = {https://scixplorer.org/abs/2016ApJ...827..127K}
}

@ARTICLE{Krolik+2025,
       author = {{Krolik}, Julian and {Piran}, Tsvi and {Ryu}, Taeho},
        title = "{Follow the Mass{\textemdash}A Concordance Picture of Tidal Disruption Events}",
      journal = {\apj},
         year = 2025,
        month = aug,
       volume = {988},
       number = {2},
          eid = {220},
        pages = {220},
          doi = {10.3847/1538-4357/ade797},
archivePrefix = {arXiv},
       eprint = {2409.02894},
 primaryClass = {astro-ph.HE},
       adsurl = {https://scixplorer.org/abs/2025ApJ...988..220K}
}

@ARTICLE{Kubli+2026,
       author = {{Kubli}, Noah and {Franchini}, Alessia and {Coughlin}, Eric R. and {Nixon}, C.~J. and {Keller}, Sebastian and {Capelo}, Pedro R. and {Mayer}, Lucio},
        title = "{Tidal Disruption Events with SPH-EXA: Resolving the Return of the Stream}",
      journal = {\apjl},
         year = 2026,
        month = mar,
       volume = {999},
       number = {2},
          eid = {L40},
        pages = {L40},
          doi = {10.3847/2041-8213/ae4748},
archivePrefix = {arXiv},
       eprint = {2510.26663},
 primaryClass = {astro-ph.HE},
       adsurl = {https://ui.adsabs.harvard.edu/abs/2026ApJ...999L..40K}
}

@ARTICLE{Lacy+1982,
       author = {{Lacy}, J.~H. and {Townes}, C.~H. and {Hollenbach}, D.~J.},
        title = "{The nature of the central parsec of the Galaxy}",
      journal = {\apj},
         year = 1982,
        month = nov,
       volume = {262},
        pages = {120-134},
          doi = {10.1086/160402},
       adsurl = {https://ui.adsabs.harvard.edu/abs/1982ApJ...262..120L}
}

@ARTICLE{LawSmith+2020,
       author = {{Law-Smith}, Jamie A.~P. and {Coulter}, David A. and {Guillochon}, James and {Mockler}, Brenna and {Ramirez-Ruiz}, Enrico},
        title = "{Stellar Tidal Disruption Events with Abundances and Realistic Structures (STARS): Library of Fallback Rates}",
      journal = {\apj},
         year = 2020,
        month = dec,
       volume = {905},
       number = {2},
          eid = {141},
        pages = {141},
          doi = {10.3847/1538-4357/abc489},
archivePrefix = {arXiv},
       eprint = {2007.10996},
 primaryClass = {astro-ph.HE},
       adsurl = {https://ui.adsabs.harvard.edu/abs/2020ApJ...905..141L}
}

@ARTICLE{Ledos+2024,
       author = {{Ledos}, Nicolas and {Takasao}, Shinsuke and {Nagamine}, Kentaro},
        title = "{Stability and Ly {\ensuremath{\alpha}} emission of Cold Stream in the Circumgalactic Medium: impact of magnetic fields and thermal conduction}",
      journal = {\mnras},
         year = 2024,
        month = feb,
       volume = {527},
       number = {4},
        pages = {11304-11326},
          doi = {10.1093/mnras/stad3814},
archivePrefix = {arXiv},
       eprint = {2308.05412},
 primaryClass = {astro-ph.GA},
       adsurl = {https://scixplorer.org/abs/2024MNRAS.52711304L}
}

@ARTICLE{Lee+1996,
       author = {{Lee}, Hyung Mok and {Kang}, Hyesung and {Ryu}, Dongsu},
        title = "{Supersonic Collisions between Two Gas Streams}",
      journal = {\apj},
         year = 1996,
        month = jun,
       volume = {464},
        pages = {131},
          doi = {10.1086/177305},
archivePrefix = {arXiv},
       eprint = {astro-ph/9512101},
 primaryClass = {astro-ph},
       adsurl = {https://ui.adsabs.harvard.edu/abs/1996ApJ...464..131L}
}

@ARTICLE{Lightman&Shapiro1977,
       author = {{Lightman}, A.~P. and {Shapiro}, S.~L.},
        title = "{The distribution and consumption rate of stars around a massive, collapsed object.}",
      journal = {\apj},
         year = 1977,
        month = jan,
       volume = {211},
        pages = {244-262},
          doi = {10.1086/154925},
       adsurl = {https://ui.adsabs.harvard.edu/abs/1977ApJ...211..244L}
}

@ARTICLE{Lodato+2009,
       author = {{Lodato}, G. and {King}, A.~R. and {Pringle}, J.~E.},
        title = "{Stellar disruption by a supermassive black hole: is the light curve really proportional to t$^{-5/3}$?}",
      journal = {\mnras},
         year = 2009,
        month = jan,
       volume = {392},
       number = {1},
        pages = {332-340},
          doi = {10.1111/j.1365-2966.2008.14049.x},
archivePrefix = {arXiv},
       eprint = {0810.1288},
 primaryClass = {astro-ph},
       adsurl = {https://ui.adsabs.harvard.edu/abs/2009MNRAS.392..332L}
}

@ARTICLE{Loeb&Ulmer1997,
       author = {{Loeb}, Abraham and {Ulmer}, Andrew},
        title = "{Optical Appearance of the Debris of a Star Disrupted by a Massive Black Hole}",
      journal = {\apj},
         year = 1997,
        month = nov,
       volume = {489},
       number = {2},
        pages = {573-578},
          doi = {10.1086/304814},
archivePrefix = {arXiv},
       eprint = {astro-ph/9703079},
 primaryClass = {astro-ph},
       adsurl = {https://ui.adsabs.harvard.edu/abs/1997ApJ...489..573L}
}

@ARTICLE{Lu&Bonnerot2020,
       author = {{Lu}, Wenbin and {Bonnerot}, Cl{\'e}ment},
        title = "{Self-intersection of the fallback stream in tidal disruption events}",
      journal = {\mnras},
         year = 2020,
        month = feb,
       volume = {492},
       number = {1},
        pages = {686-707},
          doi = {10.1093/mnras/stz3405},
archivePrefix = {arXiv},
       eprint = {1904.12018},
 primaryClass = {astro-ph.HE},
       adsurl = {https://ui.adsabs.harvard.edu/abs/2020MNRAS.492..686L}
}

@ARTICLE{Lu&Kumar2018,
       author = {{Lu}, Wenbin and {Kumar}, Pawan},
        title = "{On the Missing Energy Puzzle of Tidal Disruption Events}",
      journal = {\apj},
         year = 2018,
        month = oct,
       volume = {865},
       number = {2},
          eid = {128},
        pages = {128},
          doi = {10.3847/1538-4357/aad54a},
archivePrefix = {arXiv},
       eprint = {1802.02151},
 primaryClass = {astro-ph.HE},
       adsurl = {https://ui.adsabs.harvard.edu/abs/2018ApJ...865..128L}
}

@ARTICLE{Magorrian&Tremaine1999,
       author = {{Magorrian}, John and {Tremaine}, Scott},
        title = "{Rates of tidal disruption of stars by massive central black holes}",
      journal = {\mnras},
         year = 1999,
        month = oct,
       volume = {309},
       number = {2},
        pages = {447-460},
          doi = {10.1046/j.1365-8711.1999.02853.x},
archivePrefix = {arXiv},
       eprint = {astro-ph/9902032},
 primaryClass = {astro-ph},
       adsurl = {https://ui.adsabs.harvard.edu/abs/1999MNRAS.309..447M}
}

@ARTICLE{Mandelker+2016,
       author = {{Mandelker}, Nir and {Padnos}, Dan and {Dekel}, Avishai and {Birnboim}, Yuval and {Burkert}, Andreas and {Krumholz}, Mark R. and {Steinberg}, Elad},
        title = "{Instability of supersonic cold streams feeding galaxies - I. Linear Kelvin-Helmholtz instability with body modes}",
      journal = {\mnras},
         year = 2016,
        month = dec,
       volume = {463},
       number = {4},
        pages = {3921-3947},
          doi = {10.1093/mnras/stw2267},
archivePrefix = {arXiv},
       eprint = {1606.06289},
 primaryClass = {astro-ph.GA},
       adsurl = {https://ui.adsabs.harvard.edu/abs/2016MNRAS.463.3921M}
}

@ARTICLE{Mandelker+2019,
       author = {{Mandelker}, Nir and {Nagai}, Daisuke and {Aung}, Han and {Dekel}, Avishai and {Padnos}, Dan and {Birnboim}, Yuval},
        title = "{Instability of supersonic cold streams feeding Galaxies - III. Kelvin-Helmholtz instability in three dimensions}",
      journal = {\mnras},
         year = 2019,
        month = mar,
       volume = {484},
       number = {1},
        pages = {1100-1132},
          doi = {10.1093/mnras/stz012},
archivePrefix = {arXiv},
       eprint = {1806.05677},
 primaryClass = {astro-ph.GA},
       adsurl = {https://ui.adsabs.harvard.edu/abs/2019MNRAS.484.1100M}
}

@ARTICLE{Mandelker+2020,
       author = {{Mandelker}, Nir and {Nagai}, Daisuke and {Aung}, Han and {Dekel}, Avishai and {Birnboim}, Yuval and {van den Bosch}, Frank C.},
        title = "{Instability of supersonic cold streams feeding galaxies - IV. Survival of radiatively cooling streams}",
      journal = {\mnras},
         year = 2020,
        month = may,
       volume = {494},
       number = {2},
        pages = {2641-2663},
          doi = {10.1093/mnras/staa812},
archivePrefix = {arXiv},
       eprint = {1910.05344},
 primaryClass = {astro-ph.GA},
       adsurl = {https://ui.adsabs.harvard.edu/abs/2020MNRAS.494.2641M}
}

@ARTICLE{Martire+2026a,
       author = {{Martire}, P. and {Rossi}, E.~M. and {Stone}, N.~C. and {Steinberg}, E. and {Kilmetis}, K. and {Linial}, I.},
        title = "{Wind-mediated near-Eddington emission in a {}10$^{4}$M$_{{\ensuremath{\odot}}}$ black hole tidal disruption event}",
      journal = {\mnras},
         year = 2026,
        month = jul,
       volume = {549},
       number = {3},
          eid = {stag1021},
        pages = {stag1021},
          doi = {10.1093/mnras/stag1021},
archivePrefix = {arXiv},
       eprint = {2512.10564},
 primaryClass = {astro-ph.HE},
       adsurl = {https://ui.adsabs.harvard.edu/abs/2026MNRAS.549g1021M}
}

@ARTICLE{Masterson+2024,
       author = {{Masterson}, Megan and {De}, Kishalay and {Panagiotou}, Christos and {Kara}, Erin and {Arcavi}, Iair and {Eilers}, Anna-Christina and {Frostig}, Danielle and {Gezari}, Suvi and {Grotova}, Iuliia and {Liu}, Zhu and et al.},
        title = "{A New Population of Mid-infrared-selected Tidal Disruption Events: Implications for Tidal Disruption Event Rates and Host Galaxy Properties}",
      journal = {\apj},
         year = 2024,
        month = feb,
       volume = {961},
       number = {2},
          eid = {211},
        pages = {211},
          doi = {10.3847/1538-4357/ad18bb},
archivePrefix = {arXiv},
       eprint = {2401.01403},
 primaryClass = {astro-ph.HE},
       adsurl = {https://scixplorer.org/abs/2024ApJ...961..211M}
}

@ARTICLE{McCourt+2015,
       author = {{McCourt}, Michael and {O'Leary}, Ryan M. and {Madigan}, Ann-Marie and {Quataert}, Eliot},
        title = "{Magnetized gas clouds can survive acceleration by a hot wind}",
      journal = {\mnras},
         year = 2015,
        month = may,
       volume = {449},
       number = {1},
        pages = {2-7},
          doi = {10.1093/mnras/stv355},
archivePrefix = {arXiv},
       eprint = {1409.6719},
 primaryClass = {astro-ph.GA},
       adsurl = {https://scixplorer.org/abs/2015MNRAS.449....2M}
}

@ARTICLE{McKee&Begelman1990,
       author = {{McKee}, Christopher F. and {Begelman}, Mitchell C.},
        title = "{Steady Evaporation and Condensation of Isolated Clouds in Hot Plasma}",
      journal = {\apj},
         year = 1990,
        month = aug,
       volume = {358},
        pages = {392},
          doi = {10.1086/168995},
       adsurl = {https://ui.adsabs.harvard.edu/abs/1990ApJ...358..392M}
}

@ARTICLE{McKee&Cowie1975,
       author = {{McKee}, C.~F. and {Cowie}, L.~L.},
        title = "{The interaction between the blast wave of a supernova remnant and interstellar clouds.}",
      journal = {\apj},
         year = 1975,
        month = feb,
       volume = {195},
        pages = {715-725},
          doi = {10.1086/153373},
       adsurl = {https://scixplorer.org/abs/1975ApJ...195..715M}
}

@ARTICLE{Metzger&Stone2016,
       author = {{Metzger}, Brian D. and {Stone}, Nicholas C.},
        title = "{A bright year for tidal disruptions}",
      journal = {\mnras},
         year = 2016,
        month = sep,
       volume = {461},
       number = {1},
        pages = {948-966},
          doi = {10.1093/mnras/stw1394},
archivePrefix = {arXiv},
       eprint = {1506.03453},
 primaryClass = {astro-ph.HE},
       adsurl = {https://ui.adsabs.harvard.edu/abs/2016MNRAS.461..948M}
}

@ARTICLE{Metzger2022,
       author = {{Metzger}, Brian D.},
        title = "{Cooling Envelope Model for Tidal Disruption Events}",
      journal = {\apjl},
         year = 2022,
        month = sep,
       volume = {937},
       number = {1},
          eid = {L12},
        pages = {L12},
          doi = {10.3847/2041-8213/ac90ba},
archivePrefix = {arXiv},
       eprint = {2207.07136},
 primaryClass = {astro-ph.HE},
       adsurl = {https://ui.adsabs.harvard.edu/abs/2022ApJ...937L..12M}
}

@ARTICLE{Meza+2025,
       author = {{Meza}, Maria Renee and {Huang}, Xiaoshan and {Davis}, Shane W. and {Jiang}, Yan-Fei},
        title = "{Radiation-magnetohydrodynamic Simulations of Accretion Flow Formation After a Tidal Disruption Event}",
      journal = {\apj},
         year = 2025,
        month = nov,
       volume = {993},
       number = {1},
          eid = {57},
        pages = {57},
          doi = {10.3847/1538-4357/ae044c},
archivePrefix = {arXiv},
       eprint = {2506.00109},
 primaryClass = {astro-ph.HE},
       adsurl = {https://ui.adsabs.harvard.edu/abs/2025ApJ...993...57M}
}

@ARTICLE{Mockler&RamirezRuiz2021,
       author = {{Mockler}, Brenna and {Ramirez-Ruiz}, Enrico},
        title = "{An Energy Inventory of Tidal Disruption Events}",
      journal = {\apj},
         year = 2021,
        month = jan,
       volume = {906},
       number = {2},
          eid = {101},
        pages = {101},
          doi = {10.3847/1538-4357/abc955},
archivePrefix = {arXiv},
       eprint = {2007.12198},
 primaryClass = {astro-ph.HE},
       adsurl = {https://scixplorer.org/abs/2021ApJ...906..101M}
}

@INPROCEEDINGS{Mockler+2026,
       author = {{Mockler}, Brenna and {Hammerstein}, Erica and {Coughlin}, Eric R. and {Nicholl}, Matt},
        title = "{Tidal disruption events}",
    booktitle = {Encyclopedia of Astrophysics, Volume 3},
         year = 2026,
       volume = {3},
        month = jan,
        pages = {423-457},
          doi = {10.1016/B978-0-443-21439-4.00102-4},
archivePrefix = {arXiv},
       eprint = {2511.14911},
 primaryClass = {astro-ph.HE},
       adsurl = {https://scixplorer.org/abs/2026enap....3..423M}
}

@ARTICLE{Mummery+2024,
       author = {{Mummery}, Andrew and {van Velzen}, Sjoert and {Nathan}, Edward and {Ingram}, Adam and {Hammerstein}, Erica and {Fraser-Taliente}, Ludovic and {Balbus}, Steven},
        title = "{Fundamental scaling relationships revealed in the optical light curves of tidal disruption events}",
      journal = {\mnras},
         year = 2024,
        month = jan,
       volume = {527},
       number = {2},
        pages = {2452-2489},
          doi = {10.1093/mnras/stad3001},
archivePrefix = {arXiv},
       eprint = {2308.08255},
 primaryClass = {astro-ph.HE},
       adsurl = {https://ui.adsabs.harvard.edu/abs/2024MNRAS.527.2452M}
}

@ARTICLE{Mummery&Balbus2020,
       author = {{Mummery}, Andrew and {Balbus}, Steven A.},
        title = "{The spectral evolution of disc dominated tidal disruption events}",
      journal = {\mnras},
         year = 2020,
        month = mar,
       volume = {492},
       number = {4},
        pages = {5655-5674},
          doi = {10.1093/mnras/staa192},
archivePrefix = {arXiv},
       eprint = {1912.06577},
 primaryClass = {astro-ph.HE},
       adsurl = {https://ui.adsabs.harvard.edu/abs/2020MNRAS.492.5655M}
}

@ARTICLE{Mummery&Balbus2021,
       author = {{Mummery}, Andrew and {Balbus}, Steven A.},
        title = "{An upper observable black hole mass scale for tidal destruction events with thermal X-ray spectra}",
      journal = {\mnras},
         year = 2021,
        month = aug,
       volume = {505},
       number = {2},
        pages = {1629-1644},
          doi = {10.1093/mnras/stab1141},
archivePrefix = {arXiv},
       eprint = {2104.06177},
 primaryClass = {astro-ph.HE},
       adsurl = {https://scixplorer.org/abs/2021MNRAS.505.1629M}
}

@ARTICLE{Mummery&vanVelzen2025,
       author = {{Mummery}, Andrew and {van Velzen}, Sjoert},
        title = "{The optical, UV-plateau, and X-ray tidal disruption event luminosity functions reproduced from first principles}",
      journal = {\mnras},
         year = 2025,
        month = jul,
       volume = {541},
       number = {1},
        pages = {429-445},
          doi = {10.1093/mnras/staf938},
archivePrefix = {arXiv},
       eprint = {2410.17087},
 primaryClass = {astro-ph.HE},
       adsurl = {https://ui.adsabs.harvard.edu/abs/2025MNRAS.541..429M}
}

@ARTICLE{Nittmann+1982,
       author = {{Nittmann}, J. and {Falle}, S.~A.~E.~G. and {Gaskell}, P.~H.},
        title = "{The dynamical destruction of shocked gas clouds}",
      journal = {\mnras},
         year = 1982,
        month = dec,
       volume = {201},
        pages = {833-847},
          doi = {10.1093/mnras/201.4.833},
       adsurl = {https://scixplorer.org/abs/1982MNRAS.201..833N}
}

@ARTICLE{Nixon+2026,
       author = {{Nixon}, Chris and {Coughlin}, Eric R. and {Andalman}, Zachary L.},
        title = "{On the origin of anomalous dissipation in simulations of tidal disruption events}",
      journal = {arXiv e-prints},
         year = 2026,
        month = may,
          eid = {arXiv:2605.20327},
        pages = {arXiv:2605.20327},
          doi = {10.48550/arXiv.2605.20327},
archivePrefix = {arXiv},
       eprint = {2605.20327},
 primaryClass = {astro-ph.HE},
       adsurl = {https://ui.adsabs.harvard.edu/abs/2026arXiv260520327N}
}

@ARTICLE{Ohsuga+2005,
       author = {{Ohsuga}, Ken and {Mori}, Masao and {Nakamoto}, Taishi and {Mineshige}, Shin},
        title = "{Supercritical Accretion Flows around Black Holes: Two-dimensional, Radiation Pressure-dominated Disks with Photon Trapping}",
      journal = {\apj},
         year = 2005,
        month = jul,
       volume = {628},
       number = {1},
        pages = {368-381},
          doi = {10.1086/430728},
archivePrefix = {arXiv},
       eprint = {astro-ph/0504168},
 primaryClass = {astro-ph},
       adsurl = {https://scixplorer.org/abs/2005ApJ...628..368O}
}

@ARTICLE{Orlando+2005,
       author = {{Orlando}, S. and {Peres}, G. and {Reale}, F. and {Bocchino}, F. and {Rosner}, R. and {Plewa}, T. and {Siegel}, A.},
        title = "{Crushing of interstellar gas clouds in supernova remnants. I. The role of thermal conduction and radiative losses}",
      journal = {\aap},
         year = 2005,
        month = dec,
       volume = {444},
       number = {2},
        pages = {505-519},
          doi = {10.1051/0004-6361:20052896},
archivePrefix = {arXiv},
       eprint = {astro-ph/0508638},
 primaryClass = {astro-ph},
       adsurl = {https://ui.adsabs.harvard.edu/abs/2005A&A...444..505O}
}

@ARTICLE{Pacuraru+2025,
       author = {{Pacuraru}, Simona and {Bonnerot}, Cl{\'e}ment and {Pessah}, Martin E.},
        title = "{The impact of magnetic fields during tidal disruption events}",
      journal = {\mnras},
         year = 2026,
        month = may,
       volume = {548},
       number = {2},
          eid = {stag603},
        pages = {stag603},
          doi = {10.1093/mnras/stag603},
archivePrefix = {arXiv},
       eprint = {2511.21818},
 primaryClass = {astro-ph.HE},
       adsurl = {https://ui.adsabs.harvard.edu/abs/2026MNRAS.548ag603P}
}

@ARTICLE{Pacuraru+2026,
       author = {{Pacuraru}, Simona and {Bonnerot}, Cl{\'e}ment and {Pessah}, Martin E.},
        title = "{The impact of recombination during tidal disruption events}",
      journal = {arXiv e-prints},
         year = 2026,
        month = aug,
          eid = {arXiv:2608.18201},
        pages = {arXiv:2608.18201},
          doi = {10.48550/arXiv.2608.18201},
archivePrefix = {arXiv},
       eprint = {2608.18201},
 primaryClass = {astro-ph.HE},
       adsurl = {https://ui.adsabs.harvard.edu/abs/2026arXiv260818201P}
}

@ARTICLE{Padnos+2018,
       author = {{Padnos}, Dan and {Mandelker}, Nir and {Birnboim}, Yuval and {Dekel}, Avishai and {Krumholz}, Mark R. and {Steinberg}, Elad},
        title = "{Instability of supersonic cold streams feeding galaxies-II. Non-linear evolution of surface and body modes of Kelvin-Helmholtz instability}",
      journal = {\mnras},
         year = 2018,
        month = jul,
       volume = {477},
       number = {3},
        pages = {3293-3328},
          doi = {10.1093/mnras/sty789},
archivePrefix = {arXiv},
       eprint = {1803.09105},
 primaryClass = {astro-ph.GA},
       adsurl = {https://ui.adsabs.harvard.edu/abs/2018MNRAS.477.3293P}
}

@ARTICLE{Pasham+2024,
       author = {{Pasham}, Dheeraj R. and {Zaja{\v{c}}ek}, Michal and {Nixon}, C.~J. and {Coughlin}, Eric R. and {{\'S}niegowska}, Marzena and {Janiuk}, Agnieszka and {Czerny}, Bo{\.Z}ena and {Wevers}, Thomas and {Guolo}, Muryel and {Ajay}, Yukta and et al.},
        title = "{Lense-Thirring precession after a supermassive black hole disrupts a star}",
      journal = {\nat},
         year = 2024,
        month = jun,
       volume = {630},
       number = {8016},
        pages = {325-328},
          doi = {10.1038/s41586-024-07433-w},
archivePrefix = {arXiv},
       eprint = {2402.09689},
 primaryClass = {astro-ph.HE},
       adsurl = {https://ui.adsabs.harvard.edu/abs/2024Natur.630..325P}
}

@INPROCEEDINGS{Phinney1989,
       author = {{Phinney}, E.~S.},
        title = "{Manifestations of a Massive Black Hole in the Galactic Center}",
    booktitle = {The Center of the Galaxy},
         year = 1989,
       editor = {{Morris}, Mark},
       series = {IAU Symposium},
       volume = {136},
        month = jan,
        pages = {543},
       adsurl = {https://ui.adsabs.harvard.edu/abs/1989IAUS..136..543P}
}

@ARTICLE{Piran+2015,
       author = {{Piran}, Tsvi and {Svirski}, Gilad and {Krolik}, Julian and {Cheng}, Roseanne M. and {Shiokawa}, Hotaka},
        title = "{‧Disk Formation Versus Disk Accretion{\textemdash}What Powers Tidal Disruption Events?}",
      journal = {\apj},
         year = 2015,
        month = jun,
       volume = {806},
       number = {2},
          eid = {164},
        pages = {164},
          doi = {10.1088/0004-637X/806/2/164},
archivePrefix = {arXiv},
       eprint = {1502.05792},
 primaryClass = {astro-ph.HE},
       adsurl = {https://ui.adsabs.harvard.edu/abs/2015ApJ...806..164P}
}

@ARTICLE{Price2008,
       author = {{Price}, Daniel J.},
        title = "{Modelling discontinuities and Kelvin Helmholtz instabilities in SPH}",
      journal = {Journal of Computational Physics},
         year = 2008,
        month = dec,
       volume = {227},
       number = {24},
        pages = {10040-10057},
          doi = {10.1016/j.jcp.2008.08.011},
archivePrefix = {arXiv},
       eprint = {0709.2772},
 primaryClass = {astro-ph},
       adsurl = {https://ui.adsabs.harvard.edu/abs/2008JCoPh.22710040P}
}

@ARTICLE{Price+2024,
       author = {{Price}, Daniel J. and {Liptai}, David and {Mandel}, Ilya and {Shepherd}, Joanna and {Lodato}, Giuseppe and {Levin}, Yuri},
        title = "{Eddington Envelopes: The Fate of Stars on Parabolic Orbits Tidally Disrupted by Supermassive Black Holes}",
      journal = {\apjl},
         year = 2024,
        month = aug,
       volume = {971},
       number = {2},
          eid = {L46},
        pages = {L46},
          doi = {10.3847/2041-8213/ad6862},
archivePrefix = {arXiv},
       eprint = {2404.09381},
 primaryClass = {astro-ph.HE},
       adsurl = {https://ui.adsabs.harvard.edu/abs/2024ApJ...971L..46P}
}

@ARTICLE{Read+2010,
       author = {{Read}, J.~I. and {Hayfield}, T. and {Agertz}, O.},
        title = "{Resolving mixing in smoothed particle hydrodynamics}",
      journal = {\mnras},
         year = 2010,
        month = jul,
       volume = {405},
       number = {3},
        pages = {1513-1530},
          doi = {10.1111/j.1365-2966.2010.16577.x},
archivePrefix = {arXiv},
       eprint = {0906.0774},
 primaryClass = {astro-ph.CO},
       adsurl = {https://scixplorer.org/abs/2010MNRAS.405.1513R}
}

@ARTICLE{Rees1988,
       author = {{Rees}, Martin J.},
        title = "{Tidal disruption of stars by black holes of {}10$^{6}$-{}10$^{8}$ solar masses in nearby galaxies}",
      journal = {\nat},
         year = 1988,
        month = jun,
       volume = {333},
       number = {6173},
        pages = {523-528},
          doi = {10.1038/333523a0},
       adsurl = {https://ui.adsabs.harvard.edu/abs/1988Natur.333..523R}
}

@ARTICLE{Roth+2016,
       author = {{Roth}, Nathaniel and {Kasen}, Daniel and {Guillochon}, James and {Ramirez-Ruiz}, Enrico},
        title = "{The X-Ray through Optical Fluxes and Line Strengths of Tidal Disruption Events}",
      journal = {\apj},
         year = 2016,
        month = aug,
       volume = {827},
       number = {1},
          eid = {3},
        pages = {3},
          doi = {10.3847/0004-637X/827/1/3},
archivePrefix = {arXiv},
       eprint = {1510.08454},
 primaryClass = {astro-ph.HE},
       adsurl = {https://ui.adsabs.harvard.edu/abs/2016ApJ...827....3R}
}

@ARTICLE{Roth&Kasen2018,
       author = {{Roth}, Nathaniel and {Kasen}, Daniel},
        title = "{What Sets the Line Profiles in Tidal Disruption Events?}",
      journal = {\apj},
         year = 2018,
        month = mar,
       volume = {855},
       number = {1},
          eid = {54},
        pages = {54},
          doi = {10.3847/1538-4357/aaaec6},
archivePrefix = {arXiv},
       eprint = {1707.02993},
 primaryClass = {astro-ph.HE},
       adsurl = {https://ui.adsabs.harvard.edu/abs/2018ApJ...855...54R}
}

@ARTICLE{Ryu+2023a,
       author = {{Ryu}, Taeho and {Krolik}, Julian and {Piran}, Tsvi},
        title = "{Extremely Relativistic Tidal Disruption Events}",
      journal = {\apjl},
         year = 2023,
        month = apr,
       volume = {946},
       number = {2},
          eid = {L33},
        pages = {L33},
          doi = {10.3847/2041-8213/acc390},
archivePrefix = {arXiv},
       eprint = {2211.00059},
 primaryClass = {astro-ph.HE},
       adsurl = {https://scixplorer.org/abs/2023ApJ...946L..33R}
}

@ARTICLE{Ryu+2023b,
       author = {{Ryu}, Taeho and {Krolik}, Julian and {Piran}, Tsvi and {Noble}, Scott C. and {Avara}, Mark},
        title = "{Shocks Power Tidal Disruption Events}",
      journal = {\apj},
         year = 2023,
        month = nov,
       volume = {957},
       number = {1},
          eid = {12},
        pages = {12},
          doi = {10.3847/1538-4357/acf5de},
archivePrefix = {arXiv},
       eprint = {2305.05333},
 primaryClass = {astro-ph.HE},
       adsurl = {https://ui.adsabs.harvard.edu/abs/2023ApJ...957...12R}
}

@ARTICLE{Ryu+2024,
       author = {{Ryu}, Taeho and {McKernan}, Barry and {Ford}, K.~E. Saavik and {Cantiello}, Matteo and {Graham}, Matthew and {Stern}, Daniel and {Leigh}, Nathan W.~C.},
        title = "{In-plane tidal disruption of stars in discs of active galactic nuclei}",
      journal = {\mnras},
         year = 2024,
        month = jan,
       volume = {527},
       number = {3},
        pages = {8103-8117},
          doi = {10.1093/mnras/stad3487},
archivePrefix = {arXiv},
       eprint = {2310.00610},
 primaryClass = {astro-ph.HE},
       adsurl = {https://scixplorer.org/abs/2024MNRAS.527.8103R}
}

@ARTICLE{Sadowski+2014,
       author = {{S{\k{a}}dowski}, Aleksander and {Narayan}, Ramesh and {McKinney}, Jonathan C. and {Tchekhovskoy}, Alexander},
        title = "{Numerical simulations of super-critical black hole accretion flows in general relativity}",
      journal = {\mnras},
         year = 2014,
        month = mar,
       volume = {439},
       number = {1},
        pages = {503-520},
          doi = {10.1093/mnras/stt2479},
archivePrefix = {arXiv},
       eprint = {1311.5900},
 primaryClass = {astro-ph.HE},
       adsurl = {https://scixplorer.org/abs/2014MNRAS.439..503S}
}

@ARTICLE{Sadowski+2016,
       author = {{S{\k{a}}dowski}, Aleksander and {Tejeda}, Emilio and {Gafton}, Emanuel and {Rosswog}, Stephan and {Abarca}, David},
        title = "{Magnetohydrodynamical simulations of a deep tidal disruption in general relativity}",
      journal = {\mnras},
         year = 2016,
        month = jun,
       volume = {458},
       number = {4},
        pages = {4250-4268},
          doi = {10.1093/mnras/stw589},
archivePrefix = {arXiv},
       eprint = {1512.04865},
 primaryClass = {astro-ph.HE},
       adsurl = {https://ui.adsabs.harvard.edu/abs/2016MNRAS.458.4250S}
}

@ARTICLE{Sari+2010,
       author = {{Sari}, Re'em and {Kobayashi}, Shiho and {Rossi}, Elena M.},
        title = "{Hypervelocity Stars and the Restricted Parabolic Three-Body Problem}",
      journal = {\apj},
         year = 2010,
        month = jan,
       volume = {708},
       number = {1},
        pages = {605-614},
          doi = {10.1088/0004-637X/708/1/605},
archivePrefix = {arXiv},
       eprint = {0911.1136},
 primaryClass = {astro-ph.HE},
       adsurl = {https://ui.adsabs.harvard.edu/abs/2010ApJ...708..605S}
}

@ARTICLE{Scannapieco&Bruggen2015,
       author = {{Scannapieco}, Evan and {Br{\"u}ggen}, Marcus},
        title = "{The Launching of Cold Clouds by Galaxy Outflows. I. Hydrodynamic Interactions with Radiative Cooling}",
      journal = {\apj},
         year = 2015,
        month = jun,
       volume = {805},
       number = {2},
          eid = {158},
        pages = {158},
          doi = {10.1088/0004-637X/805/2/158},
archivePrefix = {arXiv},
       eprint = {1503.06800},
 primaryClass = {astro-ph.GA},
       adsurl = {https://ui.adsabs.harvard.edu/abs/2015ApJ...805..158S}
}

@ARTICLE{Shakura&Sunyaev1973,
       author = {{Shakura}, N.~I. and {Sunyaev}, R.~A.},
        title = "{Black holes in binary systems. Observational appearance.}",
      journal = {\aap},
         year = 1973,
        month = jan,
       volume = {24},
        pages = {337-355},
       adsurl = {https://ui.adsabs.harvard.edu/abs/1973A&A....24..337S}
}

@ARTICLE{Shiokawa+2015,
       author = {{Shiokawa}, Hotaka and {Krolik}, Julian H. and {Cheng}, Roseanne M. and {Piran}, Tsvi and {Noble}, Scott C.},
        title = "{General Relativistic Hydrodynamic Simulation of Accretion Flow from a Stellar Tidal Disruption}",
      journal = {\apj},
         year = 2015,
        month = may,
       volume = {804},
       number = {2},
          eid = {85},
        pages = {85},
          doi = {10.1088/0004-637X/804/2/85},
archivePrefix = {arXiv},
       eprint = {1501.04365},
 primaryClass = {astro-ph.HE},
       adsurl = {https://ui.adsabs.harvard.edu/abs/2015ApJ...804...85S}
}

@ARTICLE{Springel2010,
       author = {{Springel}, Volker},
        title = "{E pur si muove: Galilean-invariant cosmological hydrodynamical simulations on a moving mesh}",
      journal = {\mnras},
         year = 2010,
        month = jan,
       volume = {401},
       number = {2},
        pages = {791-851},
          doi = {10.1111/j.1365-2966.2009.15715.x},
archivePrefix = {arXiv},
       eprint = {0901.4107},
 primaryClass = {astro-ph.CO},
       adsurl = {https://ui.adsabs.harvard.edu/abs/2010MNRAS.401..791S}
}

@ARTICLE{Steinberg&Stone2024,
       author = {{Steinberg}, Elad and {Stone}, Nicholas C.},
        title = "{Stream-disk shocks as the origins of peak light in tidal disruption events}",
      journal = {\nat},
         year = 2024,
        month = jan,
       volume = {625},
       number = {7995},
        pages = {463-467},
          doi = {10.1038/s41586-023-06875-y},
archivePrefix = {arXiv},
       eprint = {2206.10641},
 primaryClass = {astro-ph.HE},
       adsurl = {https://ui.adsabs.harvard.edu/abs/2024Natur.625..463S}
}

@ARTICLE{Stone+1997,
       author = {{Stone}, James M. and {Xu}, Jianjun and {Hardee}, Philip},
        title = "{The Stability of Radiatively Cooling Jets. II. Nonlinear Evolution}",
      journal = {\apj},
         year = 1997,
        month = jul,
       volume = {483},
       number = {1},
        pages = {136-147},
          doi = {10.1086/304209},
       adsurl = {https://scixplorer.org/abs/1997ApJ...483..136S}
}

@ARTICLE{Stone&Loeb2012,
       author = {{Stone}, Nicholas and {Loeb}, Abraham},
        title = "{Observing Lense-Thirring Precession in Tidal Disruption Flares}",
      journal = {\prl},
         year = 2012,
        month = feb,
       volume = {108},
       number = {6},
          eid = {061302},
        pages = {061302},
          doi = {10.1103/PhysRevLett.108.061302},
archivePrefix = {arXiv},
       eprint = {1109.6660},
 primaryClass = {astro-ph.HE},
       adsurl = {https://ui.adsabs.harvard.edu/abs/2012PhRvL.108f1302S}
}

@ARTICLE{Stone&Metzger2016,
       author = {{Stone}, Nicholas C. and {Metzger}, Brian D.},
        title = "{Rates of stellar tidal disruption as probes of the supermassive black hole mass function}",
      journal = {\mnras},
         year = 2016,
        month = jan,
       volume = {455},
       number = {1},
        pages = {859-883},
          doi = {10.1093/mnras/stv2281},
archivePrefix = {arXiv},
       eprint = {1410.7772},
 primaryClass = {astro-ph.HE},
       adsurl = {https://ui.adsabs.harvard.edu/abs/2016MNRAS.455..859S}
}

@article{Stone+2020,
	doi = {10.3847/1538-4365/ab929b},
	url = {https://doi.org/10.3847%2F1538-4365%2Fab929b},
	year = 2020,
	month = jun,
	publisher = {American Astronomical Society},
	volume = {249},
	number = {1},
	pages = {4},
	author = {James M. Stone and Kengo Tomida and Christopher J. White and Kyle G. Felker},
	title = {The Athena$\mathplus$$\mathplus$ Adaptive Mesh Refinement Framework: Design and Magnetohydrodynamic Solvers},
	journal = {The Astrophysical Journal Supplement Series},
}

@ARTICLE{Stone+2026,
       author = {{Stone}, James M. and {Mullen}, Patrick D. and {Fielding}, Drummond and {Grete}, Philipp and {Guo}, Minghao and {Kempski}, Philipp and {Most}, Elias R. and {White}, Christopher J. and {Wong}, George N.},
        title = "{AthenaK: A Performance-portable Version of the Athena++ Adaptive Mesh Refinement Framework}",
      journal = {\apjs},
         year = 2026,
        month = mar,
       volume = {283},
       number = {1},
          eid = {27},
        pages = {27},
          doi = {10.3847/1538-4365/ae3717},
archivePrefix = {arXiv},
       eprint = {2409.16053},
 primaryClass = {astro-ph.IM},
       adsurl = {https://scixplorer.org/abs/2026ApJS..283...27S}
}

@ARTICLE{Strubbe&Quataert2009,
       author = {{Strubbe}, Linda E. and {Quataert}, Eliot},
        title = "{Optical flares from the tidal disruption of stars by massive black holes}",
      journal = {\mnras},
         year = 2009,
        month = dec,
       volume = {400},
       number = {4},
        pages = {2070-2084},
          doi = {10.1111/j.1365-2966.2009.15599.x},
archivePrefix = {arXiv},
       eprint = {0905.3735},
 primaryClass = {astro-ph.CO},
       adsurl = {https://ui.adsabs.harvard.edu/abs/2009MNRAS.400.2070S}
}

@ARTICLE{Tejeda&Rosswog2013,
       author = {{Tejeda}, Emilio and {Rosswog}, Stephan},
        title = "{An accurate Newtonian description of particle motion around a Schwarzschild black hole}",
      journal = {\mnras},
         year = 2013,
        month = aug,
       volume = {433},
       number = {3},
        pages = {1930-1940},
          doi = {10.1093/mnras/stt853},
archivePrefix = {arXiv},
       eprint = {1303.4068},
 primaryClass = {astro-ph.HE},
       adsurl = {https://ui.adsabs.harvard.edu/abs/2013MNRAS.433.1930T}
}

@ARTICLE{Teyssier2002,
       author = {{Teyssier}, R.},
        title = "{Cosmological hydrodynamics with adaptive mesh refinement. A new high resolution code called RAMSES}",
      journal = {\aap},
         year = 2002,
        month = apr,
       volume = {385},
        pages = {337-364},
          doi = {10.1051/0004-6361:20011817},
archivePrefix = {arXiv},
       eprint = {astro-ph/0111367},
 primaryClass = {astro-ph},
       adsurl = {https://scixplorer.org/abs/2002A&A...385..337T}
}

@ARTICLE{Toro+1994,
       author = {{Toro}, E.~F. and {Spruce}, M. and {Speares}, W.},
        title = "{Restoration of the contact surface in the HLL-Riemann solver}",
      journal = {Shock Waves},
         year = 1994,
        month = jul,
       volume = {4},
       number = {1},
        pages = {25-34},
          doi = {10.1007/BF01414629},
       adsurl = {https://scixplorer.org/abs/1994ShWav...4...25T}
}

@ARTICLE{Tuna+2026,
       author = {{Tuna}, Semih and {Metzger}, Brian D. and {Jiang}, Yan-fei and {Antoni}, Andrea},
        title = "{Super-Eddington Chimneys: On the Cooling Evolution of Tidal Disruption Event Envelopes}",
      journal = {\apj},
         year = 2026,
        month = jun,
       volume = {1004},
       number = {1},
          eid = {7},
        pages = {7},
          doi = {10.3847/1538-4357/ae5f68},
archivePrefix = {arXiv},
       eprint = {2512.14810},
 primaryClass = {astro-ph.HE},
       adsurl = {https://ui.adsabs.harvard.edu/abs/2026ApJ..1004....7T}
}

@ARTICLE{Ulmer+1998,
       author = {{Ulmer}, Andrew and {Paczynski}, Bohdan and {Goodman}, Jeremy},
        title = "{Tidal disruption Eddington envelopes around massive black holes}",
      journal = {\aap},
         year = 1998,
        month = may,
       volume = {333},
        pages = {379-384},
          doi = {10.48550/arXiv.astro-ph/9711199},
archivePrefix = {arXiv},
       eprint = {astro-ph/9711199},
 primaryClass = {astro-ph},
       adsurl = {https://ui.adsabs.harvard.edu/abs/1998A&A...333..379U}
}

@ARTICLE{vanVelzen+2019,
       author = {{van Velzen}, Sjoert and {Stone}, Nicholas C. and {Metzger}, Brian D. and {Gezari}, Suvi and {Brown}, Thomas M. and {Fruchter}, Andrew S.},
        title = "{Late-time UV Observations of Tidal Disruption Flares Reveal Unobscured, Compact Accretion Disks}",
      journal = {\apj},
         year = 2019,
        month = jun,
       volume = {878},
       number = {2},
          eid = {82},
        pages = {82},
          doi = {10.3847/1538-4357/ab1844},
archivePrefix = {arXiv},
       eprint = {1809.00003},
 primaryClass = {astro-ph.HE},
       adsurl = {https://scixplorer.org/abs/2019ApJ...878...82V}
}

@ARTICLE{vanVelzen+2021,
       author = {{van Velzen}, Sjoert and {Gezari}, Suvi and {Hammerstein}, Erica and {Roth}, Nathaniel and {Frederick}, Sara and {Ward}, Charlotte and {Hung}, Tiara and {Cenko}, S. Bradley and {Stein}, Robert and {Perley}, Daniel A. and et al.},
        title = "{Seventeen Tidal Disruption Events from the First Half of ZTF Survey Observations: Entering a New Era of Population Studies}",
      journal = {\apj},
         year = 2021,
        month = feb,
       volume = {908},
       number = {1},
          eid = {4},
        pages = {4},
          doi = {10.3847/1538-4357/abc258},
archivePrefix = {arXiv},
       eprint = {2001.01409},
 primaryClass = {astro-ph.HE},
       adsurl = {https://ui.adsabs.harvard.edu/abs/2021ApJ...908....4V}
}

@ARTICLE{vanVelzen+2021b,
       author = {{van Velzen}, Sjoert and {Pasham}, Dheeraj R. and {Komossa}, Stefanie and {Yan}, Lin and {Kara}, Erin A.},
        title = "{Reverberation in Tidal Disruption Events: Dust Echoes, Coronal Emission Lines, Multi-wavelength Cross-correlations, and QPOs}",
      journal = {\ssr},
         year = 2021,
        month = aug,
       volume = {217},
       number = {5},
          eid = {63},
        pages = {63},
          doi = {10.1007/s11214-021-00835-6},
archivePrefix = {arXiv},
       eprint = {2107.12268},
 primaryClass = {astro-ph.HE},
       adsurl = {https://scixplorer.org/abs/2021SSRv..217...63V}
}

@ARTICLE{Wevers+2017,
       author = {{Wevers}, Thomas and {van Velzen}, Sjoert and {Jonker}, Peter G. and {Stone}, Nicholas C. and {Hung}, Tiara and {Onori}, Francesca and {Gezari}, Suvi and {Blagorodnova}, Nadejda},
        title = "{Black hole masses of tidal disruption event host galaxies}",
      journal = {\mnras},
         year = 2017,
        month = oct,
       volume = {471},
       number = {2},
        pages = {1694-1708},
          doi = {10.1093/mnras/stx1703},
archivePrefix = {arXiv},
       eprint = {1706.08965},
 primaryClass = {astro-ph.GA},
       adsurl = {https://scixplorer.org/abs/2017MNRAS.471.1694W}
}

@ARTICLE{Xu&Stone1995,
       author = {{Xu}, Jianjun and {Stone}, James M.},
        title = "{The Hydrodynamics of Shock-Cloud Interactions in Three Dimensions}",
      journal = {\apj},
         year = 1995,
        month = nov,
       volume = {454},
        pages = {172},
          doi = {10.1086/176475},
       adsurl = {https://scixplorer.org/abs/1995ApJ...454..172X}
}

@ARTICLE{Yao+2023,
       author = {{Yao}, Yuhan and {Ravi}, Vikram and {Gezari}, Suvi and {van Velzen}, Sjoert and {Lu}, Wenbin and {Schulze}, Steve and {Somalwar}, Jean J. and {Kulkarni}, S.~R. and {Hammerstein}, Erica and {Nicholl}, Matt and {Graham}, Matthew J. and {Perley}, Daniel A. and {Cenko}, S. Bradley and {Stein}, Robert and {Ricarte}, Angelo and {Chadayammuri}, Urmila and {Quataert}, Eliot and {Bellm}, Eric C. and {Bloom}, Joshua S. and {Dekany}, Richard and {Drake}, Andrew J. and {Groom}, Steven L. and {Mahabal}, Ashish A. and {Prince}, Thomas A. and {Riddle}, Reed and {Rusholme}, Ben and {Sharma}, Yashvi and {Sollerman}, Jesper and {Yan}, Lin},
        title = "{Tidal Disruption Event Demographics with the Zwicky Transient Facility: Volumetric Rates, Luminosity Function, and Implications for the Local Black Hole Mass Function}",
      journal = {\apjl},
         year = 2023,
        month = sep,
       volume = {955},
       number = {1},
          eid = {L6},
        pages = {L6},
          doi = {10.3847/2041-8213/acf216},
archivePrefix = {arXiv},
       eprint = {2303.06523},
 primaryClass = {astro-ph.HE},
       adsurl = {https://ui.adsabs.harvard.edu/abs/2023ApJ...955L...6Y}
}

@ARTICLE{Yao+2024,
       author = {{Yao}, Yuhan and {Guolo}, Muryel and {Tombesi}, Francesco and {Li}, Ruancun and {Gezari}, Suvi and {Garc{\'\i}a}, Javier A. and {Dai}, Lixin and {Chornock}, Ryan and {Lu}, Wenbin and {Kulkarni}, S.~R. and et al.},
        title = "{Subrelativistic Outflow and Hours-timescale Large-amplitude X-Ray Dips during Super-Eddington Accretion onto a Low-mass Massive Black Hole in the Tidal Disruption Event AT2022lri}",
      journal = {\apj},
         year = 2024,
        month = nov,
       volume = {976},
       number = {1},
          eid = {34},
        pages = {34},
          doi = {10.3847/1538-4357/ad7d93},
archivePrefix = {arXiv},
       eprint = {2405.11343},
 primaryClass = {astro-ph.HE},
       adsurl = {https://ui.adsabs.harvard.edu/abs/2024ApJ...976...34Y}
}

@ARTICLE{Yao+2026,
       author = {{Yao}, Zhiyuan and {Mandelker}, Nir and {Oh}, S. Peng},
        title = "{Cold Stream Penetration of Virial Shocks: Fragmentation, Coagulation, and Disruption in the Hot Circumgalactic Medium}",
      journal = {arXiv e-prints},
         year = 2026,
        month = jul,
          eid = {arXiv:2607.14090},
        pages = {arXiv:2607.14090},
          doi = {10.48550/arXiv.2607.14090},
archivePrefix = {arXiv},
       eprint = {2607.14090},
 primaryClass = {astro-ph.GA},
       adsurl = {https://ui.adsabs.harvard.edu/abs/2026arXiv260714090Y}
}

@ARTICLE{Yoon+2015,
       author = {{Yoon}, Yongmin and {Im}, Myungshin and {Jeon}, Yiseul and {Lee}, Seong-Kook and {Choi}, Philip and {Gehrels}, Neil and {Pak}, Soojong and {Sakamoto}, Takanori and {Urata}, Yuji},
        title = "{Host Galaxy Properties and Black Hole Mass of Swift J164449.3+573451 from Multi-wavelength Long-term Monitoring and HST Data}",
      journal = {\apj},
         year = 2015,
        month = jul,
       volume = {808},
       number = {1},
          eid = {96},
        pages = {96},
          doi = {10.1088/0004-637X/808/1/96},
archivePrefix = {arXiv},
       eprint = {1507.08843},
 primaryClass = {astro-ph.GA},
       adsurl = {https://scixplorer.org/abs/2015ApJ...808...96Y}
}

@ARTICLE{Zauderer+2011,
       author = {{Zauderer}, B.~A. and {Berger}, E. and {Soderberg}, A.~M. and {Loeb}, A. and {Narayan}, R. and {Frail}, D.~A. and {Petitpas}, G.~R. and {Brunthaler}, A. and {Chornock}, R. and {Carpenter}, J.~M. and et al.},
        title = "{Birth of a relativistic outflow in the unusual {\ensuremath{\gamma}}-ray transient Swift J164449.3+573451}",
      journal = {\nat},
         year = 2011,
        month = aug,
       volume = {476},
       number = {7361},
        pages = {425-428},
          doi = {10.1038/nature10366},
archivePrefix = {arXiv},
       eprint = {1106.3568},
 primaryClass = {astro-ph.HE},
       adsurl = {https://scixplorer.org/abs/2011Natur.476..425Z}
}

\onecolumn
\appendix
\section{Stream disruption simulations}
\label{sec:stream_disruption}

To calibrate our mixing prescription (Sec.~\ref{sec:stream_mixing}), we simulate the hydrodynamic disruption of falling streams using three-dimensional static mesh refinement (SMR) hydrodynamic simulations in the \textsc{Athena++} code \citep{Stone+2020}. These simulations are similar to earlier work on stream disruption in the cold mode accretion context \citep{Mandelker+2016, Padnos+2018, Mandelker+2019, Mandelker+2020, Kaul+2025, Yao+2026}. \textsc{Athena++} evolves fluid variables on a discrete mesh according to the Euler equations. We use \textsc{Athena++}'s default MUSCL-Hancock scheme, a second-order Godunov method, with the Harten-Lax-van-Leer-Contact (HLLC) Riemann solver \citep{Toro+1994}. We use a second-order accurate van-Leer predictor-corrector scheme for time integration and the Piecewise Linear Method applied to primitive variables for spatial reconstruction. We adopt a $\gamma = 4/3$ equation of state appropriate for an optically-thick plasma dominated by radiation pressure.

We simulate a box elongated along the $z$-axis, with dimensions $80\times 80 \times 640~r_{\rm g}$ and a base mesh $128\times 128\times 1024$, corresponding to a base resolution $0.625~r_{\rm g}$. We fix the box center at $(0, 0, 680)~r_{\rm g}$ such that the $z$-axis spans $360-1000~r_{\rm g}$ and the origin, representing the location of the BH, lies below the $-z$ boundary. At the $+z$ boundary, we inject a thin debris stream with radius $H = 2.5~r_{\rm g}$ centered at $(x, y) = (0, 0)$. We use SMR to progressively increase resolution near the stream centerline $x = y = 0$. We set the maximum refinement level $3$ in the region $\max(|x|, |y|) < 2 H = 5~r_{\rm g}$, corresponding to a maximum resolution $0.078125~r_{\rm g}$ and $64$ cells across the diameter of the stream (see Sec.~\ref{sec:sim_imp} for a discussion of convergence). We set refinement levels $2$ and $1$ in the regions $\max(|x|, |y|) < 4 H$ and $\max(|x|, |y|) < 8 H$ respectively. 

We initialize a power-law density profile $\rho_{\rm e} = \rho_{\rm 0}(r / r_0)^{-n}$ with $n=1$, where $\rho_{\rm 0}$ is the envelope density at the $+z$ boundary $r_0 = 1000~r_{\rm g}$ and $r^2 = x^2 + y^2 + z^2$. We initialize a pressure profile $p_{\rm e} = \rho_{\rm e} c^2/(n+1) (r / r_{\rm g})^{-1}$ satisfying hydrostatic equilibrium. We include gravitational acceleration $\vb{a}_{\rm g} = -G M_\bullet \vb{r} / r^3$ through source terms in the momentum $\rho \vb{a}_{\rm g}$ and energy $\rho \vb{v} \vdot \vb{a}_{\rm g}$ equations. 

Each simulation is characterized by the initial stream-to-envelope density ratio $\chi_0 \equiv \rho_{\rm s} / \rho_{\rm e}$ and envelope-to-stream pressure ratio $\eta_0 = p_{\rm e} / p_{\rm s}$. In the region $x^2 + y^2 < H^2$ on the injection boundary, we set ghost cells to the stream density $\rho_{\rm s, 0} = \chi_0 \rho_{\rm e, 0}$, stream pressure $p_{\rm s, 0} = \eta_0^{-1} p_{\rm e, 0}$, and local infall velocity $\vb{v}_{\rm ff, 0} = -(2 G M_\bullet / r_0)^{1/2} \vu{z}$. In the region $x^2 + y^2 > H^2$ on the injection boundary and on all other boundaries, we use a zero-gradient Neumann boundary condition for outflowing material and impose the hydrostatic envelope solution as a Dirichlet boundary condition for inflowing material. 

On the injection boundary, we add time-dependent velocity perturbations
\begin{equation}
	\vb{v}_{\rm pert} = \sqrt{\frac{2}{N_{\rm m}}} \delta v_{\rm pert} g_{\rm int}(s) \sum_{k_{\rm min}}^{k_{\rm max}} \sum_{m_{\rm min}}^{m_{\rm max}} \cos(2\pi k \frac{\abs{v_{\rm s, 0}} t}{L_{\rm box}} + m \varphi + \phi_{km}) \vu{s}
\end{equation}
where $N_{\rm m} = (k_{\rm max} - k_{\rm min} + 1) (m_{\rm max} - m_{\rm min} + 1)$ is the number of modes, $\delta v_{\rm pert} = 0.01 v_{\rm ff, 0}$ is the perturbation amplitude, $k$ and $m$ are the longitudinal and azimuthal mode numbers, $L_{\rm box} = 640~r_{\rm g}$ is the size of the box, $\varphi \equiv \arctan_2(y, x)$ is the azimuthal angle in the stream, $\phi_{km} \in [0, 2\pi)$ is a random phase for each mode, $\vu{s} = \cos \varphi \vu{x} + \sin \varphi \vu{y}$ is the cylindrical radial unit vector, and $g_{\rm int}(s)$ is a Gaussian function of cylindrical radius centered on the stream-envelope interface, given by
\begin{equation}
	g_{\rm int}(s) = \exp[-(s - H)^2 / 2 \sigma_{\rm int}^2]
\end{equation}
where $\sigma_{\rm int} = 0.1 H$ is the width of the interface layer. We include all longitudinal modes with wavelengths $0.6-60~H$, corresponding to mode numbers from $k_{\rm min} = 4$ to $k_{\rm max} = 407$. We include azimuthal mode numbers from $m_{\rm min} = 0$ to $m_{\rm max} = 4$, which includes breathing modes $m = 0$, helical modes $m = 1$, and higher-order fluting modes $m \ge 2$ \citep{Mandelker+2016, Mandelker+2019}. The total number of modes is $N_{\rm m} = 404 \cdot 5 = 2020$.

\section{TDE envelope simulation}
\label{sec:injection_sim}

To motivate our fiducial envelope model (Sec.~\ref{sec:env_model}), we simulate the formation of a TDE envelope fed by a CIO using three-dimensional adaptive mesh refinement (AMR) hydrodynamic simulations in the \textsc{AthenaK} code \citep{Stone+2026}. This simulation is similar to earlier works that directly inject the CIO \citep{Bonnerot&Lu2020, Bonnerot+2021}, although we account for the temporal evolution of the self-intersection radius, the stream asymmetry, and the intermittency of the self-intersection. We use the same numerical methods and $\gamma=4/3$ equation of state as our simulations of falling streams described in Appendix~\ref{sec:stream_disruption}. We simulate a box with dimensions $8192^3~r_{\rm g}$ and a base mesh $128^3$, corresponding to a base resolution $64~r_{\rm g}$. We fix the box center at the origin, representing the location of the BH. At the boundaries, we use a zero-gradient Neumann condition.

We use SMR to progressively increase resolution near the BH. We set the maximum refinement level $7$ in the region $\max(|x|, |y|, |z|) < 32~r_{\rm g}$, corresponding to a maximum resolution $0.5~r_{\rm g}$. For $\ell = 1, 2, \ldots 6$, we set refinement level $\ell$ in the region $\max(|x|, |y|, |z|) < 2^{12 - \ell} r_{\rm g}$. We include gravitational acceleration through source terms in the momentum $\rho \vb{a}_{\rm g}$ and energy $\rho \vb{v} \vdot \vb{a}_{\rm g}$ equations. We compute gravitational accelerations from the \citet{Tejeda&Rosswog2013} (TR13) pseudo-Newtonian gravitational potential $\Phi_{\rm tr13}$, which was also used in the simulations of \citet{Huang+2023, Huang+2024, Huang+2026}. The \citetalias{Tejeda&Rosswog2013} potential is an expansion in total energy, so it is well-suited for simulating the marginally bound debris produced by a TDE. 

We initialize a low-density ambient medium in hydrostatic equilibrium and marginal convective stability, resulting in density and pressure profiles
\begin{align}
	\rho_{\rm amb}(r) = \rho_0 \left[\frac{{\rm Be} - \Phi_{\rm tr13}(r)}{{\rm Be} - \Phi_{\rm tr13}(r_0)}\right]^{1/(\gamma - 1)}, \quad p_{\rm amb}(r) = \frac{\gamma-1}{\gamma} \left[{\rm Be} - \Phi_{\rm tr13}(r)\right] \rho_{\rm amb}(r)
\end{align}
where ${\rm Be}$ is the Bernoulli parameter and $\rho_0 = 10^{-22}~M_\bullet/r_{\rm g}^3$ is the ambient density at a reference radius $r_0 = 100~r_{\rm g}$. Rather than set the Bernoulli parameter to zero, we use ${\rm Be} = 0.01 G M_\bullet / r_{\rm g}$ for numerical convenience, since this choice reduces the density contrast between the ambient medium at large and small radii. We excise the region $r < 16~r_{\rm g}$ by setting all cells equal to their ambient values. This region would otherwise be the simulation bottleneck.

Over the course of the simulation, we periodically inject incoming and outgoing streams near the self-intersection point, self-consistently producing a CIO that falls back onto the BH and builds up the envelope. Following \citet{Dai+2015}, we approximate the orbit of each stream element as an ellipse with instantaneous precession at pericenter $\delta \omega = 6 \pi (1 + e)^{-1} (r_{\rm g} / r_{\rm p})$, where $e = 1 - r_{\rm p} / a$ is the orbital eccentricity and $t_{\rm fb}$ is the fallback time at which the element returns to pericenter. 

At a fixed time $t$, the incoming and outgoing streams follow curves $(r, \nu)$ parameterized by $t_{\rm fb}$:
\begin{equation}
	\mathcal{C}_{\rm in}(t) = \{ r(t_{\rm fb}, t), \nu(t_{\rm fb}, t); t < t_{\rm fb} < 2 t \}, \quad \mathcal{C}_{\rm out}(t) = \{ r(t_{\rm fb}, t), \nu(t_{\rm fb}, t) + \delta \omega(t_{\rm fb}); (2/3)t < t_{\rm fb} < t \}
\end{equation}
where $r = a (1 - e \cos E )$, $\nu$ is the true anomaly given by $\cos \nu = (\cos E - e) / (1 - e \cos E)$, and $E$ is the eccentric anomaly given by the solution to Kepler's equation $2\pi t / t_{\rm fb} = E - e \sin E$. At each time, we solve for $\mathcal{C}_{\rm in} \cap \mathcal{C}_{\rm out}$, which gives the self-intersection point $(r_{\rm si}, \nu_{\rm si})$ and the fallback times of the colliding elements $t_{\rm fb, in}$ and $t_{\rm fb, out}$. In the limit $\abs{t_{\rm fb} - t} \ll t$, the colliding elements follow identical orbits and we recover the \citet{Dai+2015} result $r_{\rm si} = (1 + e) r_{\rm p} / [1 - e \cos(\delta \omega / 2)]$.

We consider the same fiducial TDE as in Section~\ref{sec:fid}, with the fallback curve taken from the STARS library \citep{LawSmith+2020}. We start injecting the incoming and outgoing streams when the most bound debris collides with the incoming stream in the first self-intersection at $7.2~{\rm days}$. Thereafter, we alternate stream injection between on and off states according to the limit cycle. The switch times $t_k$ are given recursively by $t_{\rm fb, out}(t_{k+1}) = t_{\rm fb, in}(t_k)$. Physically, the off state represents periods where the incoming stream is falling in, but has not yet reached the self-intersection site.

During the on state, we inject incoming and outgoing streams using source functions that set fluid variables in cylinders of radius and length $H = 5~r_{\rm g}$. This stream radius is similar to expectations for these TDE parameters \citep[e.g.][]{Andalman+2026}. Our prescription neglects the time evolution of the stream width and the stream's non-uniform cylindrical density profile. In future iterations of the calculation, we may source initial conditions from the stream affine model described in Appendix~\ref{sec:affine_model}.

The injection cylinders are centered at points along the orbits of the colliding elements offset in time from the self-intersection by $2000~r_{\rm g}/c$, and they are oriented with centerlines parallel to $\vb{v}_{\rm orb} - \dot{\vb{r}}_{\rm si}$. In the injection cylinders, we set $\vb{v} = \vb{v}_{\rm orb}$, $\rho = \dot{M}_{\rm fb}(t_{\rm fb}) / \pi H^2 v_{\rm orb}$, and $p = (1/3) a_{\rm rad} T_{\rm inj}^4$, where $a_{\rm rad}$ is the radiation density constant. We use an injection temperature $10^5~{\rm K}$, which is low enough to suppress stream expansion before the collision but high enough to reduce the streams to a manageable Mach number. Because $t_{\rm fb, in} > t_{\rm fb, out}$, the incoming stream has a greater mass flux on the rising portion of the fallback curve and a lesser mass flux on the falling portion.

We use SMR and AMR to ensure that the streams are always refined. At $2000~r_{\rm g} / c$ in advance of an on state, we set the injection cylinders to refinement level $7$. We use AMR up to refinement level $7$ with criteria $\rho > 10^{-16}~M_\bullet/r_{\rm g}^3$ and $K \equiv p / \rho^{\gamma} < 3 \min(K_{\rm in}, K_{\rm out})$, where $K_{\rm in}$ and $K_{\rm out}$ are the values for the injected incoming and outgoing streams respectively. These criteria focus refinement around the dense, pre-shocked streams. This results in $20$ cells across the stream width.

\section{Stream affine model}
\label{sec:affine_model}

We test the effects of hydrodynamic drag on realistic stream orbits in Section~\ref{sec:orbit_calc} using the semi-analytic stream affine model, which describes the hydrodynamic evolution of stream cross sections using linear expansions about the orbit \citep{Kochanek1994, Bonnerot+2022, Andalman+2026}. Stream cross sections are described by a vertical width $H$ and in-plane width $W$, which evolve due to tidal forces, self-gravity, and pressure, including the effects of hydrogen recombination and molecular hydrogen formation. 

Our implementation is similar to \citet{Andalman+2026}, except for the following points. First, we generalize the orbital and tidal evolution to an arbitrary gravitational acceleration law $\vb{a}_{\rm g}(\vb{r}, \vb{v})$, allowing us to use the pseudo-Newtonian \citetalias{Tejeda&Rosswog2013} potential. Second, we couple the affine model to our fiducial envelope model and add terms to account for pressure equalization and hydrodynamic drag. Third, we initialize the affine model from a 3D hydrodynamics simulation of the $\beta = 2$ disruption of a Sun-like $n=3$ polytrope by a $10^6~M_\odot$ BH in the hydrodynamics code \textsc{mini-Ramses}, a development version of the \textsc{Ramses} code \citep{Teyssier2002}. For consistency, this initial disruption simulation was also run with the \citetalias{Tejeda&Rosswog2013} potential.

\subsection{Generalized tidal acceleration terms}

Let $\vb{r}_{\rm c}(t)$ be the trajectory of the stream slice due to a gravitational acceleration $\vb{a}_{\rm g}(\vb{r}, \vb{v})$. Expanding to first order in $\vb{r} - \vb{r}_{\rm c}$, the tidal acceleration of a vector $(\vb{r}', \vb{v}')$ along the stream orbit is 
\begin{equation}
	\vb{a}' = \mathsf{T} \vb{r}' + \mathsf{D} \vb{v}'
	\label{eq:accel}
\end{equation}
where $\mathsf{T} \equiv \partial \vb{a} / \partial \vb{r}$ and $\mathsf{D} \equiv \partial \vb{a} /\partial \vb{v}$ are generalized tidal tensors and primed quantities are evaluated in the orbital frame.

Consider a stream slice with longitudinal separation vector $\vell = \ell \vu{e}_1$, where $\vu{e}_1$ is oriented normal to the stream slice in the orbital plane. $\vell$ evolves at a rate $\dot{\vell} = \lambda \vell + \vOmega \cross \vell$, where $\lambda = \vell \vdot \dot{\vell} / \ell^2$ and $\vOmega = \vell \cross \dot{\vell} / \ell^2 = \Omega \vu{z}$ describe the stretching and rotation of the stream slice respectively. Differentiating with respect to time, we find,
\begin{equation}
    \dot{\lambda} = \frac{\abs{\dot{\vell}}^2 + \vell \vdot \ddot{\vell}}{\ell^2} - 2 \lambda^2, \quad \dot{\vOmega} = \frac{\vell \cross \ddot{\vell}}{\ell^2} - 2 \lambda \vOmega
\end{equation}
Applying Equation~\ref{eq:accel} to the stream normal and decomposing into stretching and rotation, we find
\begin{align}
    \dot{\lambda} = & +\mathsf{T}_{11} + \lambda \mathsf{D}_{11} + \Omega \mathsf{D}_{12} + \Omega^2 - \lambda^2 \label{eq:am_lamb}\\
    \dot{\Omega} = & +\mathsf{T}_{21} + \lambda \mathsf{D}_{21} + \Omega \mathsf{D}_{22} - 2 \lambda \Omega \label{eq:am_om}
\end{align}
where the components of $\mathsf{T}$ and $\mathsf{D}$ are in the basis $(\vu{e}_1, \vu{e}_2, \vu{e}_3 \equiv \vu{z})$. Equations~\ref{eq:am_lamb} and \ref{eq:am_om} replace Equations B3 and B4 in \citet{Andalman+2026}. 

In a frame co-rotating with the stream slice, the acceleration of a vector $(\vb{r}', \vb{v}')$ has contributions from Coriolis, centrifugal, and Euler forces,
\begin{equation}
    \vb{a}_{\rm r}' = \mathsf{T} \vb{r}' + \mathsf{D} (\vb{v}_{\rm r}' + \vOmega \times \vb{r}') - 2 (\vOmega \cross \vb{v}_{\rm r}') - \vOmega \cross (\vOmega \cross \vb{r}') - \dot{\vOmega} \cross \vb{r}'
    \label{eq:accel_rot}
\end{equation}
where a subscript ${\rm r}$ indicates a quantity evaluated in the co-rotating frame and $\vb{v}_{\rm r}' \equiv \vb{v}' - \vOmega \cross \vb{r}'$.

Let $x_i' \equiv \vb{r}' \vdot \vu{e}_i$. Separating $\dot{x}_1'$ into its value $u$ at $x_1' = 0$ and the linearized contributions from stretching and rotations, we have
\begin{equation}
    \dot{x}_1' = u + \lambda x_1' - (\vOmega \cross \vb{r}')_1
\end{equation}
Solving for $u$, differentiating with respect to time, and setting $x_1' = 0$, we find
\begin{equation}
    \dot{u} = \ddot{x}_1' - \lambda [u - (\vb{\Omega} \cross \vb{r}')_1] + (\dot{\vb{\Omega}} \cross \vb{r}')_1 + (\vb{\Omega} \cross \vb{v}_{\rm r}')_1
\end{equation}

To recover the tidal evolution of the in-plane width $W$, we set $\vb{r}' = (0, W, 0)$ and $\vb{v}_{\rm r}' = (u + \Omega W,\dot{W},0)$ in Equation~\ref{eq:accel_rot}, which yields
\begin{align}
    \dot{v}_\parallel = & \mathsf{T}_{12} W + \mathsf{D}_{11} v_\parallel + \mathsf{D}_{12} \dot{W} + \Omega \dot{W} - \lambda (v_\parallel + \Omega W) \label{eq:am_vpar}\\
    \ddot{W}_{\rm tide} = & \mathsf{T}_{22} W + \mathsf{D}_{21} v_\parallel + \mathsf{D}_{22} \dot{W} - 2 \Omega v_\parallel - \Omega^2 W \label{eq:am_W}
\end{align}
where we label $u$ as $v_\parallel$, since it represents the longitudinal velocity of the stream relative to the stream slice center. Note that the stream slice is not necessarily a material surface, since fluid elements can pass through it with a relative longitudinal velocity $v_\parallel + \Omega W$.

Likewise, to recover the tidal evolution of the vertical width $H$, we set $\vb{r}' = (0, 0, H)$ and $\vb{v}_{\rm r}' = (0,0,\dot{H})$ in Equation~\ref{eq:accel_rot}, which yields
\begin{align}
    \ddot{H}_{\rm tide} = & \mathsf{T}_{33} H +\mathsf{D}_{33} \dot{H}
    \label{eq:am_H}
\end{align}
Equation~\ref{eq:am_vpar} replaces Equation~B17 in \citet{Andalman+2026} and Equations~\ref{eq:am_W} and \ref{eq:am_H} replace the tidal contributions in Equations~B16 and B13 respectively. Note that the equations in \citet{Andalman+2026} have been normalized by initial stream widths.

Working in units $G = M_\bullet = c = 1$, the \citetalias{Tejeda&Rosswog2013} acceleration for a vector in the equatorial plane $z = \dot{z} = 0$ is
\begin{equation}
	\mathbf{a}_{\rm g}(\vb{r}, \vb{v}) = -\frac{1}{r^2}\left(h^2 + 3v_t^2\right)\vu{r} + \frac{2\dot r}{r^2 h}\,\vb{v}
\end{equation}
where $h \equiv 1 - 2/r$ and $\vb{v}_t = \vb{v} - \dot r \vu{r}$ is the tangential component of the velocity. Therefore, the tidal tensors are
\begin{align}
	\mathsf{T} =\ & \frac{1}{r^3}\bigg[ -\left(h^2 + 3v_t^2\right)\mathsf{I}
  + \left(h\left(3 - \frac{10}{r}\right) + 9v_t^2 - 6\dot r^2\right)\vu{r}\otimes\vu{r}
  + 6\dot r\,\vu{r}\otimes\vb{v} + \frac{2}{h}\,\vb{v}\otimes\vb{v}
  - \frac{2\dot r}{h^2}\left(3 - \frac{4}{r}\right)\vb{v}\otimes\vu{r} \bigg]\\
  \mathsf{D} =\ & \frac{1}{r^2}\left[ \frac{2}{h}\left(\dot r \mathsf{I} + \vb{v}\otimes\vu{r}\right) - 6 \vu{r}\otimes\vb{v}_t \right]
\end{align}
where $\mathsf{I}$ is the identity tensor. We note that $\mathsf{T}$ is asymmetric, a consequence of the velocity-dependent force law. In the Newtonian limit $h \to 1$ and $v \ll 1$, the tidal tensors reduce to the usual Newtonian expressions $\mathsf{T} = (3 \vu{r} \otimes \vu{r} - \mathsf{I}) / r^3$ and $\mathsf{D} = \mathsf{0}$.

\subsection{Envelope pressure and drag terms}

We evolve our fiducial envelope model (Sec.~\ref{sec:env_model}) alongside the affine model, using the fallback curve from our simulation of the initial disruption. At each point along the stream slice orbit, we evaluate the current envelope density $\rho_{\rm e}$, pressure $p_{\rm e}$, and azimuthal velocity $v_{\rm \varphi, e} = f_{\rm K} v_{\rm K}$.

The relative velocity between the stream and the envelope is $\vb{v}_{\rm rel} = \vb{v} - v_{\varphi, {\rm e}} \vu{\varphi}$, which we split into components parallel and perpendicular to the stream body, $v_\parallel \equiv \vb{v}_{\rm rel} \vdot \vu{e}_1$ and $v_\perp \equiv \vb{v}_{\rm rel} \vdot \vu{e}_2$ respectively. Approximating the stream slice circumference as $\pi (H + W)$ and adapting our drag prescription (Sec.~\ref{sec:drag}), the drag accelerations are
\begin{align}
  \vb{a}_{\rm drag, \perp} = -\frac{2 C_\perp}{\pi \chi W} v_\perp \abs{v_\perp} \vu{e}_2, \quad \vb{a}_{\rm drag, \parallel} =\ & -\frac{\alpha_{\rm m}}{\chi} \frac{H + W}{H W} v_\parallel \abs{v_\parallel} \vu{e}_1
\end{align}
The stream orbit evolves due to a combination of accelerations from hydrodynamic drag and the gravitational potential.

We also account for the pressure of the envelope. If the stream is over-pressured $p > p_{\rm e}$, then the envelope pressure reduces the pressure gradient that drives stream expansion, so we subtract $p_{\rm e}$ from the pressure entering the affine model equations for $\ddot{H}$ and $\ddot{W}$ (Eqs.~B13 and B16 in \citealt{Andalman+2026}). If the stream is under-pressured $p < p_{\rm e}$, then shocks will raise the entropy of the stream and equalize the pressure on a timescale $t_{\rm eq} = f_{\rm eq} t_{\rm sh} \sim f_{\rm eq} \min(H, W) / c_{\rm s}$, where $c_{\rm s}$ is the sound-speed in the stream. Therefore, we modify the entropy equation:
\begin{equation}
	\dot{K} = (\Gamma_1 - \gamma) \frac{K}{\rho} \dot{\rho} + \frac{K}{t_{\rm eq}} \max(0, \frac{p_{\rm e}}{p} - 1)
\end{equation}
replacing Equation~B5 in \citet{Andalman+2026}. Motivated by our stream disruption simulations (App.~\ref{sec:stream_disruption}), we use $f_{\rm eq} = 3$. These corrections are only approximate, since the affine model is an expansion about the stream centerline while the external pressure of the envelope is applied to the stream's outer layers.

\bsp
\label{lastpage}
\end{document}